\documentclass[twocolumn,10pt,letterpaper]{article}

\usepackage[top=0.72in,bottom=0.72in,left=0.68in,right=0.68in,columnsep=0.22in]{geometry}
\usepackage{titlesec}
\usepackage[labelfont=bf,labelsep=period,font=small]{caption}
\usepackage{booktabs}

\usepackage{amsmath,amssymb}
\usepackage{bm}
\usepackage{mathtools}
\usepackage{dsfont}
\usepackage{mathrsfs}

\usepackage{braket}

\usepackage{graphicx}
\usepackage{multirow}
\usepackage{array}
\usepackage{dcolumn}
\usepackage[super,sort&compress,comma]{natbib}
\usepackage[dvipsnames]{xcolor}
\usepackage[normalem]{ulem}
\usepackage{hyperref}
\hypersetup{colorlinks=true, linkcolor=NavyBlue, citecolor=NavyBlue, urlcolor=NavyBlue}

\titleformat{\section}{\normalsize\bfseries\raggedright}{}{0pt}{}
\titlespacing*{\section}{0pt}{1.3ex plus 0.4ex minus 0.2ex}{0.5ex plus 0.2ex}
\titleformat{\subsection}{\small\bfseries\raggedright}{}{0pt}{}
\titlespacing*{\subsection}{0pt}{0.9ex plus 0.3ex minus 0.2ex}{0.25ex plus 0.1ex}
\makeatletter\renewcommand{\@biblabel}[1]{#1.}\makeatother

\newcommand{\id}{\mathds{1}}
\newcommand{\openone}{\mathds{1}}
\newcommand{\onlinecite}[1]{\citenum{#1}}

\newcommand{\blue}[1]{#1}

\begin{document}

\twocolumn[{\begin{@twocolumnfalse}
\begin{flushleft}
{\LARGE\bfseries System-Size-Independent Entanglement Benchmarking in Untrusted Quantum Networks}\\[0.8em]
{\normalsize
Che-Ming Li$^{1,2,3,*}$, Chien-Ying Huang$^{4,5}$, Shih-Hsuan Chen$^{1,2,3}$, Zhi-En Lu$^{1,2,\dag}$, Cheng-Hsin Yu$^{1,2,\dag}$,
Teh-Lu Liao$^{1}$, Hsin-Pin Lo$^{6}$, Hiroki Takesue$^{6}$, Chih-Sung Chuu$^{7,8}$, and Yueh-Nan Chen$^{9,2,3}$}\\[0.5em]
{\footnotesize\itshape
$^1$Department of Engineering Science, National Cheng Kung University, Tainan 70101, Taiwan.\\
$^2$Center for Quantum Frontiers of Research and Technology, National Cheng Kung University, Tainan 70101, Taiwan.\\
$^3$Research Center for Critical Issues, Academia Sinica, Tainan 711010, Taiwan.\\
$^4$Department of Electrical Engineering, California Institute of Technology, Pasadena, CA 91125, USA.\\
$^5$Institute for Quantum Information and Matter, California Institute of Technology, Pasadena, CA 91125, USA.\\
$^6$Basic Research Laboratories, NTT, Inc., 3-1 Morinosato Wakamiya, Atsugi, Kanagawa 243-0198, Japan.\\
$^7$Department of Physics, National Tsing Hua University, Hsinchu 30013, Taiwan.\\
$^8$Center for Quantum Science and Technology, Hsinchu 30013, Taiwan.\\
$^9$Department of Physics, National Cheng Kung University, Tainan 70101, Taiwan.\\
$^*$Email: cmli@mail.ncku.edu.tw \qquad $^{\dag}$These authors contributed equally to this work.}
\end{flushleft}
\vspace{0.3em}
\noindent\textbf{Benchmarking multipartite entanglement in large quantum networks is hindered by a fundamental tension between device trust and scalability: conventional entanglement witnesses require fully characterized apparatuses at every node, whereas untrusted or device-independent protocols typically demand measurement settings that grow linearly or exponentially with node count, accumulating uncharacterized control and readout artifacts. Here we show that for any connected $q$-colorable $d$-level graph state, certifying genuine multipartite Einstein--Podolsky--Rosen steering and establishing quantitative fidelity lower bounds for multilevel, multipartite, and hyperentangled properties require only $q$ uncharacterized measurement settings in total across untrusted nodes, provided a single pre-designated node performs characterized quantum measurements. \blue{Moreover, its linear operator structure extends directly beyond independent and identically distributed (i.i.d.) assumptions: under causal per-round local-basis randomization, it delivers non-i.i.d.\ finite-sample certification for non-stationary, drifting, and memory-bearing quantum networks with strictly system-size-independent sample complexity.} Using just two settings on a telecom-wavelength four-photon interferometer, we certify steering beyond $10$ standard deviations, diagnose spectral decoherence, and benchmark apparatus trustworthiness. Applying the same two-setting criterion to published photonic, trapped-ion, and superconducting experiments up to $39$ qubits demonstrates that existing quantum processors already surpass classical mimicry in untrusted-node scenarios, establishing a scalable baseline for quantum networking.}
\vspace{0.8em}
\hrule
\vspace{0.8em}
\end{@twocolumnfalse}}]

Quantum networks~\cite{Kimble08,Ritter12,Wehner18} distribute entanglement to enable nonclassical correlations, coordination, and security among distant stations, forming the backbone of a quantum internet~\cite{Jing19,Knaut24}. Characterizing generated entanglement is vital for diagnosing hardware imperfections, optimizing performance, and certifying quantum advantage. State fidelity~\cite{Bourennane04,Guhne09} quantifies how closely an experimental state matches a target entangled state and is widely used across physical implementations~\cite{Pan12,Li15,Lo23,Moses23,Hu25,Cao23} and networking protocols~\cite{Pappa12,McCutcheon16}. However, uncharacterized device imperfections can introduce measurement artifacts, yield misleading fidelity estimates, or allow malfunctioning stations to behave classically; participants therefore often treat remote measurement apparatuses as untrusted~\cite{Li15,Huang19,Lu20}.

Existing verification paradigms face a sharp trade-off between device trust and measurement scalability (Table~\ref{table:paradigms}). Conventional entanglement witnesses, minimal-setting quantum state verification (QSV), and direct fidelity estimation (DFE)~\cite{Bourennane04,Guhne09,Flammia11,LiZhu2026} achieve low measurement overhead only when all $N$ measurement devices are fully characterized. Conversely, fully device-independent (DI) self-testing and Bell tests~\cite{Baccari20,Supic20,Wu22,Zwerger19} remove all device assumptions at the cost of setting overheads scaling at least linearly with $N$, while dishonest-party stabilizer sampling~\cite{Unnikrishnan2022,Colisson2024} requires sampling up to $2^N$ stabilizers in general (or $O(N)$ generators for restricted qubit families). Prior multipartite Einstein--Podolsky--Rosen (EPR) steering criteria~\cite{He13,Armstrong15,Cavalcanti15,Li15} similarly demanded exponential $O(2^N)$ Pauli settings for general graph states~\cite{Lu20}, remained restricted to linear $O(N+1)$-setting star topologies~\cite{Kao24}, or relied on approximate $q\ge 3$ bounds without direct fidelity inversion~\cite{Li15}; recent measurement-unsharpness activation criteria~\cite{Roy2026} likewise do not deliver constant-setting quantitative fidelity lower bounds for general $d$-level or hyperentangled networks. Whether property-specific fidelity benchmarking under untrusted measurements---\blue{including rigorous non-i.i.d.\ finite-sample certification}---can be made strictly independent of node count $N$ has therefore remained an open foundational and practical challenge.

\begin{table*}[t]
\caption{\textbf{Comparison of multipartite quantum-network verification paradigms.} Our $q$-setting hybrid steering benchmark uniquely combines system-size-independent $O(1)$ measurement overhead (for bounded chromatic number $q$), untrusted-node security (up to $N-1$ untrusted nodes), exact quantitative fidelity lower bounds $F_{\mathrm{asmt}}$ for arbitrary $d$-level graph states, scalable extension to $K$-DOF hyperentanglement, \blue{and non-i.i.d.\ finite-sample martingale certification of drifting, memory-bearing networks (time-averaged effective states with strictly $N$- and $d$-independent sample complexity in no-post-selection runs; Supplementary Note~3.1)}. (Ref.~\onlinecite{Roy2026} characterizes measurement-unsharpness activation boundaries rather than constant-setting scaling.)}
\label{table:paradigms}
\begingroup
\renewcommand{\arraystretch}{1.18}
\setlength{\tabcolsep}{0pt}
\centering\footnotesize
\begin{tabular*}{\textwidth}{@{\extracolsep{\fill}}>{\raggedright\arraybackslash}m{3.45cm}ccccc@{}}
\toprule
\textbf{Verification Paradigm} & \textbf{Setting Scaling} & \textbf{Device Trust} & \textbf{Fidelity Bound} & \textbf{Qudit / Hyperent.} & \textbf{\blue{Non-i.i.d.\ Cert.}} \\
\midrule
Entanglement witnesses /\newline QSV / DFE~\cite{Bourennane04,Guhne09,Flammia11,LiZhu2026} & $O(1)$ or random & All $N$ trusted & Yes (trusted) & Yes (trusted) & \blue{QSV (trusted)} \\
DI self-testing / Bell tests\newline\cite{Supic20,Zwerger19} & $\Omega(N)$ to $\exp(N)$ & Fully untrusted (DI) & Yes (near-pure) & Limited scale & \blue{i.i.d.\ / high cost} \\
Dishonest-party stab.\newline sampling~\cite{Unnikrishnan2022,Colisson2024} & $O(N)$ to $O(2^N)$ & $\ge 2$ honest nodes & Honest red.\ state & $d=2$ only & \blue{Yes ($O(N)$--$2^N$)} \\
Prior multipartite steering\newline\cite{He13,Li15,Lu20,Kao24,Roy2026} & $O(N+1)$ or $O(2^N)$ & $\ge 1$ trusted node & Indirect / approx. & $d=2$ / star only & \blue{i.i.d.\ only} \\
\textbf{This work}\newline\textbf{($q$-setting benchmark)} & \textbf{Constant $q$ ($O(1)$)} & \textbf{$\ge 1$ trusted node} & \textbf{Exact $F_{\mathrm{asmt}}$} & \textbf{Arbitrary $d$ \& $K$-DOF} & \textbf{\blue{Yes (time-avg.)}} \\
\bottomrule
\end{tabular*}

\endgroup
\end{table*}

Here we resolve this question by uncovering a system-size-independent nonclassical structure in graph states~\cite{Raussendorf01,Zhou03,Hein04}. For any connected $q$-colorable $d$-level graph state of arbitrary node count $N$, certifying genuine multipartite EPR steering (GMS) and directly obtaining exact quantitative fidelity lower bounds $F_{\mathrm{asmt}}$ require strictly $q$ uncharacterized local measurement settings (LMSs) in total, provided at least one pre-designated node performs trusted quantum measurements. Our witness achieves the exact tight classical--quantum hybrid ceiling $P_{q,c,\beta=0}=q-1+d^{-1/2}$ and simultaneously benchmarks genuine multilevel entanglement (GLE), genuine multipartite entanglement (GME), genuine multipartite multilevel entanglement (GMLE), and GMS, extending directly to $K$-degree-of-freedom ($K$-DOF) hyperentanglement~\cite{Kwiat97,Kai07} using only $q$ untrusted settings per DOF. \blue{Its linear structure also upgrades directly to non-i.i.d.\ martingale certification for drifting, memory-bearing networks with strictly $N$- and $d$-independent statistical margins under causal local-basis randomization.} Experimentally, we validate this two-setting benchmark ($q=2$) on a telecom-wavelength four-photon interferometer and apply it to published photonic~\cite{Li15,Hu25}, trapped-ion~\cite{Moses23}, and superconducting~\cite{Cao23} networks up to $39$ qubits, avoiding accumulated control and readout artifacts while certifying quantum performance beyond classical-node mimicry.

\begin{figure*}[t]
\centering
\includegraphics[width=0.92\textwidth,angle=0]{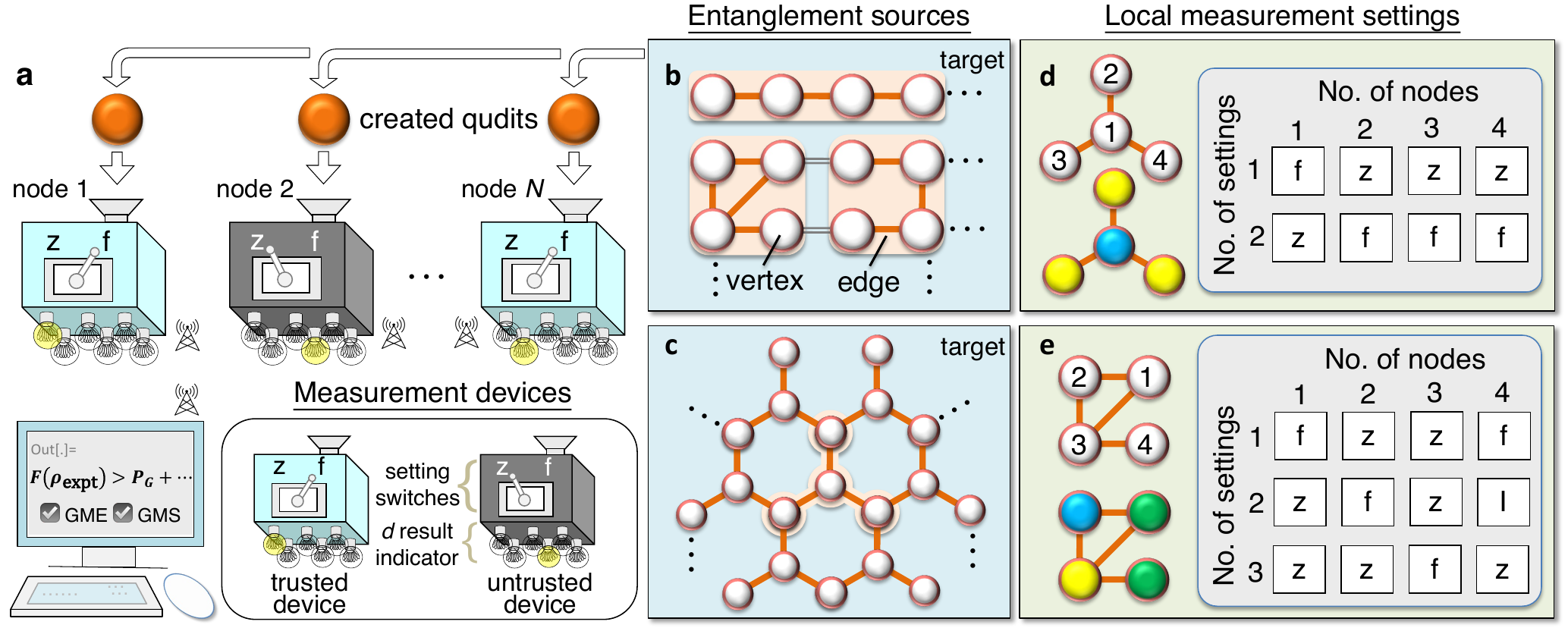}
\caption{\textbf{System-size-independent fidelity benchmarking of entanglement networks using untrusted measurements.} \textbf{a}, Generated networks are benchmarked against target graph states using untrusted local measurement devices at each node, with at least one node performing characterized (trusted) quantum measurements. \textbf{b}, Network states consisting of $d$-level quantum systems (qudits) at the network nodes are generated by universal blind cluster-state sources~\cite{Barz12}. \textbf{c}, Entanglement source for star-graph-state-based quantum computing~\cite{Bell13}. \textbf{d},\textbf{e}, For any $q$-colorable graph state, our witness $W_q>0$ [Eq.~(\ref{wq})] requires only $q$ local measurement settings (LMSs) regardless of the node count $N$, illustrated for $q=2$ (\textbf{d}) and $q=3$ (\textbf{e}). Local measurements in the computational (laboratory) and quantum Fourier bases are denoted by $z$ and $f$, respectively, while $I$ denotes the identity operation for nodes excluded from a given stabilizer measurement setting.}\label{concept}
\end{figure*}

\section*{System-size-independent entanglement benchmarking}

Our measurement scenario reflects standard multipartite entanglement networks~\cite{Kimble08,Ritter12,Wehner18} targeting graph states~\cite{Pan12,Li15,Moses23,Hu25,Cao23} (Fig.~\ref{concept}a). Each $d$-level system (qudit) at a network node is measured locally by an apparatus that may be trusted or untrusted (Fig.~\ref{concept}b,c; Supplementary Note~1). We assume that at least one pre-designated node $i^{*}\in V_{\text{trusted}}$ performs characterized (trusted) quantum measurements free of unmodeled side channels---a minimal per-node trust fraction ($1/N \to 0$) naturally fulfilled by a verifier's calibrated local terminal. \blue{In distributed quantum networks, this single node $i^*$ acts as a structural calibration anchor rather than a relaxation of fully device-independent assumptions: allowing zero trust on the remaining $N-1$ nodes collapses the measurement overhead from linear or exponential scaling to the constant chromatic number $q$.} Under this assumption, a single witness \emph{simultaneously} certifies genuine $N$-node EPR steering and the target entanglement characteristics (ECs) in Table~\ref{table} using only $q$ measurement settings for any connected $q$-colorable graph state under a given coloring ($O(1)$ settings whenever $q=O(1)$), independent of $N$ (Fig.~\ref{concept}d,e):
\begin{equation}
W_q:=P_q-P_{q,c,\beta}>0,\label{wq}
\end{equation}
where
\begin{equation}
P_q=\sum_{m=1}^q\sum_{v^{(2)}_{j},v^{(1)}_{i}=0}^{d-1}\!\!P(v^{(2)}_{j},v^{(1)}_{i}|w_{q,m}),
\label{pq}
\end{equation}
and
\begin{equation}
P_{q,c,\beta}=q-1+\frac{1}{\sqrt{d}}+\beta,
\label{pqcb}
\end{equation}
for $0\leq\beta<q-P_{q,c,\beta=0}=1-1/\sqrt{d}$ (evaluated over valid detection runs---such as deterministic readout shots, heralded events, or post-selected coincidences---under aligned reference bases). Any bounded calibration error $\epsilon_{\mathrm{cal}}$ on $i^*$---directly measurable offline via local detector tomography---is rigorously accounted for by an $N$-independent threshold shift $P_{q,c,\beta} \mapsto P_{q,c,\beta} + q\epsilon_{\mathrm{cal}}$ (defining the calibration-shifted witness) while retaining the same $\gamma$ in Eq.~(\ref{g}), preserving steering soundness and Eq.~(\ref{f}) without false positives (Supplementary Note~1). Whereas earlier graph-state steering criteria used approximate bounds for $q\geq 3$ that could admit false-positive steering claims~\cite{Li15} or required trusted state fidelities to infer steerability, Eq.~(\ref{wq}) establishes the exact, tight classical--quantum bound for arbitrary $q\geq 2$ and directly converts $q$ untrusted settings into rigorous steering certificates and quantitative fidelity lower bounds for all target ECs in Table~\ref{table}. Here, the witness kernel $P_q$ quantifies multipartite correlations of a target graph state $\left|G\right\rangle$ (Supplementary Note~1), where $P(v^{(2)}_{j},v^{(1)}_{i}|w_{q,m})$ is the joint probability of obtaining outcomes satisfying the $m$th correlation condition $w_{q,m}$:
\begin{eqnarray}
w_{q,m}\!: v^{(2)}_{j}\!+\!\sum_{i\in \epsilon(j)}v^{(1)}_{i}\!\doteq 0,\;\forall j\in Y_{m},\; m=1,\dots,q,
\end{eqnarray}
with $v^{(2)}_{j}$ and $v^{(1)}_{i}$ denoting measurement outcomes for the $j$th and $i$th qudits, respectively, and $\doteq$ denoting addition modulo $d$. For the $m$th setting, qudits in the $m$th color set $j\in Y_{m}$ are measured in the quantum Fourier basis (superscript $2$), while their neighbors $i\in \epsilon(j)$ are measured in the computational (laboratory) basis (superscript $1$).

\begin{table}
\caption{\textbf{Target entanglement characteristics (ECs) and fidelity benchmark parameters.} Assessed fidelities [Eq.~(\ref{f})] under $q$ untrusted local measurement settings (LMSs) cover genuine multilevel entanglement (GLE) with Schmidt number $s\geq l$ for $N=2$, $d\geq3$; genuine multipartite entanglement (GME) for $N\geq3$, $d\geq2$; genuine multipartite multilevel entanglement (GMLE) with $s\geq l$ for $N,d\geq3$; and genuine multipartite EPR steering (GMS) for $N\geq3,d=2$ under two types of complete-fidelity LMSs. GMS1 uses $N+1$ LMSs~\cite{Guhne07} for star graph states ($d=2$)~\cite{Kao24}, and GMS2 uses Pauli-observable LMSs for any graph state ($d=2$) beyond $n_c\in\{1,\dots,N-1\}$ classical nodes~\cite{Lu20}. $P_G$ denotes the threshold in $W_G:=F(\rho_{\text{expt}})-P_{G}>0$, and $\beta$ sets $P_{q,c,\beta}$ [Eq.~(\ref{pqcb})] and $\gamma$ [Eq.~(\ref{g})], with $\beta_l=(l-1-\sqrt{d})/d$.}

\centering\footnotesize
\begin{tabular}{@{}lll@{}}
\toprule
\textbf{EC} & $\bm{P_G}$ & $\bm{\beta}$\\
\midrule
GLE~\cite{Terhal00} & $\frac{l-1}{d},\;l\in\{3,4,\dots,d\}$ &$\geq \max(0,\beta_l)$
\\
GME~\cite{Bourennane04,Li10} & $\frac{1}{d}$ & $\geq 0$ \\
GMLE~\cite{Li10} & $\frac{l-1}{d},\;l\in\{3,4,\dots,d\}$ & $\geq \max(0,\beta_l)$\\
GMS1~\cite{Kao24} & $\frac{1+\sqrt{1+4\csc^2(\frac{\pi}{2N})N^{-2}}}{4}$, odd $N$ & 0\\
\ \ \ \ \ & $\frac{1+\sqrt{3}}{4}\approx 0.683$, even $N$ & 0\\
GMS2~\cite{Lu20} & $\frac{1+2^{-n_c/2}\sqrt{4+2^{n_c}}}{4}$  & 0\\
\bottomrule
\end{tabular}
\label{table}
\end{table}

Whenever a network state satisfies Eq.~(\ref{wq}), the fidelity of the detected state $\rho_{\text{expt}}$ automatically surpasses the fidelity threshold $W_G:=F(\rho_{\text{expt}})-P_{G}>0$ for the targeted entanglement characteristics in Table~\ref{table}, regardless of network size. As proven below via steering certification and operator positivity, the created network obeys the quantitative fidelity lower bound
\begin{equation}
F(\rho_{\text{expt}})\geq P_{G}+\frac{1}{\gamma}W_{q},\label{f}
\end{equation}
where
\begin{equation}
\gamma=\frac{q-P_{q,c,\beta}}{1-P_G}\label{g}
\end{equation}
is a positive constant satisfying $0<\gamma\leq 1$, and $W_q$ is evaluated experimentally from Eqs.~(\ref{wq})--(\ref{pqcb}).

Benchmarking via Eq.~(\ref{f}) not only establishes the minimum achievable fidelity,
\begin{equation}
F_\text{asmt}=P_{G}+\frac{1}{\gamma}W_{q},\label{fasmt}
\end{equation}
but also provides four operational advantages:
(B1)~\emph{Entanglement benchmarking.} Satisfying Eq.~(\ref{f}) guarantees that the network meets the fidelity benchmarks required for genuine entanglement and steering properties~\cite{Li10,Li15,Lu20,Kao24} (Table~\ref{table}), going beyond simple fidelity estimation~\cite{Flammia11}.
(B2)~\emph{Scalable benchmarking.} The protocol requires strictly $q$ measurement settings for any $q$-colorable graph state independent of $N$, eliminating artifacts from superfluous settings (two LMSs suffice for any bipartite graph state).
(B3)~\emph{Untrustworthiness tolerance.} Unlike conventional witnesses for GLE~\cite{Li10}, GME~\cite{Toth05,Guhne09}, and GMLE~\cite{Li10,Hu20,Cobucci24} that assume fully characterized apparatuses, our bound remains valid with untrusted measurement devices. In the bipartite limit ($N=2$, $q=2$), our framework reduces to the standard one-sided device-independent (1SDI) steering scenario; while specialized two-basis trusted witnesses~\cite{Bavaresco18}, multi-MUB high-dimensional steering inequalities~\cite{Designolle21}, and numerical semidefinite-programming (SDP) relaxations~\cite{DAlessandro25} can yield tighter bounds for isolated $N=2$ pairs, our purely analytic operator inequality avoids growing SDP complexity and unifies $N=2$ multilevel certification (GLE) with arbitrary $N$-node $d$-level graph networks and $K$-DOF hyperentanglement under strictly $q$ settings (Supplementary Note~2).
(B4)~\emph{Trustworthiness benchmarking.} Equation~(\ref{wq}) acts as a dual trustworthiness test for both state and apparatus. First, it certifies GMS (B1), ruling out classical state mimicry. Second, for a state certified via Eq.~(\ref{wq}), the assessed fidelity~(\ref{f}) sets a necessary condition for the network's measured fidelity to surpass classical mimicry under the untrusted LMSs of GMS1~\cite{Kao24} or GMS2~\cite{Lu20}; if an experimentally measured fidelity falls below this classical threshold despite $W_q>0$, the implemented LMSs themselves fail the trustworthiness benchmark.

\section*{Steering certification and fidelity lower bounds}

To prove Eq.~(\ref{f}), we first show that $W_q>0$ certifies genuine $N$-node EPR steering for any connected $q$-colorable graph state. We maximize $P_q$ over all classical--quantum node partitions and pre-existing classical outcomes: $\max_{V_c,\{v\}_c,\{v\}_q}\sum_{m=1}^q\sum_{v^{(2)}_{j},v^{(1)}_{i}=0}^{d-1}P(v^{(2)}_{j},v^{(1)}_{i}|w_{q,m})$, where $V_c$ denotes the classical vertex set with pre-existing outcomes $\{v\}_c$, and $\{v\}_q$ denotes the outcomes of the remaining quantum nodes. Because the graph is connected, this maximum occurs when an $(N-1)$-node subnetwork is classical while a single quantum node $k$ has neighbors in a single color class ($r=1$) and is measured in the computational basis $\{\ket{v_k}\}=\{\ket{v_k}|v_k=0,1,\dots,d-1\}$ and the quantum Fourier basis $\{\ket{v_k}_{f}\}=\{\hat{f}\ket{v_k}\}$, where $\hat{f}$ is the quantum Fourier transform (Supplementary Note~2). The resulting exact hybrid classical--quantum bound is
\begin{eqnarray}
P_{q,c,\beta=0}&=&q-2+e_{\max}\!\left[\ket{v^{(2)}_k}_{ff}\!\bra{v^{(2)}_k}+\ket{v^{(1)}_k}\!\bra{v^{(1)}_k}\right]\nonumber\\
&=&q-1+\frac{1}{\sqrt{d}},
\end{eqnarray}
where $e_{\max}[\cdot]$ denotes the maximum eigenvalue, and $v^{(2)}_k, v^{(1)}_k$ satisfy the correlation conditions $w_{q,m}$ for the optimal classical strategy $\{v\}_c$. Thus, for $\beta\geq 0$ in Eq.~(\ref{pqcb}), observing $W_q>0$ rules out all hybrid classical--quantum models and certifies genuine multi-node EPR steering. In Table~\ref{table}, $\beta\geq\beta_l$ certifies multilevel-entanglement properties (GLE and GMLE), whereas $\beta=0$ applies otherwise (Supplementary Note~2).

Next, we show that every state detected by $W_q>0$ also satisfies $W_G>0$. On the same $W_q>0$ data, certification operates via two complementary, logically independent layers---neither a device-independent Bell test nor a sequential implication between them (Supplementary Note~1.1.1). In Stage~1 (anti-spoofing steering), since $P_{q,c,\beta}$ bounds all hybrid models with up to $N-1$ classical nodes ($V_c$) and their convex mixtures, $W_q>0$ rules out pure classical mimicry and certifies native $q$-setting steering in the observed correlations. Independently, in Stage~2 (quantitative fidelity diagnostics), the network source prepares an underlying $N$-qudit physical state $\rho_{\text{phys}}$ prior to measurement, and all $N$ stations perform local (non-joint) quantum measurements whose imperfections are dual to basis-independent local completely positive trace-preserving (CPTP) channels $\Lambda_i$, yielding the effective state $\rho_{\text{expt}} = \bigl(\bigotimes_{i \notin V_{\text{trusted}}} \Lambda_i \otimes \id_{\text{trusted}}\bigr)(\rho_{\text{phys}})$ (or convex mixtures $\bar{\rho}_{\text{expt}}$ over shared randomness). Within this quantum state space, the bound follows from the operator inequality $\Omega=\gamma_q\mathcal{W}_G-\mathcal{W}_q\geq 0$, where $\mathcal{W}_q$ and $\mathcal{W}_G=\ket{G}\!\bra{G}-P_G\openone$ denote the canonical witness operators corresponding to $W_q$ and $W_G$, respectively, and $\gamma_q>0$. Whenever $\text{Tr}[\mathcal{W}_q\rho_\text{expt}]>0$, $\Omega\geq 0$ implies $F(\rho_{\text{expt}})>P_G$ and yields Eq.~(\ref{f}): $\ket{G}\!\bra{G}\geq P_G\openone+\gamma^{-1}\mathcal{W}_q$. Because both $\mathcal{W}_q$ and $\mathcal{W}_G$ are diagonal in the $d$-level graph-state basis, $\Omega$ is diagonal as well; setting $\gamma_q=\gamma$ [Eq.~(\ref{g})] ensures that all diagonal entries of $\Omega$ are nonnegative for every threshold $P_G \leq d^{-1/2}+\beta$ in Table~\ref{table}, independent of $N$ (Supplementary Note~3). By entanglement and steering monotonicity under local operations, certifying Eq.~(\ref{f}) for $\rho_{\text{expt}}$ using $q$ untrusted settings guarantees that $\rho_{\text{phys}}$ possesses at least the same entanglement properties and meets the fidelity benchmark for full multi-setting protocols (GMS1 and GMS2). Furthermore, this two-setting benchmark exhibits robust white-noise tolerance across $N$ and $d$ (Supplementary Note~3 and Supplementary Fig.~3).

\blue{Because our operator inequality is purely linear, this same two-layer benchmark extends directly to non-i.i.d., drifting, and memory-bearing networks without extra settings or optimization (Supplementary Note~3.1). Over a pre-specified number $M$ of sequential no-post-selection trials (rounds $t=1,\dots,M$, initiated prior to setting choice by scheduled state preparation or auxiliary heralding) under intra-round no-communication among stations, once each round-$t$ state and device configuration are fixed, $i^*$ uniformly draws $m_t \in \{1,\dots,q\}$ and dispatches strictly each node's local basis input $b_{j,t}\in\{z,f,I\}$ via private channels without revealing $m_t$. Defining the empirical calibration-shifted witness $\hat{W}_q' := \frac{q}{M}\sum_{t=1}^M X_t - P_{q,c,\beta} - q\epsilon_{\mathrm{cal}}$ from pass indicators $X_t\in\{0,1\}$ (scoring no-clicks as $0$) and the statistical margin $\varepsilon_{\mathrm{stat}} := q\sqrt{\ln(1/\delta)/(2M)}$ at pre-specified confidence $1-\delta$, an Azuma--Hoeffding martingale bound independently establishes Stage~1 non-i.i.d.\ steering soundness (bounding the non-classical round fraction) and, under basis-independent drifting local channels $\Lambda_{i,t\mid\mathcal{F}_{t-1}}$ (conditioned on the pre-round history $\mathcal{F}_{t-1}$), the Stage~2 time-averaged fidelity bound $F(\bar{\rho}_{\text{expt}}^{(M)}) \ge P_G + \gamma^{-1}(\hat{W}_q' - \varepsilon_{\mathrm{stat}})$ for the time-averaged state $\bar{\rho}_{\text{expt}}^{(M)} := \frac{1}{M}\sum_{t=1}^M \rho_{\text{expt},t}$ (of round-$t$ effective states $\rho_{\text{expt},t}$) with strictly $N$- and $d$-independent sample complexity.}

\section*{Extension to multi-DOF hyperentanglement}

The same two-layer benchmark extends directly from a single DOF to $K$-DOF hyperentanglement~\cite{Vallone08,Li10} using only $q$ untrusted settings per DOF. For a target state $\ket{\text{HE}}$ of $N$-qudit $q$-colorable graph states with local dimensions $d_k$ ($k=1,\dots,K$; independently colorable across DOFs), we define the linear witness $W_{q,\text{HE}}:=P_{q,\text{HE}}-P_{q,c,\beta}/q>0$, where $P_{q,\text{HE}}$ is the simultaneous cross-DOF stabilizer pass rate averaged uniformly over settings $\mathbf{m}\in\{1,\dots,q\}^K$ and $P_{q,c,\beta}$ uses $d=\min_{k}\{d_{k}\}$ in Eq.~(\ref{pqcb}). In Stage~1, by linearity and convexity, any $(K-n)$-DOF hybrid model ($1\leq n<K$) obeys $P_{q,\text{HE}} \leq P_{q,c,\beta}/q$, so $W_{q,\text{HE}}>0$ certifies genuine $K$-DOF steering in the observed correlations. Independently, in Stage~2, under the DOF-factorized local quantum-measurement model ($\Lambda_i=\bigotimes_{k=1}^K \Lambda_{i,k}$ acting on a source-prepared $K$-DOF physical state $\rho_{\text{phys}}$ without cross-DOF crosstalk), $P_{q,\text{HE}}=\mathrm{Tr}\bigl[\bigotimes_{k=1}^{K}(q^{-1}\mathcal{P}^{(k)}_{q})\,\rho_{\text{expt}}\bigr]$ (reducing to the marginal product $\prod_{k=1}^{K}(P^{(k)}_{q}/q)$ for cross-DOF product states while remaining strictly free of cross-DOF mixing bias for arbitrary correlated states, with $\mathcal{P}^{(k)}_{q}$ the kernel of Eq.~(\ref{pq}) at $d=d_{k}$). Then $W_{q,\text{HE}}>0$ implies $W_{\text{HE}}:=F(\rho_{\text{expt}})-P_{\text{HE}}>0$~\cite{Vallone08,Li10} ($P_{\text{HE}}=\max_{k}\{1/d_{k}\}$ bounding biseparable states across DOFs) and yields
\begin{equation}
F(\rho_{\text{expt}})\geq P_{\text{HE}}+\frac{1}{\gamma_{\text{HE}}}W_{q,\text{HE}},\label{fh}
\end{equation}
with $\gamma_{\text{HE}}=(1-P_{q,c,\beta}q^{-1})/(1-P_{\text{HE}})$; both layers likewise upgrade directly to $N$-, $d_k$-, and $K$-independent non-i.i.d.\ martingale certification (Supplementary Note~4).

\begin{figure}[t]
\centering
\includegraphics[width=\columnwidth,angle=0]{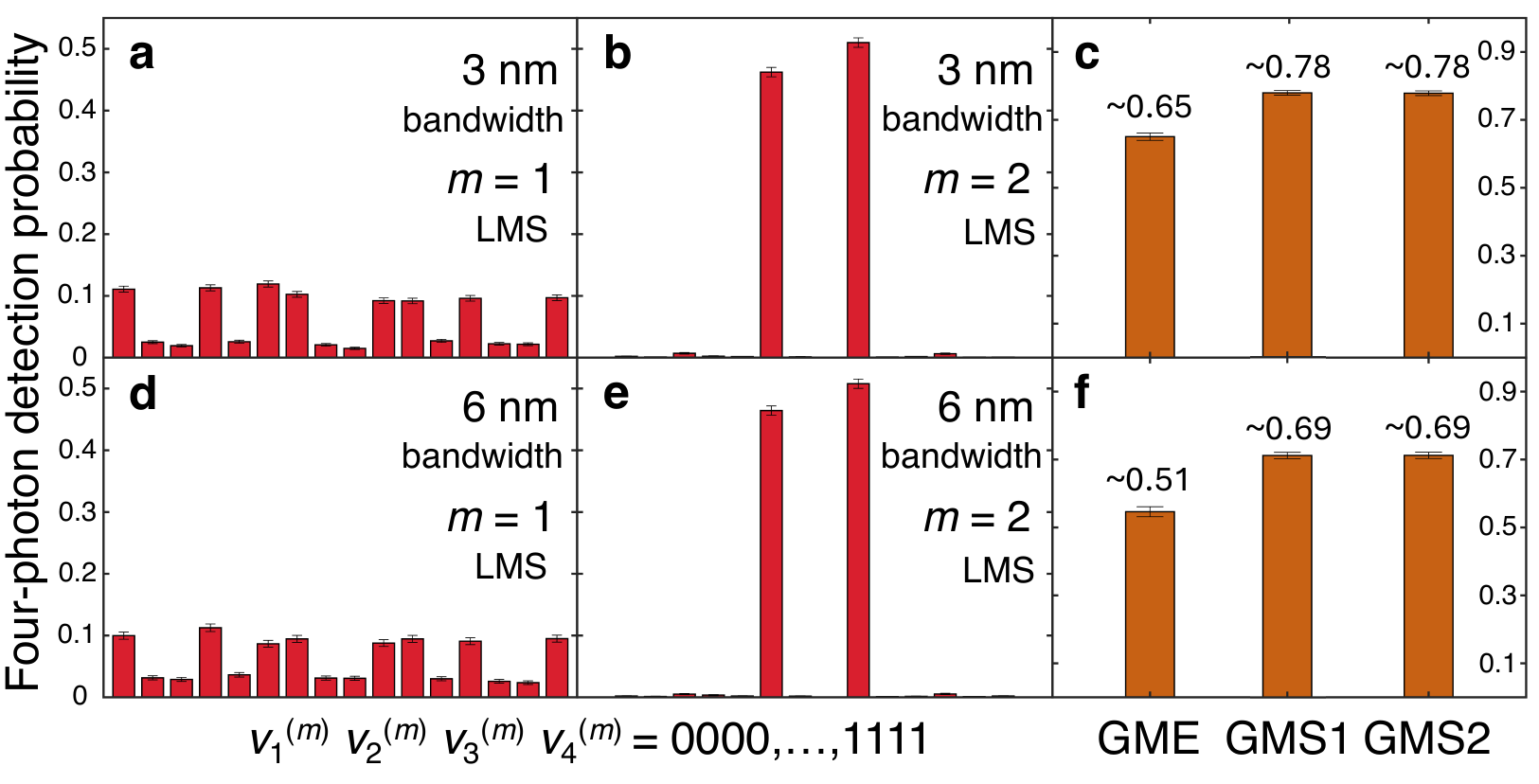}
\caption{\textbf{Fidelity benchmarking for experimental four-photon entanglement.} \textbf{a},\textbf{b},\textbf{d},\textbf{e}, Measured outcome probabilities $v_{1}^{(m)}v_{2}^{(m)}v_{3}^{(m)}v_{4}^{(m)}$ for the two local measurement settings (LMSs) of the polarization analyzers ($m=1,2$; Supplementary Note~5) at pump bandwidths (FWHM) of $3\;\mathrm{nm}$ (\textbf{a},\textbf{b}) and $6\;\mathrm{nm}$ (\textbf{d},\textbf{e}). \textbf{c},\textbf{f}, Corresponding assessed fidelity lower bounds $F_{\mathrm{asmt}}$ [Eq.~(\ref{fasmt})] for GME, GMS1, and GMS2 at $3\;\mathrm{nm}$ (\textbf{c}, $W_q=0.0883\pm0.0084>0$, $>10\sigma$, fourfold rate $\approx 2.34\;\mathrm{Hz}$ at $1\;\mathrm{W}$ pump power) and $6\;\mathrm{nm}$ (\textbf{f}, $W_q=0.0069\pm0.0123$, statistically inconclusive), capturing the interferometer's improved purity under narrower pump filtering~\cite{Lo26}. An optional five-setting fidelity cross-check at $3\;\mathrm{nm}$ yields $F(\rho_{\text{expt}})=0.8119\pm0.0032 > F_{\mathrm{asmt}}=0.7786\pm0.0091$ under GMS1 and GMS2, verifying apparatus trustworthiness via benefit~(B4).}
\label{Exptresults}
\end{figure}

\section*{Experimental four-photon benchmarking}

We first apply Eq.~(\ref{f}) and benefits~(B1)--(B4) to diagnose and optimize a telecom-wavelength four-photon interferometer generating states targeting a four-qubit Greenberger--Horne--Zeilinger (GHZ) state ($q=2$, locally equivalent to a four-qubit star-graph state; Methods, Supplementary Note~5, and Supplementary Fig.~4). Using strictly two LMSs on two polarization-Sagnac entangled-pair sources fused at a polarizing beam splitter, we evaluate the witness kernel $P_q$ [Eq.~(\ref{pq})] from the measured fourfold detection probabilities (Fig.~\ref{Exptresults}). At a $3\;\mathrm{nm}$ pump bandwidth (FWHM), we obtain $W_q=0.0883\pm0.0084>0$, certifying genuine four-photon EPR steering by more than $10$ standard deviations and ruling out classical-node mimicry. \blue{Rather than targeting a record qubit count, this four-photon implementation serves as a controlled hardware stress test designed to probe fault-detection sensitivity (resolving spectral degradation from $3\;\mathrm{nm}$ to $6\;\mathrm{nm}$) and cross-check measurement trustworthiness against independent five-LMS benchmarks.} Higher-order multipair emissions and optical phase noise in the post-selected interferometer strictly degrade the measured correlation probabilities in $P_q$, ensuring conservative bounds without false positives. Equation~(\ref{fasmt}) yields minimum assessed fidelities $F_{\mathrm{asmt}} = 0.6507\pm 0.0143$ (GME) and $0.7786\pm 0.0091$ (GMS1 and GMS2; Fig.~\ref{Exptresults}c).

To test benefit~(B4), an optional five-LMS fidelity check at $3\;\mathrm{nm}$ (Methods and Supplementary Fig.~5) yields $F(\rho_{\text{expt}})=0.8119\pm0.0032 > F_{\mathrm{asmt}}=0.7786\pm0.0091$ under GMS1 and GMS2, confirming state and apparatus trustworthiness. Beyond trustworthiness testing, $\Delta F_{\text{asmt}}=\Delta W_q/\gamma$ provides a practical tool for experimental shot-budgeting and fault diagnostics. Although $q=2$ settings alone establish certification, finite-shot fluctuations $\Delta W_q$ are amplified by $1/\gamma\ge 1$ ($\approx 1.7\times$ for GME), requiring clear $>1\sigma$ significance. As a negative control, broadening the pump to $6\;\mathrm{nm}$ degrades spectral purity~\cite{Lo26} and drops $W_q$ from $>10\sigma$ to $0.0069\pm0.0123$ (Fig.~\ref{Exptresults}d--f): despite marginally positive central values, lying within $1\sigma$ of zero precludes certification, confirming false-positive immunity and real-time decoherence sensitivity.

\begin{table}
\caption{\textbf{Cross-platform fidelity benchmarking of reported experimental networks.} Assessed fidelities $F_\text{asmt}$ and certified entanglement characteristics (ECs) obtained via Eq.~(\ref{f}) with two measurement settings ($q=2$). For photonic and trapped-ion experiments, $W_q>0$ directly confirms nonclassical steering and yields $F_\text{asmt}$. Asterisks ($*$) denote feasibility projections for superconducting qubits (SCQs) inferred from reported direct fidelity estimation (DFE) benchmarks under GMS2 (Methods and Supplementary Note~6).}

\centering{\footnotesize
\setlength{\tabcolsep}{3.5pt}
\begin{tabular}{@{}lllll@{}}
\toprule
\textbf{System} & $\bm{(d,N)}$ & $\bm{W_q}$ & $\bm{F_\text{asmt}}$ & \textbf{EC}\\ \midrule
Photon~\cite{Li15}& $(2,4)$  &  $0.1758\pm0.0049$   & $0.8001\pm0.0084$      & GME\\
(cluster)                &              &                                       & $0.8733\pm0.0053$      & GMS2\\
Ion~\cite{Moses23}& $(2,20)$ & $0.1469\pm0.1068$ & $0.7508\pm0.1823$      & GME\\
(star)                      &                &                                  & $0.8420\pm0.1155$      & GMS1\\
                   &                  &                                     & $0.8420\pm0.1155$      & GMS2\\
                   & $(2,32)$               & $0.1091\pm0.1066$  & $0.6862\pm0.1820$              &GME\\
                   &                            &                                    & $0.8011\pm0.1154$     & GMS1\\
                    &                  &                                     & $0.8011\pm0.1154$      & GMS2\\
Photon~\cite{Hu25}& $(3,3)$  & $0.182\pm0.016$        & $0.849\pm0.016$         & GMLE\\
(star)                       & $(3,4)$ &  $0.174\pm0.029$        & $0.841\pm0.029$         & GMLE\\
SCQ~\cite{Cao23}$^*$ &  &  &  & \\
(1-D cluster)& $(2,39)$ & $0.0801\pm0.0395$ & $0.6367\pm0.0674$      & GME\\
&                &                                                    & $0.7697\pm0.0428$      & GMS2\\
(2-D cluster)& $(2,23)$               & $0.0426\pm0.0041$  & $0.5727\pm0.0070$              &GME\\
                    &                            &                                    & $0.7291\pm0.0044$     & GMS2\\
\bottomrule
\end{tabular}}
\label{table2}
\end{table}

\section*{Cross-platform benchmarking of large-scale networks}

We next apply Eq.~(\ref{f}) across diverse hardware architectures by re-evaluating published experimental data for $q=2$ graph-entangled networks (Table~\ref{table2}, Methods, and Supplementary Note~6). \blue{Because existing large-scale processors were originally certified under full-trust or scaling-overhead protocols, unified cross-platform re-benchmarking is essential to test---without repeating costly native experiments---whether current hardware already crosses the untrusted-network steering threshold under a common constant-$q$ yardstick. In Table~\ref{table2}, we map previously reported experimental statistics onto $W_q$ and $F_{\mathrm{asmt}}$ while explicitly distinguishing direct data re-evaluations from model-based feasibility projections (marked with asterisks).} Using published outcomes from two measurement settings (conditioned on standard post-selection in photonic setups and reflecting shot-budget allocation across phase settings in trapped-ion chains), we confirm $W_q>0$ [Eq.~(\ref{wq})] for photonic four-qubit cluster states~\cite{Li15}, photonic three- and four-qutrit star-graph states~\cite{Hu25}, and $20$- and $32$-qubit trapped-ion GHZ states~\cite{Moses23}, directly certifying GME, GMS1, GMS2 (beyond $n_c=1$ classical-node mimicry), and GMLE via Eq.~(\ref{fasmt}). For the $20$- and $32$-ion chains~\cite{Moses23}, concentrating the fixed shot budget onto our two canonical settings rather than distributing it across $N$ parity-oscillation phases would substantially narrow the statistical error bars.

For large-scale superconducting qubit (SCQ) networks~\cite{Cao23}---where 1-D ($N=39$) and 2-D ($N=23$) cluster states were originally characterized via random-Pauli DFE~\cite{Flammia11}---both reported fidelities surpass the GMS2 threshold $P_G\approx 0.6830$ ($n_c=1$, Table~\ref{table}). Because our two canonical stabilizer LMSs form a direct subset of the Pauli observables sampled in DFE, the asterisked entries in Table~\ref{table2} provide model-compatible feasibility projections inferred from the reported DFE benchmarks, yielding $W_q>0$ and corresponding GME lower bounds $F_{\mathrm{asmt}}$ without invoking extra hardware assumptions beyond the published data. Crucially, whereas the original multi-dozen-qubit trapped-ion~\cite{Moses23} and superconducting~\cite{Cao23} studies assumed fully characterized measurement apparatuses, our unified re-evaluation establishes---for the first time without additional hardware requirements---that existing large-scale quantum processors already surpass hybrid classical--quantum steering ceilings against untrusted remote nodes. Together with our controlled four-photon stress test ($>10\sigma$ certification, $6\;\mathrm{nm}$ negative control, and B4 apparatus verification), this dual-track validation confirms large-scale applicability, false-positive immunity, and real-time diagnostic sensitivity.

\section*{Discussion}

Our results reveal a sharp scalability phase transition in untrusted quantum-network verification: granting calibration trust to just a single pre-designated node (a vanishing per-node trust fraction $1/N \to 0$) collapses the measurement overhead required for quantitative, property-specific fidelity benchmarking from $\Omega(N)$ or $O(2^N)$ down to the graph chromatic number $q$. Operationally, aligned reference bases play a strictly fail-safe role in this framework. Once the trusted terminal $i^*\in V_{\mathrm{trusted}}$ maintains local calibration (with any bounded residual error $\epsilon_{\mathrm{cal}}$ absorbed into the shifted threshold $P_{q,c,\beta}+q\epsilon_{\mathrm{cal}}$), arbitrary uncalibrated phase or rotational offsets on the remaining $N-1$ untrusted nodes act as local CPTP channels $\Lambda_i$, conservatively lowering $W_q$ and $F_{\mathrm{asmt}}$ without inflating the classical ceiling or inducing false positives. Moreover, as derived in Supplementary Note~3, the benchmark sustains a substantial passive capture window without active recalibration: ideal bipartite ($q=2$) networks tolerate arbitrary three-dimensional $\mathrm{SU}(2)^{\otimes N}$ local tilts with angles $\delta\theta_j$ satisfying $\sum_{j=1}^{N}\delta\theta_j < \pi/4$ ($45^\circ$, accommodating typical $0.05^\circ\text{--}0.3^\circ$ per-qubit residuals across dozens of nodes), our $3\;\mathrm{nm}$ four-photon parameters maintain $>3\sigma$ certification under simultaneous per-node azimuthal offsets up to $|\delta\phi|\approx 15.8^\circ$ ($18.7^\circ$ to $W_2=0$), and collective common-mode azimuthal drifts $\sum_{j=1}^N\delta\phi_j$ on star-graph (GHZ) networks can be compensated locally at $i^*$ alone, yielding $N$-independent azimuthal tolerance. Because computational and phase references are natively stabilized in superconducting processors, trapped-ion chains, neutral-atom arrays, and phase-locked photonic chips~\cite{Wang18,Bao23}, our $q$-setting criterion establishes the minimal-overhead canonical baseline for scalable hardware. \blue{Coupled with its $N$- and $d$-independent non-i.i.d.\ martingale guarantee under causal local-basis randomization, the same constant-$q$ protocol seamlessly bridges quasi-static laboratory diagnostics and rigorous certification of drifting, memory-bearing networks across platforms.}

Looking ahead, our constant-overhead graph-coloring structure opens three promising directions for quantum internet architectures. First, combining multiport integrated photonic interferometers~\cite{Wang18,Bao23} with our $K$-DOF witness [Eq.~(\ref{fh})] offers a direct experimental route to constant-setting certification of high-dimensional ($d\ge 3$) and hyperentangled network states without accumulating multi-setting optical losses. Second, extending this $q$-coloring principle beyond aligned reference frames to reference-frame-independent protocols---invariant under uncalibrated azimuthal $\mathrm{U}(1)^{\otimes N}$ fiber drifts or arbitrary three-dimensional $\mathrm{SU}(2)^{\otimes N}$ rotations in free-space satellite links---and \blue{extending beyond basis-independent local channels to interleaved unmeasured-output certification and composable security against arbitrary basis-dependent adversarial memories} will broaden applicability to unstabilized long-distance links. Finally, embedding constant-setting steering and fidelity diagnostics directly into measurement-based, distributed, and blind quantum computation protocols could provide real-time, resource-efficient verification of fault-tolerant topological cluster states at scale.

\section*{Methods}

\subsection*{Experimental four-photon setup}
A Ti:Sapphire pulsed laser ($775\;\mathrm{nm}$, $130\;\mathrm{fs}$ pulse duration, $76\;\mathrm{MHz}$ repetition rate, tunable to $3\;\mathrm{nm}$ or $6\;\mathrm{nm}$ FWHM) pumps two polarization-Sagnac interferometers (PSI-1 and PSI-2) containing periodically poled KTP crystals via type-II spontaneous parametric down-conversion (Supplementary Note~5 and Supplementary Fig.~4). Each source generates polarization-entangled singlet-like pairs $\ket{\Psi^-}=(\ket{H}_s\ket{V}_i-\ket{V}_s\ket{H}_i)/\sqrt{2}$ at $\approx 14{,}000$ pairs~$\mathrm{s}^{-1}$ with $\approx 98\%$ fidelity at $1\;\mathrm{W}$ average pump power. Signal and idler photons are spectrally filtered by $1\;\mathrm{nm}$ ($1.7\;\mathrm{nm}$ FWHM) and $3\;\mathrm{nm}$ ($6.8\;\mathrm{nm}$ FWHM) bandpass filters, respectively, and coupled into single-mode fibers. Temporal indistinguishability of the two signal photons at the polarizing beam splitter (PBS) fusion gate is matched via a mechanical delay line, and post-selected fourfold coincidences are rotated into $\ket{\mathrm{GHZ}}=(\ket{HVVH}+\ket{VHHV})/\sqrt{2}$ using waveplates. Polarization states are analyzed by quarter-wave plate, half-wave plate, and fiber-PBS modules detected with superconducting nanowire single-photon detectors (SNSPDs; ID Quantique ID281) and counted by a multichannel coincidence logic unit (UQDevices Logic16).

\subsection*{Two-setting witness and five-setting fidelity cross-check}
Because $\ket{\mathrm{GHZ}}=(I_1\otimes F_2\otimes F_3\otimes\hat{f}_4)\ket{\mathrm{Star}}$ (for the four-qubit star-graph state $\ket{\mathrm{Star}}$, with identity $I_1$ and $F_k=X_k\hat{f}_k$ using Pauli-$X_k$), the canonical two-setting star-graph witness transforms into two global polarization settings $(1111)$ and $(2222)$ (computational $\{\ket{H},\ket{V}\}$ and diagonal $\{\ket{+},\ket{-}\}$ bases, respectively), giving the witness kernel $\tilde{P}_2$ and classical ceiling $\tilde{P}_{2,c,\beta=0}=1+1/\sqrt{2}$ (Supplementary Note~5). Summing the correlated fourfold probabilities in Fig.~\ref{Exptresults} yields $\tilde{P}_2=1.7954\pm0.0084$ ($\tilde{W}_2=0.0883\pm0.0084$) at $3\;\mathrm{nm}$ and $\tilde{P}_2=1.7140\pm0.0123$ ($\tilde{W}_2=0.0069\pm0.0123$) at $6\;\mathrm{nm}$, with uncertainties propagated linearly as $\Delta F_{\mathrm{asmt}}=\Delta\tilde{W}_2/\gamma$ ($\gamma=0.5858$ for GME; $\gamma=0.9240$ for GMS1 and GMS2). For the optional (B4) trustworthiness cross-check at $3\;\mathrm{nm}$, the projector $\ket{\mathrm{GHZ}}\!\bra{\mathrm{GHZ}}$ is decomposed into five local measurement settings~\cite{Guhne07} (Supplementary Note~5 and Supplementary Fig.~5), yielding $F(\rho_{\mathrm{expt}})=0.8119\pm0.0032$.

\subsection*{Cross-platform experimental data re-evaluation}
Full step-by-step mappings from published observables to Table~\ref{table2} are detailed in Supplementary Note~6. For the photonic four-qubit cluster state~\cite{Li15}, $P_2=1.8829\pm0.0049$ is extracted directly from the measured two-setting stabilizer correlation sum. For the $20$- and $32$-qubit trapped-ion GHZ states~\cite{Moses23}, $P_2=P_Z+P_X$ combines the published computational-basis population sum $P_Z$ with the single $X^{\otimes N}$ parity-oscillation point ($\theta_N=\pi$). For the three- and four-qutrit photonic GHZ states~\cite{Hu25}, the reported two-basis witness kernels ($P_2=1.849\pm0.016$ and $1.841\pm0.029$) are evaluated at $\beta_l=(2-\sqrt{3})/3$ and $P_G=2/3$ ($\gamma=1$) to certify full-dimensional GMLE ($s=3$). For the $39$-qubit 1-D and $23$-qubit 2-D superconducting cluster states~\cite{Cao23}, the reported DFE fidelities ($0.7697\pm0.0428$ and $0.7291\pm0.0044$) are mapped via $W_2=\gamma_{\mathrm{GMS2}}[F_{\mathrm{asmt}}(\mathrm{GMS2})-P_G(\mathrm{GMS2})]$ to project minimum two-setting witness values and GME bounds.

\section*{Data availability}
All data supporting the findings of this study are available within the paper and its Supplementary Information. Source fourfold coincidence counts from the four-photon experiment are available from the corresponding author upon reasonable request.

\section*{Code availability}
The numerical analysis scripts used to evaluate the experimental probabilities, witness bounds, and noise-robustness calculations are available from the corresponding author upon reasonable request.

\section*{Acknowledgements}
We thank H. Lu, Y.-A. Chen, and J.-W. Pan for their valuable discussions on genuine multipartite EPR steerability and experimental entanglement networks, which motivated our research and extended our previous work~\cite{Li10,Li15,Lu20} to this study. This work was partially supported by the National Science and Technology Council, Taiwan, under Grant Numbers NSTC 114-2112-M-006-016-MY3 and NSTC 114-2119-M-007-012.

\section*{Competing interests}
The authors declare no competing interests.

\section*{Additional information}
Supplementary Information is available for this paper. Correspondence and requests for materials should be addressed to C.-M.L.

\end{document}

\begin{center}
{\Large\bfseries Supplementary Information for:\\[0.3em]
System-Size-Independent Entanglement Benchmarking in Untrusted Quantum Networks}\\[1.0em]
\end{center}

\vspace{0.2em}
\noindent\textbf{Overview.} {\small This Supplementary Information provides full theoretical and experimental details supporting the main text. First, we review the graph-state measurement scenario, formalize the two-layer hybrid steering trust boundary and single-terminal calibration-error robustness ($+q\epsilon_{\mathrm{cal}}$), and summarize graph-state preliminaries. Next, we prove that for any connected $q$-colorable graph state, $W_q>0$ certifies genuine $N$-node Einstein--Podolsky--Rosen (EPR) steering using $q$ local measurement settings (LMSs), beginning with a concrete example before establishing the general bound. Independently, within the physical local quantum-measurement model, we derive the quantitative fidelity lower bound for genuine multilevel entanglement (GLE), genuine multipartite entanglement (GME), genuine multipartite multilevel entanglement (GMLE), and genuine multipartite EPR steering (GMS) across complete-fidelity LMSs, and analyze its non-i.i.d.\ finite-sample martingale certification, $q=2$ noise robustness, and residual reference-frame misalignment tolerance. We then extend both certification layers to $K$-degree-of-freedom ($K$-DOF) hyperentanglement via a linear simultaneous-pass-rate witness requiring $q$ untrusted settings per DOF, including its $K$-DOF non-i.i.d.\ martingale upgrade. Finally, we detail the telecom-wavelength four-photon experiment (including the optional five-LMS fidelity cross-check) and provide step-by-step derivations for the cross-platform network benchmarks in Table~3 of the main text.}

\vspace{0.15em}
\noindent{\small\textit{Notation convention:} Equations in this Supplementary Information are numbered (S1)--(S59) to distinguish them unambiguously from Eqs.~(1)--(9) in the main text; figures and sections are labeled Supplementary Figs.~1--5 and Supplementary Notes~1--6, respectively.}

\vspace{-0.6em}
{\setstretch{0.92}\small\tableofcontents}
\vspace{0.5em}
\hrule
\clearpage

\section{Fidelity benchmarking for graph-entangled networks}

\subsection{Untrusted local measurements for fidelity benchmarking}

Fidelity benchmarking of generated networks against the target entanglement of graph states in our formalism is performed using practical, untrusted local measurement devices at each node, provided that at least one node performs characterized (trusted) quantum measurements [see Fig.~1a in the main text]. The network states typically consist of $d$-level quantum systems (qudits) at the network nodes and are generated, for example, by universal blind cluster-state sources for blind quantum computing~\cite{Barz12} (composed of four-qubit graph-state modules connected via teleportation) or by star-graph-state sources for measurement-based quantum computing~\cite{Bell13} for $d=2$ (built from multiple four-qubit star-graph states). See Fig.~1b,c in the main text.

For any targeted $q$-colorable graph state, our fidelity benchmarking uses the witness $W_q>0$ [Eq.~(1) in the main text] and requires only $q$ local measurement settings (LMSs) in total, regardless of the number of nodes. As illustrated in Fig.~1d,e of the main text for the $q=2$ and $q=3$ cases, respectively, local measurements in the computational (laboratory) and quantum Fourier bases are denoted by $z$ and $f$, respectively, whereas $I$ denotes the identity operation when a node is not involved in the $m$th correlation condition. As shown in Eq.~(1) in the main text, the generated networks achieve fidelities bounded by Eq.~(5) that meet the benchmark for the desired entanglement properties listed in Table~2 in the main text.

\subsubsection{Two-layer hybrid steering model and trust boundary}

Within our framework, the trusted node $i^{*} \in V_{\text{trusted}}$ is pre-designated prior to data analysis based on hardware characterization (e.g., local detector tomography~\cite{Lundeen09}) to prevent post-selection bias, and its local measurement bases are free of unmodeled side channels. Under aligned reference bases, the same $W_q > 0$ criterion is interpreted through two complementary, logically independent layers---anti-spoofing steering certification versus quantitative hardware diagnostics, rather than a sequential logical implication between them---unified across both quasi-static fixed-setting laboratory diagnostics (over valid detection runs such as deterministic readout shots, heralded events, or post-selected coincidences) and randomized no-post-selection non-i.i.d.\ certification (Supplementary Note~3.1):
\begin{enumerate}
\item \emph{Stage~1 (anti-spoofing steering certification; excluding pure hybrid classical mimicry):} Observing $W_q > 0$ [Eq.~(1) in the main text] rules out every hybrid classical--quantum partition containing up to $N-1$ classical nodes that mimic outcomes using pre-existing classical data (as well as arbitrary convex mixtures thereof), thereby certifying genuine $N$-node EPR steering in the observed correlations~\cite{Wiseman07,He13,Li15}.
\item \emph{Stage~2 (quantitative fidelity diagnostics under basis-independent local channels):} Independently of Stage~1, under the physical local quantum-measurement model in which the network source prepares an underlying $N$-qudit physical state $\rho_{\text{phys}}$ prior to local readout, and all $N$ spatially separated stations execute local (non-joint) quantum measurements whose uncharacterized imperfections, losses, or misalignments are dual to basis-independent local completely positive trace-preserving (CPTP) channels $\Lambda_i$ (or round-dependent channels $\Lambda_{i,t\mid\mathcal{F}_{t-1}}$ conditioned on the pre-round history $\mathcal{F}_{t-1}$ in drifting non-i.i.d.\ runs; Supplementary Note~3.1), the observed correlations are governed by an effective $N$-qudit density operator $\rho_{\text{expt}} = \bigl(\bigotimes_{i \notin V_{\text{trusted}}} \Lambda_i \otimes \id_{\text{trusted}}\bigr)(\rho_{\text{phys}})$ (where $\id_{\text{trusted}}$ is the identity map on the trusted node(s)) on which the quantitative fidelity lower bound [Eq.~(5) in the main text] is evaluated.
\end{enumerate}

\subsubsection{Calibration-error robustness on the trusted terminal $i^*$}

\emph{Purpose and connection to the main text.}---In the main text [immediately following Eq.~(3) and in the Discussion], we state that any bounded residual calibration error $\epsilon_{\mathrm{cal}}$ on the single pre-designated trusted terminal $i^* \in V_{\mathrm{trusted}}$ is rigorously accounted for simply by shifting the classical threshold $P_{q,c,\beta} \mapsto P_{q,c,\beta} + q\epsilon_{\mathrm{cal}}$. The purpose of this subsection is to establish this claim rigorously for both certification stages: we prove that this simple $+q\epsilon_{\mathrm{cal}}$ shift (i)~preserves genuine multipartite EPR steering soundness in Stage~1, and (ii)~preserves the quantitative fidelity lower bound in Eqs.~(5)--(7) of the main text in Stage~2 using the \emph{original} constant $\gamma$, without requiring the perturbed witness operator to remain diagonal in the graph-state basis and without degrading the system-size-independent $O(1)$ scaling.

\emph{Local calibration-error model.}---In realistic experiments, local detector tomography~\cite{Lundeen09} characterizes the actual POVM elements $\tilde{E}^{(1)}_{v}$ and $\tilde{E}^{(2)}_{v}$ implemented on $i^*$ via bounded operator-norm deviations
\[
\|\tilde{E}^{(1)}_{v} - E^{(1)}_{v}\|_\infty \le \epsilon_{\mathrm{cal}}, \qquad
\|\tilde{E}^{(2)}_{v} - E^{(2)}_{v}\|_\infty \le \epsilon_{\mathrm{cal}},
\]
from the ideal computational ($E^{(1)}_{v}=\ket{v}\!\bra{v}$) and quantum Fourier ($E^{(2)}_{v}=\ket{v}_{ff}\!\bra{v}$, Supplementary Note~1.2.1) projectors for all $v\in\{0,\dots,d-1\}$, where $\epsilon_{\mathrm{cal}} := \max_{b\in\{1,2\},\,v}\|\tilde{E}^{(b)}_v - E^{(b)}_v\|_\infty$ denotes a common worst-case upper bound across both bases and outcomes rather than assuming equal hardware errors (if the two bases exhibit distinct bounds $\epsilon_1$ and $\epsilon_2$, the same proofs below directly yield the tighter shift $\epsilon_2 + r_{i^*}\epsilon_1 \le \epsilon_2 + (q-1)\epsilon_1 \le q\epsilon_{\mathrm{cal}}$). Because $i^*$ is a single local station (requiring only a $d\times d$ tomographic reconstruction independent of $N$), $\epsilon_{\mathrm{cal}}$ is directly measurable offline using calibrated local probe states and maps transparently to standard hardware metrics: for a qubit ($d=2$), a Bloch-sphere basis tilt of angle $\delta\theta$ corresponds to $\epsilon_{\mathrm{cal}} = \sin(\delta\theta/2)$ (e.g., $\delta\theta = 0.5^\circ \Rightarrow \epsilon_{\mathrm{cal}} \approx 0.0044$), while a readout-flip or finite polarizing-beam-splitter extinction error $(e_0, e_1)$ yields $\epsilon_{\mathrm{cal}} = \max(e_0, e_1)$ (typically $\sim 10^{-3}$ for optical PBS analyzers and $\sim 10^{-2}$ for $99\%$-fidelity qubit readout).

\emph{Stage~1 proof (steering soundness via Weyl's perturbation inequality).}---Consider first the hybrid classical--quantum maximization in Supplementary Note~2.2 when $i^*$ is the sole remaining quantum node ($n_q=1$) with neighbors distributed across $r \in \{1,\dots,q-1\}$ distinct color sets: $i^*$ is measured once in the Fourier basis (within its own color setting) and $r$ times in the computational basis (as a neighbor across $r$ settings). Writing the perturbed operator as the ideal operator plus a Hermitian deviation bounded in operator norm by $(1+r)\epsilon_{\mathrm{cal}}$, Weyl's eigenvalue perturbation inequality~\cite{HornJohnson12} yields (with $e_{\max}[\cdot]$ denoting the maximum eigenvalue)
\begin{align*}
e_{\max}\!\left[\tilde{E}^{(2)}_{v_{i^*}^{(2)}} + r\tilde{E}^{(1)}_{v_{i^*}^{(1)}}\right]
&\le e_{\max}\!\left[E^{(2)}_{v_{i^*}^{(2)}} + r E^{(1)}_{v_{i^*}^{(1)}}\right] + (1+r)\epsilon_{\mathrm{cal}},
\end{align*}
where $1+r \le q$, so all $n_q=1$ partitions obey the shifted ceiling $P_{q,c,\beta} + q\epsilon_{\mathrm{cal}}$.

For any multi-quantum-node partition $(V_c, V_q)$ containing $i^*$ (with classical nodes $V_c$ fixed and quantum nodes $V_q = V \setminus V_c$), let $O_{V_q,m} := \sum_{\mathbf{v}\,\mathrm{valid}} M_{\mathbf{v}} \otimes E^{(b_m)}_{v^*(\mathbf{v})}$ and $\tilde{O}_{V_q,m} := \sum_{\mathbf{v}\,\mathrm{valid}} M_{\mathbf{v}} \otimes \tilde{E}^{(b_m)}_{v^*(\mathbf{v})}$ denote the ideal and calibration-perturbed setting-$m$ pass operators on $V_q$ whenever $i^*$ participates in setting~$m$ (with $\tilde{O}_{V_q,m} = O_{V_q,m}$ otherwise), where $M_{\mathbf{v}} \ge 0$ ($\sum_{\mathbf{v}} M_{\mathbf{v}} \le \openone$) are the local measurement operators on $V_q \setminus \{i^*\}$ and the sum runs over outcome tuples $\mathbf{v}$ leaving a unique satisfying outcome $v^*(\mathbf{v})$ on $i^*$ under $w_{q,m}$. We then define the total operators $O_{V_q} := \sum_{m=1}^q O_{V_q,m}$ and $\tilde{O}_{V_q} := \sum_{m=1}^q \tilde{O}_{V_q,m}$. Because $\|\tilde{E}_v^{(b)} - E_v^{(b)}\|_\infty \le \epsilon_{\mathrm{cal}}$ implies the weaker one-sided Loewner bound $\tilde{E}_v^{(b)} - E_v^{(b)} \le \epsilon_{\mathrm{cal}}\openone$---which holds on the extended local space $\mathcal{H}_d \oplus \mathbb{C}\ket{\perp}_{i^*}$ (with $\ket{\perp}_{i^*}$ denoting the no-click/vacuum loss state) for both projective measurements and general (e.g., lossy or channel-degraded) POVMs on $V_q \setminus \{i^*\}$, as well as sub-normalized lossy detectors and dark-count rates $\le \epsilon_{\mathrm{cal}}$ on $i^*$---tensoring with $M_{\mathbf{v}}\ge 0$ and summing over the valid subset ($\sum_{\mathbf{v}\,\mathrm{valid}} M_{\mathbf{v}} \le \openone$) yields $\tilde{O}_{V_q,m} - O_{V_q,m} \le \epsilon_{\mathrm{cal}}\openone$ per active setting~$m$. Summing over the single Fourier setting, $r$ neighbor computational settings ($r \le q-1$), and $q-1-r$ inactive settings gives $\tilde{O}_{V_q} \le O_{V_q} + (1+r)\epsilon_{\mathrm{cal}}\openone \le O_{V_q} + q\epsilon_{\mathrm{cal}}\openone$. Weyl's monotonicity theorem~\cite{HornJohnson12} together with the ideal ceiling $e_{\max}[O_{V_q}] \le P_{q,c,\beta}$ under the basis-independent local quantum measurement model on $V_q \setminus \{i^*\}$ (Supplementary Note~2.2) then gives $e_{\max}[\tilde{O}_{V_q}] \le P_{q,c,\beta} + q\epsilon_{\mathrm{cal}}$, while partitions excluding $i^*$ from $V_q$ are unaffected. Thus, the hybrid classical--quantum steering ceiling is unconditionally bounded above by $P_{q,c,\beta} + q\epsilon_{\mathrm{cal}}$ (reducing to $P_{2,c,\beta}+2\epsilon_{\mathrm{cal}}$ for bipartite $q=2$ graphs).

\emph{Stage~2 proof (fidelity lower bound via four-step operator inequality).}---In Stage~2, all uncharacterized imperfections on the $N-1$ untrusted nodes are already absorbed into $\rho_{\text{expt}}$, so only $i^*$ differs from its ideal projective measurements ($E_v^{(b)} \mapsto \tilde{E}_v^{(b)}$, $b\in\{1,2\}$). Writing the ideal and perturbed witness kernels as $\mathcal{P}_q = \sum_{m=1}^q \mathcal{P}_{q,m}$ and $\tilde{\mathcal{P}}_q = \sum_{m=1}^q \tilde{\mathcal{P}}_{q,m}$, with $\mathcal{W}_q := \mathcal{P}_q - P_{q,c,\beta}\openone$ and the \emph{calibration-shifted witness} $\tilde{\mathcal{W}}_q' := \tilde{\mathcal{P}}_q - (P_{q,c,\beta} + q\epsilon_{\mathrm{cal}})\openone$, the operator inequality $\tilde{\mathcal{W}}_q' \le \mathcal{W}_q$ and its fidelity bound follow in four elementary steps:
\begin{enumerate}
\item \emph{Block-diagonal error bound per setting ($N$-independent):} For a fixed setting $m \in \{1,\dots,q\}$, condition on any outcome tuple $\mathbf{v}_{\setminus i^*}$ of the remaining $N-1$ nodes, corresponding to mutually orthogonal projectors $\Pi_{\mathbf{v}_{\setminus i^*}}$ ($\Pi_{\mathbf{v}}\Pi_{\mathbf{v}'}=0$ for $\mathbf{v}\neq\mathbf{v}'$). Under the modular correlation condition $w_{q,m}$ [Eq.~(4) in the main text], fixing $\mathbf{v}_{\setminus i^*}$ leaves \emph{at most one} satisfying outcome $v^*(\mathbf{v}_{\setminus i^*})$ on $i^*$: if $i^*\in Y_m$, its Fourier outcome is uniquely fixed by its neighbors; if $i^*\in\epsilon(Y_m)$ (where $\epsilon(Y_m) := \bigcup_{j\in Y_m}\epsilon(j)$ denotes the neighborhood of $Y_m$), its neighboring conditions either agree on a unique computational outcome $v^*$ or conflict (zero valid outcomes); if $i^*$ is not involved in setting $m$, the perturbation vanishes identically. The single-setting deviation therefore takes the block-diagonal form
\[
\tilde{\mathcal{P}}_{q,m} - \mathcal{P}_{q,m}
= \sum_{\mathbf{v}_{\setminus i^*}\,\text{valid}}
  \Pi_{\mathbf{v}_{\setminus i^*}} \otimes
  \left(\tilde{E}^{(b_m)}_{v^*(\mathbf{v}_{\setminus i^*})} - E^{(b_m)}_{v^*(\mathbf{v}_{\setminus i^*})}\right),
\]
where $b_m\in\{1,2\}$ denotes the basis measured on $i^*$ in setting $m$. Because the operator norm of a block-diagonal Hermitian operator equals the maximum norm over its orthogonal blocks (rather than their sum), we obtain
\[
\|\tilde{\mathcal{P}}_{q,m} - \mathcal{P}_{q,m}\|_\infty
= \max_{\mathbf{v}_{\setminus i^*}\,\text{valid}}
  \left\|\tilde{E}^{(b_m)}_{v^*(\mathbf{v}_{\setminus i^*})} - E^{(b_m)}_{v^*(\mathbf{v}_{\setminus i^*})}\right\|_\infty
\le \epsilon_{\mathrm{cal}},
\]
strictly independent of $N$ and $d$.
\item \emph{Summing over all $q$ settings:} Applying the triangle inequality across $m=1,\dots,q$ yields
\[
\|\tilde{\mathcal{P}}_q - \mathcal{P}_q\|_\infty
= \left\|\sum_{m=1}^q (\tilde{\mathcal{P}}_{q,m} - \mathcal{P}_{q,m})\right\|_\infty
\le \sum_{m=1}^q \|\tilde{\mathcal{P}}_{q,m} - \mathcal{P}_{q,m}\|_\infty
\le q\epsilon_{\mathrm{cal}}.
\]
\item \emph{From operator norm to Loewner operator order~\cite{HornJohnson12}:} Since $\tilde{\mathcal{P}}_q - \mathcal{P}_q$ is Hermitian, the spectral-norm bound $\|\tilde{\mathcal{P}}_q - \mathcal{P}_q\|_\infty \le q\epsilon_{\mathrm{cal}}$ implies that every eigenvalue of $\tilde{\mathcal{P}}_q - \mathcal{P}_q$ is bounded above by $q\epsilon_{\mathrm{cal}}$, giving the Hermitian operator inequality (which likewise holds directly under the weaker one-sided bound $\tilde{E}_v^{(b)} \le E_v^{(b)} + \epsilon_{\mathrm{cal}}\openone$ on $\mathcal{H}_d \oplus \mathbb{C}\ket{\perp}_{i^*}$, so pure detector loss never inflates $\epsilon_{\mathrm{cal}}$ and dark counts on $i^*$ up to $\epsilon_{\mathrm{cal}}$ are automatically absorbed)
\[
\tilde{\mathcal{P}}_q - \mathcal{P}_q \le q\epsilon_{\mathrm{cal}}\openone
\quad\Longleftrightarrow\quad
\tilde{\mathcal{P}}_q - q\epsilon_{\mathrm{cal}}\openone \le \mathcal{P}_q.
\]
\item \emph{Shifting by $P_{q,c,\beta}\openone$ and transitivity with Eq.~(\ref{compare}):} Subtracting $P_{q,c,\beta}\openone$ from both sides immediately yields
\[
\tilde{\mathcal{W}}_q' := \tilde{\mathcal{P}}_q - (P_{q,c,\beta} + q\epsilon_{\mathrm{cal}})\openone
\le \mathcal{P}_q - P_{q,c,\beta}\openone = \mathcal{W}_q.
\]
Combining $\tilde{\mathcal{W}}_q' \le \mathcal{W}_q$ with the ideal operator inequality $\gamma\mathcal{W}_G - \mathcal{W}_q \ge 0$ [Eq.~(\ref{compare})] using the \emph{original} constant $\gamma = (q - P_{q,c,\beta})/(1 - P_G) \le 1$ [Eq.~(6) in the main text] gives
\[
\gamma\mathcal{W}_G - \tilde{\mathcal{W}}_q' \ge \gamma\mathcal{W}_G - \mathcal{W}_q \ge 0.
\]
\end{enumerate}

\emph{Summary and operational takeaway for the main text.}---Combining Stages~1 and~2 yields a direct, plug-and-play prescription for applying the main-text benchmark on real hardware with a bounded local calibration residual $\epsilon_{\mathrm{cal}}$ on $i^*$: one simply replaces the classical threshold $P_{q,c,\beta}$ in Eqs.~(1) and~(3) of the main text by $P_{q,c,\beta} + q\epsilon_{\mathrm{cal}}$, evaluates $\tilde{W}_q' = \tilde{P}_q - (P_{q,c,\beta} + q\epsilon_{\mathrm{cal}})$, and retains the \emph{original} factor $\gamma$ from Eq.~(6). Taking expectation values on $\rho_{\text{expt}}$ unconditionally preserves both steering soundness and the quantitative fidelity lower bound
\[
F(\rho_{\text{expt}}) \ge P_G + \frac{1}{\gamma}\tilde{W}_q'
\]
directly matching Eqs.~(5) and~(7) of the main text for all $\epsilon_{\mathrm{cal}} \ge 0$ (never admitting false positives). Moreover, because each setting probability satisfies $\tilde{p}_m \le 1$ so that $\tilde{P}_q \le q$, observing a nontrivial violation $\tilde{W}_q' > 0$ requires $P_{q,c,\beta} + q\epsilon_{\mathrm{cal}} < q$; substituting $P_{q,c,\beta} = q - 1 + d^{-1/2} + \beta$ [Eq.~(3) in the main text] yields the $N$-independent quantum violation window $q\epsilon_{\mathrm{cal}} < 1 - d^{-1/2} - \beta$ (generalizing the ideal range $\beta < 1 - d^{-1/2}$). For bipartite qubit networks ($q=2, d=2, \beta=0$), this permits calibration deviations up to $\epsilon_{\mathrm{cal}} < (1 - 1/\sqrt{2})/2 \approx 0.1464$---well above typical local detector-tomography residuals ($10^{-3}\text{--}10^{-2}$)---confirming that realistic imperfections on $i^*$ compromise neither the security nor the $O(1)$ scalability of the main-text protocol.

\blue{\emph{Structural role of the trusted anchor.}---Unlike fully device-independent (DI) self-testing~\cite{Baccari20,Supic20,Wu22}, which eliminates device characterization at the cost of $\Omega(N)$-to-$\exp(N)$ measurement settings and stringent detection-efficiency loopholes, our hybrid model isolates a single pre-designated anchor node $i^*$ (trust fraction $1/N \to 0$). Combined with the $N$-independent calibration-error shift $P_{q,c,\beta} \mapsto P_{q,c,\beta} + q\epsilon_{\mathrm{cal}}$ verified above, this trades a minimal, offline-measurable local assumption for constant-overhead $O(1)$ scalability and unconditional soundness against up to $N-1$ untrusted nodes.}

Before detailing the derivation of the witness $W_q>0$ in Supplementary Note~2, we first review graph states in the following subsections.

\subsection{Graph states}

\subsubsection{Definition}

A targeted $N$-qudit graph state~\cite{Raussendorf01,Raussendorf03,Zhou03,Hein04} is represented by a graph $G(V,E)$ in a specific degree of freedom (DOF). The graph $G$ consists of a set $V$ of vertices, each representing a qudit, and a set $E$ of edges, each connecting two vertices and indicating interacting pairs of qudits in the graph state. A graph is $q$-colorable if its vertices can be partitioned into $q$ minimal sets, labeled $Y_{m}$ for $m=1,2,\dots,q$, such that adjacent vertices are assigned distinct colors. An edge $(i,j) \in E$ signifies a unitary two-qudit operation between the qudits (vertices) $i$ and $j$, defined by
\begin{equation}
U_{(i,j)}=\sum_{v_i=0}^{d-1}\ket{v_i}\!\bra{v_i}\otimes (Z_{j})^{v_i},\nonumber
\end{equation}
where the laboratory basis $\{\ket{v_i}\}=\{\ket{v_i}\mid v_i=0,1,\dots,d-1\}$ is orthonormal for the $i$th qudit, and $Z_{j} =\sum_{v_j=0}^{d-1}\omega^{v_j}\ket{v_j}\!\bra{v_j}$, with $\omega=\exp(i2\pi/d)$. Suppose an $N$-qudit system is prepared in a state:
\begin{equation}
\ket{f_{0}}=\bigotimes_{k=1,\,v_k=0}^{N}\hat{f}\ket{v_k},\nonumber
\end{equation}
where $\hat{f}$ is the quantum Fourier transform defined by $\hat{f}\ket{v_k}=\sum_{v'_k=0}^{d-1} \omega^{-v_kv'_k}\ket{v'_k}/\sqrt{d}$ (so that $(Z_k)^a\ket{v_k}_f = \ket{v_k - a \bmod d}_f$, ensuring that $\ket{G}$ satisfies the modular correlation condition $v_j^{(2)} + \sum_{i\in\epsilon(j)} v_i^{(1)} \doteq 0 \pmod d$ [Eq.~(4) in the main text] with unit probability for all $d \ge 2$). The state vector of the graph $G$ with $q\geq2$ is obtained by applying $U_{(i,j)}$ to the initial state $\ket{f_{0}}$ as follows:
\begin{equation}
\ket{G}=\prod_{(i,j)\in E}U_{(i,j)}\ket{f_{0}}.\label{gs}
\end{equation}

\subsection{Schmidt form}

The state $\ket{G}$~(\ref{gs}) can be decomposed into Schmidt form with respect to a fixed bipartite split~\cite{Li10}. For any connected graph state, there is always at least one pair $(i,j)\in E$ such that vertices $i$ and $j$ belong to opposite subsystems. Because the resulting Schmidt decomposition contains at least $d$ nonzero terms, the graph state has a Schmidt rank of at least $d$ (with equality for single-vertex bipartitions). Mixed states can be characterized analogously via the Schmidt number~\cite{Terhal00}. Specifically, the Schmidt number ($s$) of a mixed state is defined as the minimum of the maximum Schmidt rank among the pure states over all possible pure-state decompositions of the density matrix.

\section{Derivation of the witness (1) in the main text}

\subsection{Example of $W_q$}

Before delving into the details of the derivation, we first consider a concrete example to become familiar with the relevant basic concepts and methods. Using Eqs.~(1)--(3) introduced in the main text, we consider the case $q=3$ and $d=2$; the witness then takes the form:
\begin{equation}
W_3:=P_3-P_{3,c,\beta}>0.\label{w3}
\end{equation}
The witness kernel is:
\begin{equation}
P_3=\sum_{m=1}^3\sum_{v^{(2)}_{j},v^{(1)}_{i}=0}^{1}\!\!P(v^{(2)}_{j},v^{(1)}_{i}|w_{3,m}).\label{p3}
\end{equation}
The upper bound for networks with classical nodes is $P_{3,c,\beta}=2+1/\sqrt{2}+\beta\approx 2.7071+\beta$ for $0\leq\beta<1-1/\sqrt{2}\approx 0.2929$. 

\begin{figure}[htbp]\centering
\includegraphics[width=0.58\textwidth,angle=0]{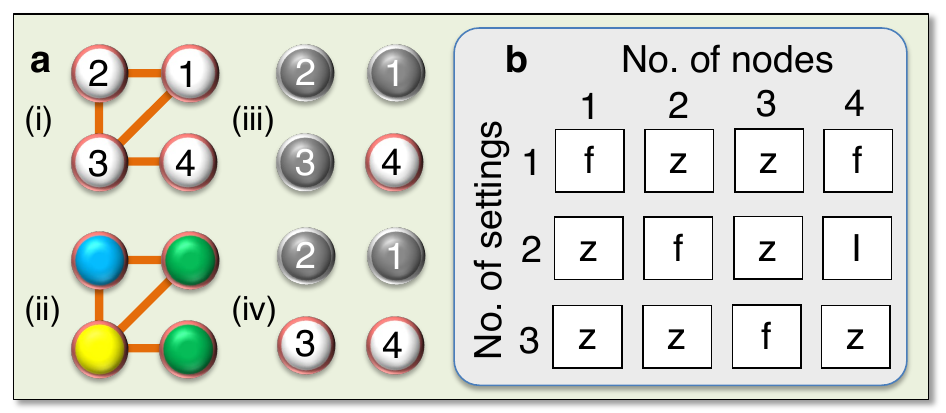}
\caption{\textbf{Example of a $q=3$ graph state and witness detection properties.} The target state (i) and its colorability (ii) correspond to Fig.~1e in the main text, evaluated with respect to Supplementary Eq.~(\ref{w3}). (iii) and (iv) illustrate two possible configurations, with classical nodes (vertices) shown in gray. In (b), $f$, $z$, and $I$ denote measurements in the Fourier basis, laboratory basis, and no measurement (identity), respectively.}
\label{proof}
\end{figure}

The witness kernel $P_3$ is a joint quantitative property of all three-colorable graph states $\ket{G}$ and is defined by the joint probabilities of measurement outcomes satisfying the three correlation conditions, $w_{3,m}$, across three measurement settings:
\begin{equation}
w_{3,m}\!: v^{(2)}_{j}\!+\!\sum_{i\in \epsilon(j)}v^{(1)}_{i}\!\doteq 0, \quad \forall j\in Y_{m},\ m=1,2,3,\nonumber
\end{equation}
where $v^{(2)}_{j}$ and $v^{(1)}_{i}$ denote measurement outcomes for the $j$th and $i$th qubits, respectively, and $\doteq$ denotes addition modulo $2$. See Eq.~(4) in the main text for $w_{q,m}$. For the $m$th setting, qubits with the same $m$th color, $j\in Y_{m}$, are measured in the quantum Fourier bases, while the qubits connected to them, forming the set $\epsilon(j)$, are measured in the laboratory bases.

If $N=4$, for the state shown in Supplementary Fig.~\ref{proof}(a)(i) with $q=3$ [(a)(ii)] [see also Fig.~1e in the main text], the explicit forms of $w_{3,m}$ are as follows:
\begin{eqnarray}
&&w_{3,1}\!: v^{(2)}_{1}\!+\!\sum_{i\in \epsilon(1)}v^{(1)}_{i}\!\doteq 0,\ v^{(2)}_{4}\!+\!\sum_{i\in \epsilon(4)}v^{(1)}_{i}\!\doteq 0,\nonumber\\
&&w_{3,2}\!: v^{(2)}_{2}\!+\!\sum_{i\in \epsilon(2)}v^{(1)}_{i}\!\doteq 0,\nonumber\\
&&w_{3,3}\!: v^{(2)}_{3}\!+\!\sum_{i\in \epsilon(3)}v^{(1)}_{i}\!\doteq 0,\nonumber
\end{eqnarray}
where $\epsilon(1)=\{2,3\}$, $\epsilon(2)=\{1,3\}$, $\epsilon(3)=\{1,2,4\}$, and $\epsilon(4)=\{3\}$.

Experimentally, correlations between nodes described by these correlation conditions are revealed by local measurements on each node. These LMSs are required for the witness~(\ref{w3}) and are shown in Supplementary Fig.~\ref{proof}(b). For $N=4$, $q=3$, and $d=2$, as shown in Supplementary Fig.~\ref{proof}, they determine the joint probabilities that constitute the witness kernel $P_3$~(\ref{p3}), as shown below: 
\begin{eqnarray}
&&\sum_{v^{(2)}_{j},v^{(1)}_{i}=0}^{1}\!\!P(v^{(2)}_{j},v^{(1)}_{i}|w_{3,1})=p(v^{(2)}_{1}+v^{(1)}_{2}+v^{(1)}_{3}\doteq 0,v^{(2)}_{4}+v^{(1)}_{3}\!\doteq 0),\nonumber\\
&&\sum_{v^{(2)}_{j},v^{(1)}_{i}=0}^{1}\!\!P(v^{(2)}_{j},v^{(1)}_{i}|w_{3,2})=p(v^{(2)}_{2}+v^{(1)}_{1}+v^{(1)}_{3}\doteq 0),\nonumber\\
&&\sum_{v^{(2)}_{j},v^{(1)}_{i}=0}^{1}\!\!P(v^{(2)}_{j},v^{(1)}_{i}|w_{3,3})=p(v^{(2)}_{3}+v^{(1)}_{1}+v^{(1)}_{2}+v^{(1)}_{4}\doteq 0),\nonumber
\end{eqnarray}
where the joint probabilities are defined by
\begin{align*}
p(v^{(2)}_{1}+v^{(1)}_{2}+v^{(1)}_{3}\doteq 0,\,v^{(2)}_{4}+v^{(1)}_{3}\doteq 0)
&= p_{2112}(0,0,0,0)+p_{2112}(0,1,1,1)+p_{2112}(1,1,0,0)+p_{2112}(1,0,1,1),\\
p(v^{(2)}_{2}+v^{(1)}_{1}+v^{(1)}_{3}\doteq 0)
&= p_{121}(0,0,0)+p_{121}(1,0,1)+p_{121}(1,1,0)+p_{121}(0,1,1),\\
p(v^{(2)}_{3}+v^{(1)}_{1}+v^{(1)}_{2}+v^{(1)}_{4}\doteq 0)
&= p_{1121}(0,0,0,0)+p_{1121}(1,1,0,0)+p_{1121}(1,0,0,1)+p_{1121}(0,1,0,1)\\
&\quad +p_{1121}(1,1,1,1)+p_{1121}(0,0,1,1)+p_{1121}(0,1,1,0)+p_{1121}(1,0,1,0),
\end{align*}
and to have a compact representation, we define $p_{mnlj}(v_{1},v_{2},v_{3},v_{4}) = \allowbreak p(v^{(m)}_{1},v^{(n)}_{2},v^{(l)}_{3},v^{(j)}_{4})$ for $m,n,l,j\in\{1,2\}$ and $v_1,v_2,v_3,v_4\in\{0,1\}$, and $p_{mnl}(v_{1},v_{2},v_{3})$ is defined similarly. The $p_{mnlj}(v_{1},v_{2},v_{3},v_{4})$ and $p_{mnl}(v_{1},v_{2},v_{3})$ are measured under the $(mnlj)$ and $(mnl)$ LMS, respectively.
\subsection{Proof of the witness}\label{pw}
To show that $W_q>0$ can detect genuine $N$-node EPR steering for any connected $q$-colorable graph state, we determine the maximum achievable value of $P_q$ in Eq.~(1) of the main text, using measurement results from networks mixed with pre-existing data from classical nodes, over all possible partitions of classical and quantum nodes. That is, we need to determine:
\begin{equation}
P_{q,c,\beta=0}=\max_{V_c,\{v\}_c,\{v\}_q}\sum_{m=1}^q\sum_{v^{(2)}_{j},v^{(1)}_{i}=0}^{d-1}\!\!P(v^{(2)}_{j},v^{(1)}_{i}|w_{q,m}),\label{pqc0}
\end{equation}
where $V_c$ denotes the set of classical vertices, $\{v\}_c$ denotes the pre-existing measurement outcomes for the classical nodes in $V_c$, and $\{v\}_q$ denotes the measurement outcomes for the remaining nodes obtained via quantum measurements. Here, the number of classical nodes, $|V_c|=n_c$, satisfies $1\leq n_c<N$, with $n_c+n_q=N$ and $n_q$ the number of nodes subject to quantum measurements.

For any connected $q$-colorable target graph state of arbitrary size $N$ and local dimension $d$, the maximum of Eq.~(\ref{pqc0}) occurs when the following two general conditions for networks mixing classical and quantum nodes are satisfied:

(i) \emph{Reduction to a single quantum node} ($n_q=1$): A $(N-1)$-node subnetwork becomes classical, while a single-qudit node continues to undergo quantum measurements ($n_q=1$ and $n_c=N-1$). Physically, because classical nodes are exempt from quantum complementarity and uncertainty constraints, they can simultaneously provide optimal deterministic outcomes across all measurement settings, whereas additional quantum nodes introduce mutually unbiased basis tensions that lower the achievable score. By convexity of the quantum state space, the maximum over mixed states $\rho_{V_q}$ shared by $n_q \geq 2$ quantum nodes in $V_q$ is achieved by a pure state.

For any partition $(V_c, V_q)$ with $n_c \ge 1$ and $n_q \ge 2$ under local quantum measurements on $V_q$ (with any local basis-independent CPTP imperfections absorbed by duality into $\rho_{V_q}$), connectedness of $G$ guarantees at least one boundary edge $(u,k) \in E$ with $u \in V_c \cap Y_{m_u}$ and $k \in V_q \cap Y_{m_k}$ ($m_u \ne m_k$). Define the local star entangling unitary $U_k := \prod_{i\in\epsilon(k)\cap V_q} U_{(i,k)}$ [Eq.~(\ref{gs})] coupling $k$ to its quantum neighbors, and let $\Pi_j^{(m)}|_{V_c}$ denote the single-vertex correlation projector for vertex~$j$ in setting~$m$ (explicitly defined in Supplementary Note~3.1) reduced onto $V_q$ by substituting the fixed classical outcomes on $V_c$. Because each setting operator $O_{V_q,m}$ is a commuting product of such projectors bounded above by any single vertex condition, retaining only the vertex condition at $k$ in setting $m_k$ and at $u$ in setting $m_u$ and conjugating by $U_k^\dagger$ disentangles $k$ from $V_q \setminus \{k\}$ for all $d \ge 2$:
\begin{itemize}
\item In setting $m_k$, using $(Z_k)^{-a}\ket{v}_f = \ket{v+a\bmod d}_f$ (Supplementary Note~1.2.1), we have $U_k^\dagger O_{V_q,m_k} U_k \le U_k^\dagger \Pi_k^{(m_k)}|_{V_c} U_k = \openone_{V_q \setminus \{k\}} \otimes \ket{c_k}_{ff}\!\bra{c_k}_k$ with $c_k := -\sum_{i\in\epsilon(k)\cap V_c} v_i^{(1)} \pmod d$.
\item In setting $m_u$, $\Pi_u^{(m_u)}|_{V_c}$ is diagonal in the computational basis on $V_q$ and commutes identically with $U_k^\dagger$, giving $U_k^\dagger O_{V_q,m_u} U_k \le \Pi_u^{(m_u)}|_{V_c} = \sum_{\mathbf{z}} \ket{\mathbf{z}}\!\bra{\mathbf{z}}_{V_q \setminus \{k\}} \otimes \ket{z_k^*(\mathbf{z})}\!\bra{z_k^*(\mathbf{z})}_k$ with a unique computational outcome $z_k^*(\mathbf{z})$ on node~$k$ per block.
\item Every remaining setting $m \notin \{m_u, m_k\}$ satisfies $U_k^\dagger O_{V_q,m} U_k \le \openone_{V_q}$.
\end{itemize}

Summing over all $q$ settings yields $U_k^\dagger O_{V_q} U_k \le (q-2)\openone_{V_q} + \sum_{\mathbf{z}} \ket{\mathbf{z}}\!\bra{\mathbf{z}}_{V_q \setminus \{k\}} \otimes \bigl(\ket{c_k}_{ff}\!\bra{c_k}_k + \ket{z_k^*(\mathbf{z})}\!\bra{z_k^*(\mathbf{z})}_k\bigr) \le (q-1+d^{-1/2})\openone_{V_q}$. Thus, the maximum achievable $P_q$ for any $n_q \ge 2$ partition is unconditionally bounded above by the $n_q = 1$ ceiling $P_{q,c,\beta=0} = q-1+d^{-1/2}$ (which can be saturated for $n_c = 1$ bipartite partitions via $\sqrt{d}\bra{\psi_*}_u\!\ket{G}$, where $\ket{\psi_*}$ is the maximal eigenstate of $\ket{0}\!\bra{0}+\ket{0}_{ff}\!\bra{0}$, and is strictly lower whenever boundary couplings span multiple colors as in Supplementary Fig.~\ref{proof}(a)(iv)).

Supplementary Fig.~\ref{proof}(a)(iii) illustrates an example with $n_q=1$, where $P_{3,c,\beta=0}=2+1/\sqrt{d}$ exceeds the maximum attainable in the $n_q=2$ case [Supplementary Fig.~\ref{proof}(a)(iv)]. Specifically, taking $d=2$ without loss of generality, when the existing data for the first two nodes are $(v^{(1)}_1=0,v^{(2)}_1=0,v^{(1)}_2=0,v^{(2)}_2=0)$, the kernel of $W_3$ is
\begin{eqnarray}
&&P_3=p(v^{(1)}_3=0,v^{(2)}_4=0)+p(v^{(1)}_3=0)\nonumber\\
&&\ \ \ \ \ \  +p(v^{(2)}_3=0,v^{(1)}_4=0)+p(v^{(2)}_3=1,v^{(1)}_4=1),\nonumber
\end{eqnarray}
whose maximum under quantum measurements on nodes 3 and 4 is $P_q=(3+\sqrt{5})/2\approx 2.6180$, which is strictly smaller than $P_{3,c,\beta=0}=2+1/\sqrt{2}\approx 2.7071$.

(ii) \emph{Single-color neighborhood} ($r=1$): For $n_q=1$ and $n_c=N-1$, the remaining quantum node $k$ has neighbors belonging to only one other color set ($r=1$). Physically, if node $k$ connects to neighbors across $r \geq 2$ distinct color sets, it is forced to undergo $r$ complementary laboratory-basis measurements alongside its single Fourier-basis measurement, incurring stronger uncertainty-relation penalties than when $r=1$. In general, suppose node $k \in Y_{m_0}$ has neighbors distributed across $r$ distinct color sets ($1 \leq r \leq q-1$). Under the optimal deterministic classical strategy $\{v\}_c$, the remaining $q-1-r$ settings involve only classical nodes and each contributes probability $1$, while node $k$ is measured once in the Fourier basis (when $m=m_0$) and $r$ times in the laboratory basis (as a neighbor in $r$ settings). Thus, for any state $\rho_k$, $P_q = (q-1-r) + \text{Tr}[\rho_k \hat{O}_k(r)]$, where the optimal classical strategy aligns all $r$ neighbor conditions to target the same computational outcome $v_k^{(1)}$ (any mismatch strictly lowers the operator norm), with $\hat{O}_k(r) = \ket{v^{(2)}_k}_{ff}\!\bra{v^{(2)}_k} + r\ket{v^{(1)}_k}\!\bra{v^{(1)}_k}$. Using $\left|\braket{v^{(1)}_k|v^{(2)}_k}_f\right|^2 = 1/d$, the maximum eigenvalue of $\hat{O}_k(r)$ is analytically given by
\begin{equation}
e_{\max}[\hat{O}_k(r)] = \frac{(1+r)+\sqrt{(1-r)^2+\frac{4r}{d}}}{2}.\nonumber
\end{equation}
\begin{figure}[htbp]\centering
\includegraphics[width=0.45\textwidth,angle=0]{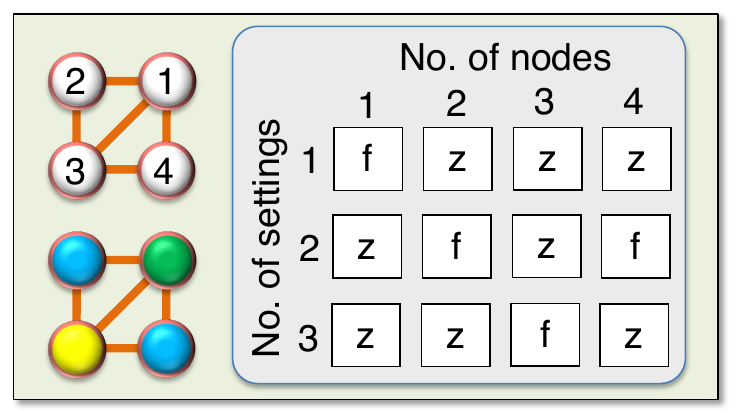}
\caption{\textbf{Multi-color neighborhood penalty ($r=2$) for a $q=3$ network.} Example of node 4 with additional neighboring nodes compared with Supplementary Fig.~\ref{proof}. In this case, with $d=2$, the maximum of Eq.~(\ref{pqc0}) is $P_q=(3+\sqrt{5})/2\approx 2.6180$, which is smaller than the maximum attainable when only one neighbor in the graph has a distinct color, namely $P_{3,c,\beta=0}\approx 2.7071$ (see Supplementary Fig.~\ref{proof}).}
\label{proof2}
\end{figure}
The resulting maximum value of $P_q$ as a function of $r$ is
\begin{equation}
\max_{\rho_k} P_q(r) = q - 1 + \frac{\sqrt{(r-1)^2+\frac{4r}{d}} - (r-1)}{2}.\nonumber
\end{equation}
Setting $x = r - 1 \geq 0$, the derivative of $g(x) = \sqrt{x^2 + 4(x+1)/d} - x$ obeys $g'(x) = (x + 2/d)/\sqrt{x^2 + 4x/d + 4/d} - 1 < 0$ for all $d \geq 2$. Hence, $\max_{\rho_k} P_q(r)$ is strictly decreasing in $r \geq 1$ and attains its unique maximum at $r=1$.

Supplementary Fig.~\ref{proof2} illustrates this for $q=3$, $d=2$, and $r=2$ (where node 4 connects to neighbors of two distinct colors). With classical data $v^{(1)}_i=0, v^{(2)}_i=0$ ($i=1,2,3$), the witness kernel $P_3=p(v^{(1)}_4=0)+p(v^{(2)}_4=0)+p(v^{(1)}_4=0)$ yields $P_q=(3+\sqrt{5})/2\approx 2.6180$, confirming the general formula for $r=2$ and lying below the $r=1$ maximum $P_{3,c,\beta=0}\approx 2.7071$.

Given the two general conditions proven above, suppose $N-1$ nodes are described by pre-existing data for the $q$ LMSs, and the $k$th node undergoes quantum measurements in the experimental basis $\{\ket{v}\}=\{\ket{v}\mid v=0,1,\dots,d-1\}$ and in the quantum Fourier basis $\{\ket{v}_{f}\}=\{\hat{f}\ket{v}\}$, where $\hat{f}$ is the quantum Fourier transform. Therefore, the maximum value of $P_q$ for the classical-quantum hybrid model with $n_q=1$, $r=1$, and $\{v\}_c=\{v^{(1)}_i=0,v^{(2)}_i=0\mid\forall i\in V_c\}$ is:
\begin{eqnarray}
P_{q,c,\beta=0}&=&q-2+e_{\max}\left[\ket{v^{(2)}_k}_{ff}\bra{v^{(2)}_k}+\ket{v^{(1)}_k}\!\bra{v^{(1)}_k}\right]\nonumber\\
&=&q-1+\frac{1}{\sqrt{d}},\label{pqc}
\end{eqnarray}
where $e_{\max}[\cdot]$ denotes the maximum eigenvalue of the complementary operator pair, which equals $1+1/\sqrt{d}$. The values $v^{(2)}_k,v^{(1)}_k\in\{0,1,\dots,d-1\}$ satisfy their respective correlation condition $w_{q,m}$ for the given measurement setting, given the best pre-existing measurement outcomes $\{v\}_c$. Thus, when $\beta\geq 0$ in $P_{q,c,\beta}$ [see Eq.~(3) in the main text], $W_q$ enables detection of genuine multi-node EPR steering. In Table~2 in the main text, the setting $\beta\geq\beta_l$ is used to detect genuine multilevel-entanglement-related characteristics, namely genuine multilevel entanglement (GLE) and genuine multipartite multilevel entanglement (GMLE), whereas $\beta=0$ otherwise.

Note that our witness $W_q>0$ [Eq.~(1) in the main text] advances substantially beyond the steering criterion introduced in Ref.~\onlinecite{Li15} even at the fundamental level of steering certification: (i)~for general $q$-colorable graph states ($q\geq 3$), Eq.~(\ref{pqc}) establishes the exact, tight classical-quantum hybrid supremum $P_{q,c,\beta=0} = q - 1 + 1/\sqrt{d}$ across all $(N-1)$-classical-node partitions, eliminating the risk of false-positive steering certifications inherent to the approximate bound in Ref.~\onlinecite{Li15}---which underestimates the true hybrid maximum for moderate $q$ or large $d$ (e.g., yielding $2.6726 < 2 + 1/\sqrt{2} \approx 2.7071$ for $q=3, d=2$, and approaching $q/2$ rather than the true limit $q-1$ as $d \to \infty$), while becoming overly loose at large $q$ and small $d$; (ii)~through the tunable parameter $\beta \geq \beta_l$ and operator diagonalization in Supplementary Note~3, $W_q>0$ directly yields rigorous fidelity lower bounds [Eq.~(5) in the main text] for arbitrary $(N,d,q)$ across GLE, GME, GMLE, GMS1, and GMS2 using only $q$ untrusted settings, whereas Ref.~\onlinecite{Li15} primarily used trusted state fidelities to infer steerability (providing fidelity bounds only for the specific $N=4, q=2$ case); (iii)~it enables dual trustworthiness benchmarking of both states and measurement settings~(B4); and (iv)~Supplementary Note~4 generalizes multi-DOF steering from $q=2$ bipartite pairs~\cite{Li15} to arbitrary $N$-qudit $q$-colorable hyperentangled graph states with quantitative fidelity bounds. Finally, relative to concurrent and recent network-verification frameworks, our $q$-setting benchmark resolves a distinct operational regime: whereas dishonest-party stabilizer sampling~\cite{Unnikrishnan2022,Colisson2024} requires $O(N)$ to $2^N$ stabilizer checks on qubit graph states, minimal-setting graph-state QSV~\cite{LiZhu2026} assumes fully trusted measurement apparatuses across all $N$ nodes, and exact unsharpness activation criteria~\cite{Roy2026} characterize qubit steering thresholds without delivering unified $d$-level and $K$-DOF quantitative fidelity lower bounds $F_{\mathrm{asmt}}$.

\emph{Bipartite ($N=2$) specialization.}---For the simplest connected bipartite graph ($N=2$, $q=2$), our at-least-one-trusted-node model reduces directly to the standard one-sided device-independent (1SDI) EPR-steering scenario with threshold $P_{2,c,\beta} = 1 + d^{-1/2} + \beta$ (shifted conservatively by $+2\epsilon_{\mathrm{cal}}$ under bounded calibration imperfection $\epsilon_{\mathrm{cal}}$ on $i^*$). In Table~2 of the main text, this case covers genuine multilevel entanglement (GLE) with Schmidt number $s \ge l$ ($l \in \{3,\dots,d\}$), $P_G = (l-1)/d$, and $\beta_l = (l - 1 - \sqrt{d})/d$; whenever $l - 1 \ge \sqrt{d}$ and $\beta = \beta_l$, we obtain $P_{2,c,\beta_l} = 1 + (l-1)/d$, $\gamma = 1$, and $F_{\mathrm{asmt}} = P_2 - 1$. While isolated $N=2$ pairs can achieve tighter numerical bounds or higher noise tolerance via trusted two-basis witnesses~\cite{Bavaresco18}, multi-MUB high-dimensional steering inequalities~\cite{Designolle21}, or numerical SDP relaxation hierarchies~\cite{DAlessandro25}, those bipartite assemblage/SDP methods incur growing computational cost with $d$ and do not directly scale to large $N$-node graph networks. Our framework instead provides a single, zero-optimization analytic operator inequality that unifies $N=2$ GLE with arbitrary $N$-node $q$-colorable $d$-level graph states, $K$-DOF hyperentanglement, and dual state-and-measurement trustworthiness benchmarking~(B4).

\section{Proof of the assessed fidelity~(5) in the main text}
We will show that all states identified by the witness $W_q>0$ also satisfy $W_G:=F(\rho_{\text{expt}})-P_{G}>0$. Specifically, while observing $W_q>0$ rules out pure hybrid classical-node mimicry in Stage~1, independently within the Stage~2 physical local quantum-measurement model (where the network source prepares an underlying $N$-qudit physical state $\rho_{\text{phys}}$ prior to local readout and untrusted imperfections are dual to basis-independent local CPTP channels $\Lambda_i$, yielding the effective density operator $\rho_{\text{expt}}$; Supplementary Note~1.1.1) the quantitative fidelity lower bound is ensured by the operator inequality
\begin{equation}
\gamma_q\mathcal{W}_G-\mathcal{W}_q\geq0,\label{compare}
\end{equation}
where $\gamma_q$ is a positive constant and
\begin{equation}
\mathcal{W}_G= \ket{G}\!\!\bra{G}-P_{G}\openone,\label{wgs}
\end{equation}
with $\openone$ denoting the identity operator.

This relationship depends on $q$ rather than on the network size. If an effective state $\rho_{\text{expt}}$ is detected by $W_q>0$, i.e., there exists a canonical witness operator $\mathcal{W}_q$ such that $\text{Tr}[\mathcal{W}_q\rho_\text{expt}]>0$, then Eq.~(\ref{compare}) implies $\text{Tr}[\mathcal{W}_G\rho_\text{expt}]>0$. This indicates that $W_q>0$ also detects $\rho_{\text{expt}}$ with $F(\rho_{\text{expt}})>P_{G}$. Moreover, Eq.~(\ref{compare}) implies Eq.~(5) in the main text, as shown by substituting $\mathcal{W}_q$ and $\mathcal{W}_G$ into it:
\begin{equation}
\ket{G}\!\!\bra{G}\geq P_G\openone+\frac{1}{\gamma_q}\mathcal{W}_q.\label{flb}
\end{equation}

To show Eq.~(\ref{compare}), note that since the operators $\mathcal{W}_q$ and $\mathcal{W}_G$ are diagonal in the graph state basis, the operator $\Omega=\gamma_q\mathcal{W}_G-\mathcal{W}_q$ is also diagonal in that basis. This diagonalizability holds for general witnesses based on $\mathcal{W}_G$ for $d$-level graph states. Here, a $d$-level graph state basis consists of $d^{N}$ orthonormal states:
\begin{equation}
\ket{G_{k}}=\prod_{(i,j)\in E}U_{(i,j)}\ket{f_{k}},
\end{equation}
for $k=0,1,\dots,d^{N}-1$, with $\ket{G_{0}}=\ket{G}$. The basis $\{\ket{f_k}\}=\{\bigotimes_{j=1}^{N}\hat{f}_{j}\ket{k}\mid k=0,1,\dots,d^{N}-1\}$ is orthonormal, where $\hat{f}_{j}$ is the quantum Fourier transform on the $j$th qudit, and $\ket{0}=\ket{0}_{1}\dots\ket{0}_{N}$, $\dots$, $\ket{d^{N}-1}=\ket{d-1}_{1}\dots\ket{d-1}_{N}$. All off-diagonal elements of $\Omega$ are zero, and the diagonal elements $\Omega_{k}=\bra{G_k}\Omega\ket{G_k}$ can be determined analytically via
\begin{eqnarray}
\Omega_{0}&=&\gamma_q+P_{q,c,\beta}-\gamma_qP_G-q,\\
\Omega_{k}&=&P_{q,c,\beta}-\gamma_qP_G-\tilde{q},
\end{eqnarray}
for $k=1,2,\dots, d^{N}-1$ and $\tilde{q}\in\{0,1,\dots,q-1\}$. When setting $\gamma_q=\gamma$ [Eq.~(6) in the main text], the diagonal elements $\Omega_{k}$ are nonnegative under $P_G$ for all entanglement characteristics listed in Table~2 of the main text:
\begin{eqnarray}
\Omega_{0}&=&0,\label{o0}\\
\Omega_{k}&=&q-\tilde{q}-\gamma\geq0,\label{ok}
\end{eqnarray}
where $q-\tilde{q}\geq1$ and $0<\gamma\leq1$. This shows that Eqs.~(\ref{compare}) and~(\ref{flb}) hold regardless of the network size. By the monotonicity of entanglement and steering under local operations~\cite{Horodecki09,Gallego15}, certifying these properties and the fidelity lower bound~[Eq.~(5) in the main text] for the effective state $\rho_{\text{expt}}$ using $q$ untrusted measurement settings guarantees that the underlying physical state possesses at least the same desired entanglement properties, satisfies $F(\rho_{\text{expt}})>P_{G}$, and achieves the fidelity benchmark given by Eq.~(5) [$F_\text{asmt}$ in Eq.~(7)] in the main text.

\blue{\subsection{Explicit projector structure, parameter bounds, and finite-sample correspondence}
To make the operator-to-experiment correspondence completely explicit, note that for each color setting $m \in \{1,\dots,q\}$, all nodes $j \in Y_m$ are mutually non-adjacent (forming an independent set). Consequently, their local orthogonal correlation projectors $\Pi^{(m)}_j$---defined by summing over all $d^{|\epsilon(j)|}$ local outcome tuples satisfying $v_j^{(2)} + \sum_{i \in \epsilon(j)} v_i^{(1)} \doteq 0 \pmod d$ so that $(\Pi^{(m)}_j)^2 = \Pi^{(m)}_j$---commute pairwise and share the $d^N$-dimensional graph-state basis $\{\ket{G_k}\}_{k=0}^{d^N-1}$ as simultaneous eigenstates without off-diagonal couplings. Explicitly, the canonical witness operator takes the product-projector form
\begin{equation}
\mathcal{W}_q := \sum_{m=1}^q \left(\prod_{j \in Y_m} \Pi^{(m)}_j\right) - P_{q,c,\beta}\openone,
\end{equation}
which is strictly diagonal in $\{\ket{G_k}\}$: $\ket{G_0} = \ket{G}$ passes all $q$ settings ($\Omega_0 = 0$), whereas every orthogonal basis state $\ket{G_k}$ ($k \geq 1$) fails at least one setting ($\tilde{q} \in \{0,\dots,q-1\}$ with $q - \tilde{q} \geq 1$), ensuring $\Omega_k = q - \tilde{q} - \gamma \geq 0$ across all target thresholds $P_G$ and corresponding $\beta$ values in Table~2 of the main text whenever $0 < \gamma \leq 1$. From Eq.~(6) in the main text, the condition $\gamma = (q - P_{q,c,\beta})/\allowbreak(1 - P_G) \leq 1$ is equivalent to $P_G \leq 1 - q + P_{q,c,\beta} = \allowbreak d^{-1/2} + \beta$, which holds across every row of Table~2 (for instance, for $d=2$ and $\beta=0$, $d^{-1/2} = 1/\sqrt{2} \approx 0.7071$ exceeds the thresholds for GME [$0.5$]~\cite{Li10}, GMS1 [$\approx 0.6830$]~\cite{Kao24}, and GMS2 [$\approx 0.6830$]~\cite{Lu20}).

Taking expectation values on any effective state $\rho_{\text{expt}}$---or convex average $\bar{\rho}_{\text{expt}} = \sum_\lambda p_\lambda \rho_{\text{expt}}^{(\lambda)}$ over shared randomness $\lambda$ by linearity and convexity---surpassing $P_{q,c,\beta}$ yields the fidelity bound $F(\rho_{\text{expt}}) \geq P_G + \gamma^{-1}\mathrm{Tr}[\mathcal{W}_q \rho_{\text{expt}}]$. In finite-shot experiments where $\mathrm{Tr}[\mathcal{W}_q \rho_{\text{expt}}]$ is estimated by the empirical statistic $\hat{W}_q$ within quasi-static synchronized measurement blocks, the point estimate $\hat{F}_{\text{asmt}} = P_G + \gamma^{-1}\hat{W}_q$ carries the propagated statistical uncertainty $\Delta \hat{F}_{\text{asmt}} = \Delta \hat{W}_q / \gamma$.

\emph{Non-i.i.d.\ finite-sample martingale certification.}---Because both the witness $\mathcal{W}_q$ and the calibration-shifted operator inequality $\gamma\mathcal{W}_G - \tilde{\mathcal{W}}_q' \ge 0$ (Supplementary Note~1.1.2) are purely linear in the quantum state, our two-layer $q$-setting benchmark upgrades directly beyond i.i.d.\ assumptions~\cite{Zhang11,Takeuchi18,ZhuHayashi19} to drifting, non-stationary, and memory-bearing networks without altering the measurement bases or incurring additional settings. Consider a pre-specified number $M$ of sequential, no-post-selection experimental trials (rounds $t = 1, \dots, M$) at a pre-specified failure probability $\delta \in (0, 1)$ (bounding the false-positive probability of wrongly certifying steering in Stage~1 or overstating the fidelity bound in Stage~2 due to statistical fluctuations, fixed alongside $M$ prior to data collection to prevent optional stopping). Each round~$t$ is initiated strictly prior to setting randomization---either by a scheduled state-preparation cycle on deterministic-readout hardware or by registering an auxiliary pre-dispatch heralding signal (ignoring unheralded empty cycles, and simply aborting without issuing a certificate if a wall-clock timeout occurs before $M$ heralded rounds accumulate, which never inflates $\delta$)---and subsequently completes once the local basis instructions for a single randomly drawn setting $m_t \in \{1, \dots, q\}$ are dispatched and all participating stations commit their local measurement outcomes (or a no-click/timeout) to yield a binary score $X_t \in \{0, 1\}$. Let $\mathcal{F}_{t-1}$ denote the classical filtration $\sigma$-algebra generated by all classical settings and measurement outcomes from rounds $1,\dots,t-1$ (together with any prior classical randomness); arbitrary cross-round quantum memory---including multi-round entangled states and cross-round quantum memory registers---is fully captured by allowing the conditional reduced round-$t$ state $\rho_{\mathrm{phys},t\mid\mathcal{F}_{t-1}}$ and device behavior to evolve adaptively given $\mathcal{F}_{t-1}$.

To enforce causal setting independence and standard no-signaling local-input steering security, each round~$t$ proceeds in strict causal order: first, the round-$t$ physical state $\rho_{\mathrm{phys},t\mid\mathcal{F}_{t-1}}$, any hybrid classical strategy, and (in Stage~2) the local untrusted CPTP device channels $\Lambda_{i,t\mid\mathcal{F}_{t-1}}$ are fixed (depending solely on $\mathcal{F}_{t-1}$, strictly independent of the freshly drawn setting); next, the pre-designated trusted anchor $i^* \in V_{\mathrm{trusted}}$ independently draws a color setting $m_t \in \{1,\dots,q\}$ uniformly at random (independent of $\mathcal{F}_{t-1}$) and dispatches strictly each node's individual local basis instruction $b_{j,t} \in \{z, f, I\}$ via private per-node channels without revealing the global setting index $m_t$ or any other node's input. Crucially, stations observe standard intra-round no-communication (spatial isolation): after receiving $b_{j,t}$, untrusted nodes cannot exchange their local inputs or outcomes with one another until all participating round-$t$ outcomes $v_{j,t}$ are committed (preventing both multi-node joint-measurement collusion for all $q \ge 2$ and reconstruction of $m_t$ for $q \ge 3$), whereas arbitrary classical and quantum communication and memory remain unrestricted between rounds $t-1$ and $t$. For $q \ge 3$, withholding the global index $m_t$ is essential because an untrusted node assigned the same local basis (e.g., $z$) across distinct color settings [e.g., Supplementary Fig.~\ref{proof}(b)] must execute the same local measurement rather than switching strategies conditionally on $m_t$. Explicitly, let $X_t \in \{0,1\}$ denote the binary pass indicator for correlation condition $w_{q,m_t}$ in round~$t$ (with any aborted, timed-out, or no-click event assigned $X_t = 0$), and define the empirical witness kernel $\hat{P}_q := \frac{1}{M}\sum_{t=1}^M q X_t$ and calibration-shifted witness $\hat{W}_q' := \hat{P}_q - (P_{q,c,\beta} + q\epsilon_{\mathrm{cal}})$. Consistent with Supplementary Note~1.1.1, the two certification layers operate with strictly separate hypotheses:

\begin{enumerate}
\item \emph{Stage~1 (non-i.i.d.\ steering soundness under cross-round memory):} Suppose every round~$t$ is governed by a hybrid classical--quantum model whose classical node subset $V_{c,t} \subseteq V \setminus \{i^*\}$ ($1 \le |V_{c,t}| \le N-1$), pre-existing classical strategy, and conditional quantum state are fixed prior to setting dispatch and may vary adaptively with $\mathcal{F}_{t-1}$ (where classical nodes in $V_{c,t}$ may follow arbitrary pre-existing classical strategies, while any quantum nodes in $V_{q,t} \setminus \{i^*\}$ act under the local quantum measurement model of Supplementary Note~2.2 with round-$t$ basis-independent CPTP channels $\Lambda_{i,t\mid\mathcal{F}_{t-1}}$ absorbed into the conditional state). Because $m_t$ is uniform on $\{1,\dots,q\}$ and independent of $\mathcal{F}_{t-1}$ while each station receives only its local input $b_{j,t} \in \{z,f,I\}$, Supplementary Notes~1.1.2 and~2.2 imply that the conditional expectation $\mu_t := \mathbb{E}[q X_t \mid \mathcal{F}_{t-1}] = \sum_{m=1}^q \Pr[X_t=1 \mid m_t=m, \mathcal{F}_{t-1}]$ obeys $\mu_t \le P_{q,c,\beta} + q\epsilon_{\mathrm{cal}}$ in every round~$t$ (including convex mixtures over subsets $V_{c,t}$ and randomized classical strategies). Setting $D_t := q X_t - \mu_t$ forms a martingale difference sequence ($\mathbb{E}[D_t \mid \mathcal{F}_{t-1}] = 0$) confined to the $\mathcal{F}_{t-1}$-predictable interval $[-\mu_t, q-\mu_t]$ of constant width $q$. Applying the predictable-interval Azuma--Hoeffding inequality~\cite{Hoeffding63,Azuma67,McDiarmid89} gives, for any pre-specified failure probability $\delta \in (0,1)$ with statistical margin $\varepsilon_{\mathrm{stat}}$,
\[
\Pr\!\left[\hat{W}_q' \ge \varepsilon_{\mathrm{stat}}\right]
\le \Pr\!\left[\frac{1}{M}\sum_{t=1}^M D_t \ge \varepsilon_{\mathrm{stat}}\right]
\le \exp\!\left(-\frac{2 M \varepsilon_{\mathrm{stat}}^2}{q^2}\right) = \delta,
\qquad
\varepsilon_{\mathrm{stat}} := q\sqrt{\frac{\ln(1/\delta)}{2M}}.
\]

Observing $\hat{W}_q' > \varepsilon_{\mathrm{stat}}$ therefore rejects all-round hybrid classical-node mimicry with confidence at least $1-\delta$ against arbitrary cross-round classical or quantum memory. Note that while the first inequality above uses the all-round classical ceiling $\mu_t \le P_{q,c,\beta} + q\epsilon_{\mathrm{cal}}$, the second inequality (the Azuma--Hoeffding martingale concentration bound) holds unconditionally for arbitrary states and strategies. Taking the complement of this Azuma--Hoeffding tail event gives $\frac{1}{M}\sum_{t=1}^M D_t < \varepsilon_{\mathrm{stat}}$ with probability at least $1-\delta$; substituting $D_t = q X_t - \mu_t$ and $\hat{P}_q = \frac{1}{M}\sum_{t=1}^M q X_t$ directly implies the same $(1-\delta)$-confidence concentration event $\frac{1}{M}\sum_{t=1}^M \mu_t \ge \hat{P}_q - \varepsilon_{\mathrm{stat}}$. Partitioning the $M$ rounds into the fraction $f_{\mathrm{nc}} := \frac{1}{M}|\{t \in \{1,\dots,M\} : \mu_t > P_{q,c,\beta} + q\epsilon_{\mathrm{cal}}\}|$ surpassing the shifted ceiling (each bounded unconditionally by $\mu_t \le q$) and the remaining fraction $1 - f_{\mathrm{nc}}$ (each bounded by $\mu_t \le P_{q,c,\beta} + q\epsilon_{\mathrm{cal}}$) then yields
\[
\hat{P}_q - \varepsilon_{\mathrm{stat}}
\le \frac{1}{M}\sum_{t=1}^M \mu_t
\le f_{\mathrm{nc}}\, q + (1 - f_{\mathrm{nc}})\bigl(P_{q,c,\beta} + q\epsilon_{\mathrm{cal}}\bigr).
\]
Subtracting $P_{q,c,\beta} + q\epsilon_{\mathrm{cal}}$ from the outer terms (using $\hat{W}_q' = \hat{P}_q - P_{q,c,\beta} - q\epsilon_{\mathrm{cal}}$) gives $\hat{W}_q' - \varepsilon_{\mathrm{stat}} \le f_{\mathrm{nc}}\bigl(q - P_{q,c,\beta} - q\epsilon_{\mathrm{cal}}\bigr)$. Whenever $\hat{W}_q' > \varepsilon_{\mathrm{stat}}$, because $\hat{P}_q \le q$ implies $q - P_{q,c,\beta} - q\epsilon_{\mathrm{cal}} \ge \hat{P}_q - P_{q,c,\beta} - q\epsilon_{\mathrm{cal}} = \hat{W}_q'$ and $\varepsilon_{\mathrm{stat}} > 0$ for $\delta \in (0,1)$, the factor $q - P_{q,c,\beta} - q\epsilon_{\mathrm{cal}}$ is strictly positive; dividing by it immediately yields $f_{\mathrm{nc}} \ge (\hat{W}_q' - \varepsilon_{\mathrm{stat}})/(q - P_{q,c,\beta} - q\epsilon_{\mathrm{cal}})$ (independent of Stage~2 hardware assumptions; Stage~1 alone does not preclude a device from switching between classical-node mimicry on a fraction $1 - f_{\mathrm{nc}}$ of rounds and quantum correlations on the remaining rounds).

\item \emph{Stage~2 (non-i.i.d.\ time-averaged fidelity lower bound for drifting hardware):} Independently of Stage~1, consider the physical drifting local quantum-measurement model in which all $M$ rounds are governed by spatially separated local (non-joint) quantum measurements whose conditional physical state $\rho_{\mathrm{phys},t\mid\mathcal{F}_{t-1}}$ and basis-independent local untrusted CPTP noise channels $\Lambda_{i,t\mid\mathcal{F}_{t-1}}$ ($i \notin V_{\mathrm{trusted}}$) vary arbitrarily across rounds and depend adaptively on $\mathcal{F}_{t-1}$ while remaining fixed prior to setting dispatch within round~$t$, producing the round-$t$ conditional effective state $\rho_{\mathrm{expt},t} = \bigl(\bigotimes_{i \notin V_{\mathrm{trusted}}} \Lambda_{i,t\mid\mathcal{F}_{t-1}} \otimes \id_{\mathrm{trusted}}\bigr)(\rho_{\mathrm{phys},t\mid\mathcal{F}_{t-1}})$. Writing $\tilde{\mathcal{P}}_{q,t}$ and $\tilde{\mathcal{W}}_{q,t}' := \tilde{\mathcal{P}}_{q,t} - (P_{q,c,\beta}+q\epsilon_{\mathrm{cal}})\openone$ for the round-$t$ calibration-perturbed witness kernel and shifted witness operator on $i^*$ (Supplementary Note~1.1.2, allowing even bounded time-varying calibration drift $\tilde{E}_{v,t\mid\mathcal{F}_{t-1}}^{(b)} \le E_v^{(b)} + \epsilon_{\mathrm{cal}}\openone$ on $\mathcal{H}_d \oplus \mathbb{C}\ket{\perp}_{i^*}$ fixed prior to setting dispatch, so pure detector loss never inflates $\epsilon_{\mathrm{cal}}$ and dark counts on $i^*$ up to $\epsilon_{\mathrm{cal}}$ are automatically absorbed), causal uniform randomization of $m_t$ yields $\mu_t = \mathbb{E}[q X_t \mid \mathcal{F}_{t-1}] = \mathrm{Tr}[\tilde{\mathcal{P}}_{q,t} \rho_{\mathrm{expt},t}]$.

Crucially, scoring any per-round no-click or timeout as $X_t = 0$ embeds basis-independent loss into the multipartite extended space $\mathcal{H}_{\mathrm{ext}} := (\mathcal{H}_d \oplus \mathbb{C}\ket{\perp})^{\otimes N}$ without fair-sampling assumptions~\cite{Bennet12}: the ideal operators $\mathcal{W}_G$ and $\mathcal{W}_q$ are strictly block-diagonal across all $2^N$ orthogonal loss-pattern subspaces $\mathcal{H}_L := \bigl(\bigotimes_{j\in L}\mathbb{C}\ket{\perp}_j\bigr)\otimes\bigl(\bigotimes_{j\in V\setminus L}\mathcal{H}_{d,j}\bigr)$ ($L \subseteq V$ denoting the lost vertices, with subspace identity $\openone_{\mathcal{H}_L}$). For every nonempty loss block $L \neq \emptyset$, connectedness of $G$ ensures that any $k \in L$ is measured in at least two settings (its own color $m_k$ and at least one neighbor color $m_u \neq m_k$), where $E_v^{(b)}\ket{\perp}_k = 0$ annihilates both setting projectors ($\mathcal{P}_{q,m_k}|_{\mathcal{H}_L} = \mathcal{P}_{q,m_u}|_{\mathcal{H}_L} = 0$); thus $\bigl(\ket{G}\!\bra{G}\bigr)\big|_{\mathcal{H}_L} = 0$, $\mathcal{P}_q\big|_{\mathcal{H}_L} \le (q-2)\openone_{\mathcal{H}_L}$, and---using $P_{q,c,\beta} - \gamma P_G = q - \gamma$ from $\gamma = (q - P_{q,c,\beta})/(1 - P_G) \le 1$---we obtain $(\gamma\mathcal{W}_G - \mathcal{W}_q)\big|_{\mathcal{H}_L} = (q - \gamma)\openone_{\mathcal{H}_L} - \mathcal{P}_q\big|_{\mathcal{H}_L} \ge (2 - \gamma)\openone_{\mathcal{H}_L} \ge \openone_{\mathcal{H}_L} > 0$. Combined with the global Loewner bound $\tilde{\mathcal{W}}_{q,t}' \le \mathcal{W}_q$ on $\mathcal{H}_{\mathrm{ext}}$ (without requiring the perturbed operator $\tilde{\mathcal{W}}_{q,t}'$ itself to remain block-diagonal), the operator inequality $\gamma\mathcal{W}_G - \tilde{\mathcal{W}}_{q,t}' \ge 0$ holds globally across all partial- and full-loss subspaces.

Applying the predictable-interval Azuma--Hoeffding bound~\cite{Hoeffding63,Azuma67,McDiarmid89} to $D_t := q X_t - \mathrm{Tr}[\tilde{\mathcal{P}}_{q,t}\rho_{\mathrm{expt},t}] \in [-\mu_t, q-\mu_t]$ yields the single $(P_G,\beta)$-independent concentration event $\frac{1}{M}\sum_{t=1}^M \mathrm{Tr}[\tilde{\mathcal{P}}_{q,t}\rho_{\mathrm{expt},t}] \ge \hat{P}_q - \varepsilon_{\mathrm{stat}}$ unconditionally with probability at least $1-\delta$ (without post-selection conditioning bias). Subtracting $P_{q,c,\beta} + q\epsilon_{\mathrm{cal}}$ and invoking $\gamma\mathcal{W}_G - \tilde{\mathcal{W}}_{q,t}' \ge 0$ in every round~$t$ with the \emph{original} constant $\gamma$ yields, for the time-averaged effective state $\bar{\rho}_{\mathrm{expt}}^{(M)} := \frac{1}{M}\sum_{t=1}^M \rho_{\mathrm{expt},t}$ with confidence at least $1-\delta$,
\[
F\!\left(\bar{\rho}_{\mathrm{expt}}^{(M)}\right)
= \frac{1}{M}\sum_{t=1}^M F(\rho_{\mathrm{expt},t})
\ge P_G + \frac{1}{\gamma}\bigl(\hat{W}_q' - \varepsilon_{\mathrm{stat}}\bigr).
\]
By convexity and monotonicity of entanglement and steering under local CPTP operations~\cite{Horodecki09,Gallego15}, observing $\hat{W}_q' > \varepsilon_{\mathrm{stat}}$ certifies that the run cannot be generated solely by states lacking the target property (GLE, GME, GMLE, GMS1, or GMS2). Because every row of Table~2 in the main text (across all compatible $P_G$ and $\beta$) follows deterministically from this same single concentration event, certifying multiple entanglement characteristics simultaneously from one dataset incurs no union-bound penalty; moreover, letting $f_{\mathrm{cert}} := \frac{1}{M}|\{t \in \{1,\dots,M\} : F(\rho_{\mathrm{expt},t}) > P_G\}|$, bounding certified rounds by $F(\rho_{\mathrm{expt},t}) \le 1$ and the remaining rounds by $P_G$ gives $P_G + \gamma^{-1}(\hat{W}_q' - \varepsilon_{\mathrm{stat}}) \le \frac{1}{M}\sum_{t=1}^M F(\rho_{\mathrm{expt},t}) \le f_{\mathrm{cert}} + (1 - f_{\mathrm{cert}})P_G$; subtracting $P_G$ and using $\gamma(1-P_G) = q - P_{q,c,\beta}$ (from retaining the unshifted $\gamma$) yields $f_{\mathrm{cert}} \ge (\hat{W}_q' - \varepsilon_{\mathrm{stat}})/(q - P_{q,c,\beta})$ whenever $\hat{W}_q' > \varepsilon_{\mathrm{stat}}$.
\end{enumerate}

\emph{Operational advantages, expanded applicability, and scope boundaries.}---This martingale upgrade substantially broadens the practical generality of our constant-$q$ framework in four respects:
\begin{enumerate}
\item[(i)] \emph{Strictly $N$- and $d$-independent sample complexity:} the statistical margin $\varepsilon_{\mathrm{stat}} = q\sqrt{\ln(1/\delta)/(2M)}$ depends only on $(q,M,\delta)$ and never grows with node count $N$ or local dimension $d$---for instance, across any bipartite ($q=2$) network of arbitrary $N$ and $d$, $M=10^5$ rounds at failure probability $\delta=10^{-6}$ already yields $\varepsilon_{\mathrm{stat}}\approx 0.0166$ ($0.0053$ at $M=10^6$), a small fraction of the $1-1/\sqrt{2}\approx 0.2929$ quantum violation window (for $d=2, \beta=0$, and even wider, $1-d^{-1/2}$, for $d \ge 3$ at $\beta=0$). In practice, on fast deterministic-readout superconducting platforms demonstrating end-to-end randomized round rates of $10\text{--}50\,\mathrm{kHz}$ (encompassing state preparation, fast electronic setting randomization, local readout, and active reset), accumulating $M = 10^5$ rounds takes only $2\text{--}10\,\mathrm{s}$ (while slower trapped-ion, neutral-atom, or pre-dispatch heralded links can either integrate over longer windows or adopt a smaller pre-specified budget such as $M = 10^4$, yielding $\varepsilon_{\mathrm{stat}} \approx 0.0526$ at $q = 2, \delta = 10^{-6}$); any pre-set wall-clock timeout chosen to match hardware stability or run-time budgets therefore acts purely as an operational completeness guard---never entering $\varepsilon_{\mathrm{stat}}$ or inflating $\delta$, since aborting an incomplete run avoids turning the sample count into a drift- or rate-dependent random stopping time.
\item[(ii)] \emph{Zero-overhead linearity advantage:} unlike quadratic or semidefinite-programming witnesses~\cite{Cavalcanti17,DAlessandro25}, the linear operator structure upgrades directly to non-i.i.d.\ certification with zero extra measurement settings, zero additional measurement bases, and zero numerical optimization, retaining the same $q$ settings, $+q\epsilon_{\mathrm{cal}}$ calibration shift, and $\gamma$.
\item[(iii)] \emph{Expanded real-world applicability:} causal per-round local-basis randomization eliminates sequential-block drift shear and directly accommodates realistic non-stationary environments---including slow thermal or fiber phase drifts, fluctuating gate and readout noise, drifting state sources, and adaptive cross-round memory.
\item[(iv)] \emph{Explicit operational boundaries and completeness:} our framework thereby unifies two complementary operating modes within a single criterion---fixed-setting quasi-static laboratory diagnostics over valid detection runs (as used in our four-photon stress test and Table~3 re-benchmarking of published post-selected photonic and phase-scanned ion experiments) and randomized no-post-selection non-i.i.d.\ certification for drifting, memory-bearing hardware. While no-post-selection soundness holds unconditionally at arbitrary loss, achieving a positive expected violation $\mathbb{E}[\hat{W}_q'] > 0$ for an ideal target state under uniform per-station post-heralding transmission and detection efficiency $\eta$ requires completeness $\frac{1}{q}\sum_{m=1}^q \eta^{N_m} > (P_{q,c,\beta} + q\epsilon_{\mathrm{cal}})/q$, where $N_m := |Y_m \cup \epsilon(Y_m)| \le N$ is the number of active nodes in setting~$m$ (reducing for all bipartite $q=2$ graphs to $\eta^N > (P_{2,c,\beta} + 2\epsilon_{\mathrm{cal}})/2$, e.g., $\eta^N > 0.8536$ at $d=2, \beta=0, \epsilon_{\mathrm{cal}}=0$). Deterministic-readout superconducting, trapped-ion, and neutral-atom processors natively satisfy $\eta = 1$ at arbitrary $N$, whereas lossy photonic networks require high post-heralding efficiency for no-post-selection runs and otherwise operate naturally in the quasi-static post-selected diagnostic mode. Finally, Stage~2 certifies the time-averaged effective state $\bar{\rho}_{\mathrm{expt}}^{(M)}$ under basis-independent local CPTP channels $\Lambda_{i,t\mid\mathcal{F}_{t-1}}$ across all $M$ rounds; extending beyond this physical-hardware trust boundary to arbitrary basis-dependent POVMs, partial-round classical--quantum switching, or composable cryptographic certification of unmeasured output states requires device-independent self-testing~\cite{Baccari20,Supic20,Wu22} or interleaved cut-and-choose protocols~\cite{Takeuchi18,ZhuHayashi19,Unnikrishnan2022,Colisson2024}.
\end{enumerate}}

\subsection{Noise robustness for $q=2$}

To quantitatively evaluate the noise tolerance of our two-setting fidelity benchmark ($q=2$), we consider a Werner-type noisy network state~\cite{Werner89} modeled by mixing the target $N$-qudit graph state $\ket{G}$ with white noise:
\begin{equation}
\rho(p) = (1 - p)\ket{G}\!\bra{G} + \frac{p}{d^{N}}\openone, \label{werner}
\end{equation}
where $p \in [0,1]$ denotes the white-noise intensity. For a two-colorable graph state partitioned into color sets $Y_1$ and $Y_2$ with cardinalities $c_1 = |Y_1|$ and $c_2 = |Y_2|$ ($c_1 + c_2 = N$), the witness kernel $P_2$ evaluated on $\rho(p)$ is given by
\begin{equation}
P_2[\rho(p)] = 2(1 - p) + p\left(\frac{1}{d^{c_1}} + \frac{1}{d^{c_2}}\right).
\end{equation}
Setting the witness condition $W_2[\rho(p)] = P_2[\rho(p)] - P_{2,c,\beta} > 0$ yields the critical white-noise threshold $p_{\text{noise}}$ below which $\rho(p)$ is certified to achieve the assessed fidelity lower bound~[Eq.~(5) in the main text] and possess the target entanglement properties:
\begin{equation}
p_{\text{noise}} = \frac{2 - P_{2,c,\beta}}{2 - d^{-c_1} - d^{-c_2}}. \label{pnoise_thresh}
\end{equation}

\begin{figure}[htbp]\centering
\includegraphics[width=0.68\textwidth,angle=0]{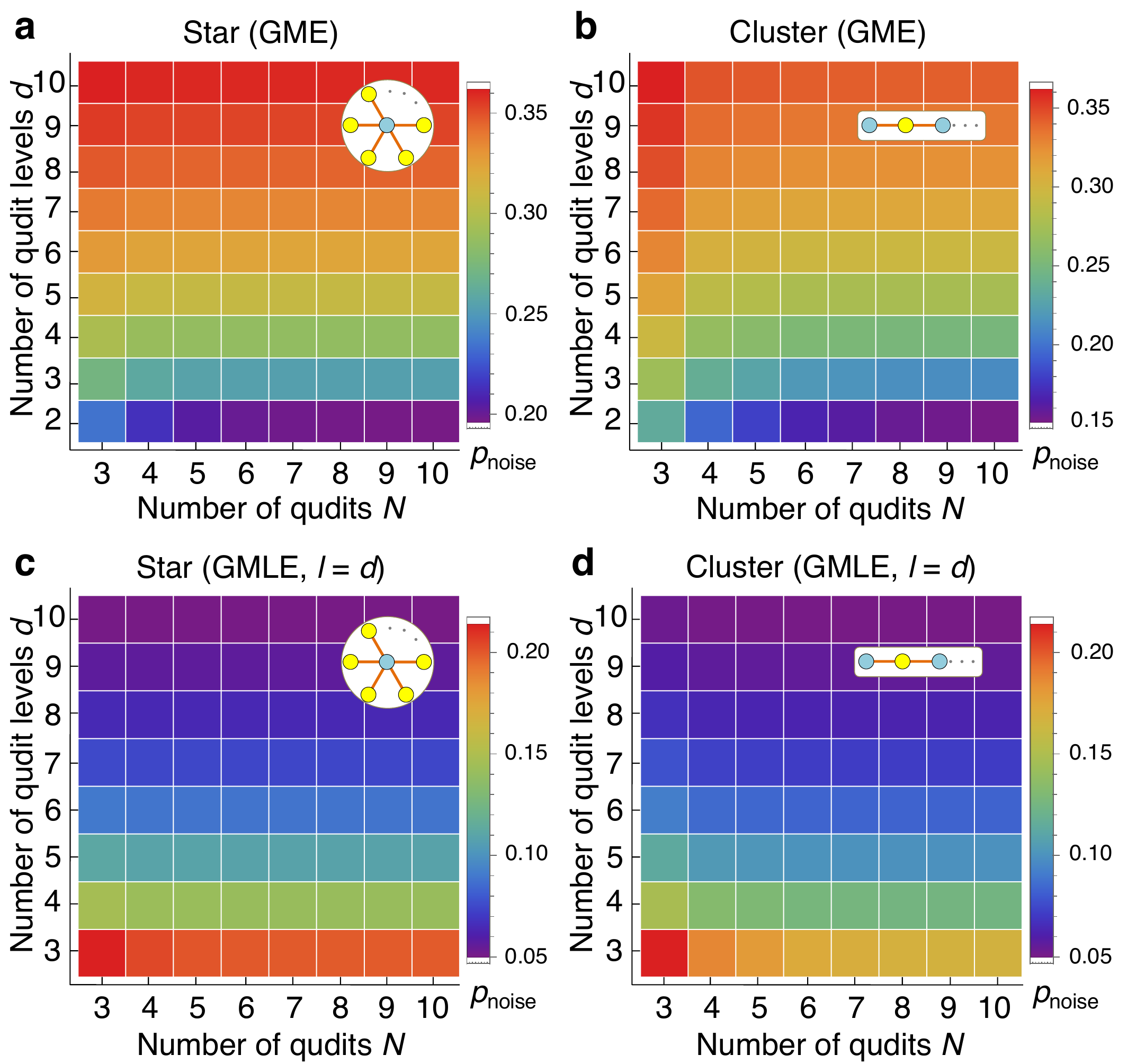}
\caption{\textbf{Noise robustness of two-setting fidelity benchmarking.} Threshold white-noise tolerance of Eq.~(5) in the main text against genuine multipartite entanglement (GME; \textbf{a},\textbf{b}) and genuine multipartite multilevel entanglement (GMLE; \textbf{c},\textbf{d}) for star and cluster graph states. Robustness is defined as the threshold white-noise intensity $p_{\mathrm{noise}}$ for a Werner state such that any Werner state with noise below $p_{\mathrm{noise}}$ achieves the assessed fidelity~[Eq.~(5) in the main text] and exhibits the target entanglement properties. The benchmarks for GME and GMLE when $l=d$ are presented in Table~2 in the main text.}
\label{robustness}
\end{figure}

Supplementary Fig.~\ref{robustness} illustrates the threshold white-noise intensity $p_{\text{noise}}$~(\ref{pnoise_thresh}) as a function of the number of qudits $N$ and local dimension $d$ for star graph states ($c_1=1, c_2=N-1$) and linear cluster states ($c_1=\lceil N/2 \rceil, c_2=\lfloor N/2 \rfloor$). For GME ($\beta = 0$, $P_{2,c,0} = 1 + 1/\sqrt{d}$), $p_{\text{noise}}$ increases monotonically with $d$ (approaching $50\%$ in the large-$d$ limit) while remaining nearly invariant as $N$ grows [Supplementary Fig.~\ref{robustness}a,b]. For full-dimensional GMLE with $l = d$ ($\beta = \beta_d = (d - 1 - \sqrt{d})/d$, $P_{2,c,\beta_d} = 2 - 1/d$), $p_{\text{noise}}$ reaches $\approx 21.4\%$ at $d=3$ and likewise exhibits system-size-independent stability across large $N$ [Supplementary Fig.~\ref{robustness}c,d].

\subsection{Quantitative tolerance to residual reference-frame misalignment}

\blue{In practical quantum networks, local measurement bases may exhibit small uncalibrated rotational or phase offsets relative to the nominal aligned reference frame. Here, we establish two complementary results: (i) residual local misalignments on untrusted nodes are unconditionally fail-safe (never inducing false positives), and (ii) our $q$-setting benchmark sustains a substantial passive angular capture window without active recalibration.}

\blue{\emph{Fail-safe soundness.}---Suppose the pre-designated trusted node $i^* \in V_{\mathrm{trusted}}$ maintains local basis calibration, while each untrusted node $j \notin V_{\mathrm{trusted}}$ suffers an arbitrary uncalibrated local unitary rotation $U_j \in \mathrm{SU}(d)$ (or general local CPTP misalignment channel $\Lambda_j$). Because the classical-quantum hybrid ceiling $P_{q,c,\beta}$~(\ref{pqc}) is maximized over all $(N-1)$-classical-node strategies and depends solely on the mutually unbiased basis structure at the single quantum node, uncalibrated local rotations on untrusted nodes cannot inflate $P_{q,c,\beta}$. By duality, such misalignments map the underlying physical state $\rho_{\mathrm{phys}}$ to the locally degraded effective state $\rho_{\mathrm{expt}} = (\bigotimes_{j \notin V_{\mathrm{trusted}}} \Lambda_j \otimes \id_{\mathrm{trusted}})(\rho_{\mathrm{phys}})$, conservatively reducing the observed $W_q$ and $F_{\mathrm{asmt}}$ without ever generating false-positive steering or fidelity certifications.}

\blue{\emph{Exact azimuthal misalignment for $q=2$ qubit graph states.}---Consider an $N$-qubit bipartite ($q=2$) graph state $\ket{G}$ with color sets $Y_1$ and $Y_2$ ($|Y_1| + |Y_2| = N$) under local azimuthal phase offsets $R_z(\delta\phi_j) = \exp(-i \delta\phi_j Z_j / 2)$ about the computational ($Z$) axis. Under $U_Z(\bm{\delta\phi}) = \bigotimes_{j=1}^N R_z(\delta\phi_j)$, the $Z$-basis observables remain invariant, whereas each Fourier-basis ($X$) operator transforms as $R_z^\dagger(\delta\phi_j) X_j R_z(\delta\phi_j) = \cos(\delta\phi_j) X_j + \sin(\delta\phi_j) Y_j$. Because the stabilizer projectors $\Pi_j^{(m)} = \frac{1}{2}(\openone + X_j \prod_{i \in \epsilon(j)} Z_i)$ for $j \in Y_m$ commute pairwise and $\bra{G} Y_j \prod_{i \in \epsilon(j)} Z_i \ket{G} = 0$, evaluating the product projector for setting $m \in \{1,2\}$ on the misaligned pure graph state yields the exact closed-form expression
\begin{equation}
P_2(\bm{\delta\phi}) = \prod_{j \in Y_1} \cos^2\!\left(\frac{\delta\phi_j}{2}\right) + \prod_{j \in Y_2} \cos^2\!\left(\frac{\delta\phi_j}{2}\right). \label{eq:SM_azimuthal_pure}
\end{equation}
For a Werner-type noisy state $\rho(p)=(1-p)\ket{G}\!\bra{G}+p\openone/2^N$, the misaligned witness becomes
\begin{align}
W_2(\bm{\delta\phi}) &= (1-p)\!\left[\prod_{j\in Y_1}\cos^2\!\left(\frac{\delta\phi_j}{2}\right)+\prod_{j\in Y_2}\cos^2\!\left(\frac{\delta\phi_j}{2}\right)\right] \nonumber\\
&\quad + p\!\left(2^{-|Y_1|}+2^{-|Y_2|}\right) - P_{2,c,\beta}.
\label{eq:SM_azimuthal}
\end{align}
Applying Eq.~(\ref{eq:SM_azimuthal}) to a four-qubit star-graph state ($|Y_1|=1, |Y_2|=3$) matched to our $3\;\mathrm{nm}$ experimental parameters [$W_2(0)=0.0883\pm 0.0084$, corresponding to $1-p\approx 0.851$], simultaneous per-node azimuthal offsets $\delta\phi_j=\delta\phi$ across all four nodes preserve $W_2(\bm{\delta\phi})>0$ up to $|\delta\phi|\approx 18.7^\circ$, and maintain $>3\sigma$ statistical significance ($W_2 > 3\times 0.0084 = 0.0252$) up to $|\delta\phi|\approx 15.8^\circ$.}

\blue{\emph{General 3D $\mathrm{SU}(2)^{\otimes N}$ angular capture window.}---To bound arbitrary three-dimensional local tilts $U=\bigotimes_{j=1}^N$ $\exp(-i\frac{\delta\theta_j}{2}\hat{n}_j\cdot\bm{\sigma}_j)\in\mathrm{SU}(2)^{\otimes N}$ with tilt angles $\delta\theta_j\ge 0$ and arbitrary unit axes $\hat{n}_j$, we invoke the subadditivity of the Fubini--Study (Bures) angle $D_{\mathrm{FS}}(\ket{G},U\ket{G})=\arccos|\bra{G}U\ket{G}|$ under tensor products~\cite{Bengtsson17}:
\begin{align}
D_{\mathrm{FS}}(\ket{G},U\ket{G}) &\le \sum_{j=1}^{N}\frac{\delta\theta_j}{2} \nonumber\\
\Rightarrow F(U\ket{G}) = |\bra{G}U\ket{G}|^2 &\ge \cos^2\!\left(\frac{1}{2}\sum_{j=1}^{N}\delta\theta_j\right).
\label{eq:SM_3D_Bures}
\end{align}
Because every setting projector satisfies $\prod_{j \in Y_m} \Pi_j^{(m)} \ge \ket{G}\!\bra{G}$, the witness kernel obeys $P_q(\rho) \ge q F(\rho)$ for any state $\rho$. Combining this with Eq.~(\ref{eq:SM_3D_Bures}) guarantees $W_q(U\ket{G}) > 0$ whenever
\begin{equation}
q \cos^2\!\left(\frac{1}{2}\sum_{j=1}^N \delta\theta_j\right) > P_{q,c,\beta}. \label{eq:SM_3D_window}
\end{equation}
In particular, for ideal bipartite ($q=2, d=2, \beta=0$) qubit graph networks where $P_{2,c,0} = 1 + 1/\sqrt{2}$, Eq.~(\ref{eq:SM_3D_window}) reduces to $\cos\!\left(\sum_{j=1}^{N}\delta\theta_j\right) > 1/\sqrt{2}$, guaranteeing steering and entanglement certification for arbitrary three-dimensional $\mathrm{SU}(2)^{\otimes N}$ local tilts satisfying $\sum_{j=1}^{N}\delta\theta_j < \pi/4$ ($45^\circ$), confirming robust operational stability against residual 3D calibration drift. In stabilized superconducting processors, trapped-ion chains, neutral-atom arrays, and phase-locked photonic circuits, per-qubit gate and readout phase calibration residuals typically lie in the $0.05^\circ\text{--}0.3^\circ$ range, keeping the cumulative 3D tilt $\sum_{j=1}^{N}\delta\theta_j \lesssim 2^\circ\text{--}12^\circ$ well within the $45^\circ$ passive capture budget even at $N=40$ nodes without active feedback. Moreover, in real multi-node hardware, environmental phase drifts are predominantly collective (common-mode) rather than independent across all $N$ stations. Specifically, for an $N$-qubit star-graph state represented in its locally equivalent GHZ basis $\ket{\mathrm{GHZ}_N} = \allowbreak (\ket{0}^{\otimes N} + \ket{1}^{\otimes N})/\sqrt{2}$ (as implemented in our four-photon experiment and trapped-ion benchmarks), arbitrary local azimuthal phase offsets $R_z(\delta\phi_j) =$ $\exp(-i\delta\phi_j Z_j/2)$ accumulate solely into a single collective relative phase $\Theta = \sum_{j=1}^{N}\delta\phi_j$, mapping $\ket{\mathrm{GHZ}_N} \mapsto$ $(\ket{0}^{\otimes N} + e^{i\Theta}\ket{1}^{\otimes N})/\sqrt{2}$. Applying a single local phase compensation $R_z^{(i^*)}(-\Theta)$ at the pre-designated trusted node $i^*$ alone restores $\ket{\mathrm{GHZ}_N}$ identically (up to a global phase) without adjusting any of the $N-1$ untrusted stations, rendering the azimuthal tolerance strictly independent of system size $N$.}

\section[Fidelity benchmarking for hyperentanglement across multiple DOFs]{Fidelity benchmarking for hyperentanglement across multiple degrees of freedom}
Suppose the target $K$-DOF hyperentangled state~\cite{Kwiat97} is:
\begin{equation}
\ket{\text{HE}}=\bigotimes_{k=1}^{K}\ket{G}_{k},
\end{equation}
where $\ket{G}_{k}$ is a $q$-colorable graph state of dimension $d_{k}$ for the $k$th DOF, as defined in Eq.~(\ref{gs}). This $K$-DOF state exhibits EPR steerability across \emph{all} DOFs, a nonclassical effect known as genuine $K$-DOF EPR steering~\cite{Li15}. Building on the two complementary, logically independent certification layers established for a single DOF (Supplementary Notes~1.1.1 and~3), the same hyperentanglement criterion operates across $K$ DOFs using only $q$ untrusted measurement settings per DOF---via anti-spoofing $K$-DOF steering certification versus quantitative $K$-DOF hyperentanglement fidelity diagnostics, rather than a sequential logical implication between them.

To evaluate both layers on the same dataset, we introduce the linear witness
\begin{equation}
W_{q,\text{HE}}:=P_{q,\text{HE}}-\frac{1}{q}P_{q,c,\beta}>0,\label{pqdof}
\end{equation}
defined operationally via the simultaneous cross-DOF stabilizer pass rate
\begin{equation}
P_{q,\text{HE}} := \frac{1}{q^K}\sum_{\mathbf{m}\in\{1,\dots,q\}^K} P(\mathbf{v}\mid \mathbf{w}_{q,\mathbf{m}}),
\end{equation}
where $P(\mathbf{v}\mid \mathbf{w}_{q,\mathbf{m}})$ is the joint probability that all $K$ DOFs simultaneously satisfy their respective $q$-colorable correlation conditions $\mathbf{w}_{q,\mathbf{m}} = (w_{q,m_1}^{(1)},\dots,w_{q,m_K}^{(K)})$ under setting tuple $\mathbf{m}=(m_1,\dots,m_K)$, and $P_{q,c,\beta}$ is given by Eq.~(3) in the main text with $d=\min_{k}\{d_{k}\}=d_{k'}$ for some $k'$ (with $\beta=0$ for standard steering certification, or $\beta \geq 0$ for generalized thresholds).

\emph{Stage~1 (anti-spoofing $K$-DOF steering certification).}---We first show that $W_{q,\text{HE}}>0$ distinguishes genuine $K$-DOF EPR steering from any $(K-n)$-DOF hybrid model ($1\leq n<K$) in which at least one DOF admits a classicalized node partition (as well as arbitrary convex mixtures thereof). Whenever at least one DOF $k'$ admits a classicalized partition, the simultaneous joint pass indicator obeys $X_{\mathrm{HE}} \le X^{(k')}$ pointwise; conditioning on any fixed settings $\mathbf{m}_{-k'}$ for the remaining DOFs and averaging over the independent setting $m_{k'} \in \{1,\dots,q\}$ bounds $P_{q,\text{HE}} \le P_{q,c,\beta}/q$ across all $(K-n)$-DOF hybrid models and their convex mixtures (attained when $n=1$ with the minimum-dimension DOF $k'$ classicalized and all other DOFs ideal). Crucially, retaining this strictly linear simultaneous pass rate eliminates nonlinear convex mixing bias on cross-DOF classical mixtures (where separate marginal products can exceed $P_{q,c,\beta}/q$ even without genuine $K$-DOF steering). Hence, observing $W_{q,\text{HE}} > 0$ certifies genuine $K$-DOF EPR steering in the observed joint correlations~(\ref{pqdof}).

\emph{Stage~2 (quantitative $K$-DOF hyperentanglement fidelity diagnostics).}---Independently of Stage~1, consider the DOF-factorized physical local quantum-measurement model in which the network source prepares an underlying $K$-DOF physical state $\rho_{\text{phys}}$ prior to local readout, and all $N$ spatially separated stations execute local (non-joint) quantum measurements without unmodeled cross-DOF crosstalk whose imperfections are dual to basis-independent, DOF-factorized local CPTP channels $\Lambda_i = \bigotimes_{k=1}^K \Lambda_{i,k}$ ($i \notin V_{\text{trusted}}$). The observed correlations are then governed by the effective state $\rho_{\text{expt}} = \bigl(\bigotimes_{i \notin V_{\text{trusted}}} \Lambda_i \otimes \id_{\text{trusted}}\bigr)(\rho_{\text{phys}})$, on which the operational pass rate takes the linear operator expectation form
\[
P_{q,\text{HE}} = \mathrm{Tr}\!\left[\left(\bigotimes_{k=1}^{K}\frac{1}{q}\mathcal{P}^{(k)}_{q}\right)\rho_{\text{expt}}\right],
\]
where $\mathcal{P}^{(k)}_{q}$ is the canonical witness kernel of Eq.~(2) in the main text with $d=d_{k}$. For cross-DOF product states $\rho_{\text{expt}} = \bigotimes_{k=1}^K \rho_{\text{expt}}^{(k)}$, this linear joint kernel factorizes directly into the marginal product $\prod_{k=1}^{K}(P^{(k)}_{q}/q)$, while remaining strictly free of cross-DOF mixing bias for arbitrary correlated states.

Within this Stage~2 quantum state space, genuine $K$-DOF hyperentanglement near $\ket{\text{HE}}$ (distinguished from biseparable states across DOFs) is certified by the fidelity witness $W_{\text{HE}}:=F(\rho_{\text{expt}})-P_{\text{HE}}>0$~\cite{Vallone08,Li10}, with canonical witness operator
\begin{equation}
\mathcal{W}_{\text{HE}}=\ket{\text{HE}}\!\!\bra{\text{HE}}-P_{\text{HE}}\openone,\label{wg}
\end{equation}
where $P_{\text{HE}}=\max_{k}\{1/d_{k}\}=1/d_{k'}$ bounds states lacking genuine $K$-DOF hyperentanglement. Defining $\mathcal{W}_{q,\text{HE}} := \bigotimes_{k=1}^{K}(q^{-1}\mathcal{P}^{(k)}_{q}) - q^{-1}P_{q,c,\beta}\openone$, the two witness operators satisfy
\begin{equation}
\gamma_{\text{HE}}\mathcal{W}_{\text{HE}}-\mathcal{W}_{q,\text{HE}}\geq0,\label{wqwhe}
\end{equation}
with
\begin{equation}
\gamma_{\text{HE}}=\frac{1-\frac{1}{q}P_{q,c,\beta}}{1-P_{\text{HE}}}.\label{ghe}
\end{equation}
Because $\mathcal{W}_{\text{HE}}$ and $\mathcal{W}_{q,\text{HE}}$ are both diagonal in the hyperentanglement basis containing $\ket{\text{HE}}$, setting $\gamma_{\text{HE}}$ via Eq.~(\ref{ghe}) ensures all diagonal elements of $\gamma_{\text{HE}}\mathcal{W}_{\text{HE}}-\mathcal{W}_{q,\text{HE}}$ are nonnegative, just as in Eq.~(\ref{compare}). Consequently, whenever $\text{Tr}[\mathcal{W}_{q,\text{HE}}\rho_\text{expt}] = W_{q,\text{HE}} > 0$, Eq.~(\ref{wqwhe}) yields $F(\rho_{\text{expt}})>P_{\text{HE}}$ and the quantitative fidelity lower bound
\begin{equation}
F(\rho_{\text{expt}})\geq P_{\text{HE}}+\frac{1}{\gamma_{\text{HE}}}\text{Tr}[\mathcal{W}_{q,\text{HE}}\rho_\text{expt}],\label{sm_fh}
\end{equation}
matching Eq.~(9) in the main text; by monotonicity of entanglement and steering under DOF-factorized local CPTP operations~\cite{Horodecki09,Gallego15}, the underlying physical state $\rho_{\text{phys}}$ possesses at least the same genuine $K$-DOF hyperentanglement properties. When the witness detects a network state, the same measurement outcomes can also be used to assess multilevel genuineness within each DOF via $W_q>0$.

\blue{Explicitly, in the $K$-DOF product graph-state basis $\ket{\mathrm{HE}_{\mathbf{m}}} = \bigotimes_{k=1}^K \ket{G_{m_k}^{(k)}}$, $\mathcal{W}_{q,\text{HE}}$ and $\mathcal{W}_{\text{HE}}$ are simultaneously diagonal: the target state ($\mathbf{m}=\mathbf{0}$) yields a zero diagonal entry, whereas any orthogonal excited basis state (with $m_k \geq 1$ for at least one DOF $k$) passes $\tilde{q}_k \in \{0,\dots,q\}$ settings in DOF $k$ (with $\tilde{q}_k \le q-1$ for every excited DOF) and thus has $\mathcal{P}_{q,\text{HE}}$ eigenvalue $\prod_{k=1}^K (\tilde{q}_k/q) \leq (q-1)/q$, yielding diagonal entry $1 - \gamma_{\text{HE}} - \prod_{k=1}^K (\tilde{q}_k/q) \ge q^{-1} - \gamma_{\text{HE}} \ge 0$ whenever $0 < \gamma_{\text{HE}} \leq 1/q$ (which holds identically for $P_{\text{HE}} = 1/d_{\min} \le d_{\min}^{-1/2} + \beta$ via Eq.~(\ref{ghe})). In practical high-dimensional implementations ($d_k \geq 3$), while the classical threshold $P_{q,c,0} = q - 1 + d^{-1/2}$ decreases with $d$, experimental imperfections in multiport quantum Fourier transform (QFT) operations are absorbed into the local channels $\Lambda_i$ and conservatively lower the observed $W_{q,\text{HE}}$ without inducing false positives.

\emph{Non-i.i.d.\ martingale extension across $K$ DOFs.}---Following the same causal, sequential no-post-selection protocol (pre-specified $M$ rounds---initiated prior to setting randomization by scheduled state-preparation cycles or auxiliary pre-dispatch heralding, with wall-clock timeout aborting without certification---and failure probability $\delta \in (0,1)$) and intra-round no-communication isolation as Supplementary Note~3.1, in each round~$t \in \{1,\dots,M\}$ (after the round-$t$ state, device configuration, and bounded per-DOF calibration residuals $\tilde{E}_{v,t\mid\mathcal{F}_{t-1}}^{(b)} \le E_v^{(b)} + \epsilon_{\mathrm{cal}}\openone$ on $\mathcal{H}_{d_k} \oplus \mathbb{C}\ket{\perp}_{k,i^*}$ for $i^*$'s DOF-factorized local measurements are fixed given $\mathcal{F}_{t-1}$), the trusted anchor $i^*$ independently draws a $K$-DOF setting tuple $\mathbf{m}_t = (m_{1,t},\dots,m_{K,t}) \in \{1,\dots,q\}^K$ uniformly at random and dispatches strictly each station's per-DOF local basis tuple $(b_{j,1,t},\dots,b_{j,K,t}) \in \{z,f,I\}^K$ via private per-node channels without revealing $\mathbf{m}_t$. Each DOF still employs only $q$ local basis settings (zero extra local bases per DOF), while independent per-DOF randomization over $\{1,\dots,q\}^K$ targets the strictly linear joint operator $\mathcal{P}_{q,\mathrm{HE}} := \bigotimes_{k=1}^K \bigl(q^{-1}\mathcal{P}_q^{(k)}\bigr)$ via the simultaneous joint binary pass indicator $X_{\mathrm{HE},t} \in \{0,1\}$ (scoring any per-round no-click or timeout as $0$), with $\mu_{\mathrm{HE},t} := \mathbb{E}[X_{\mathrm{HE},t} \mid \mathcal{F}_{t-1}]$, $\hat{W}_{q,\mathrm{HE}}' := \frac{1}{M}\sum_{t=1}^M X_{\mathrm{HE},t} - q^{-1}P_{q,c,\beta} - K\epsilon_{\mathrm{cal}}$, and constant-width-$1$ statistical margin $\varepsilon_{\mathrm{stat,HE}} := \sqrt{\ln(1/\delta)/(2M)}$ strictly independent of $N$, $d_k$, and $K$.

As in Supplementary Note~3.1, the two certification layers remain strictly separated:
\begin{enumerate}
\item \emph{Stage~1 ($K$-DOF steering soundness):} Whenever at least one DOF $k'$ admits a classicalized partition (and hence for arbitrary convex mixtures over which DOF is classicalized), the joint indicator is bounded pointwise by the single-DOF pass indicator $X_t^{(k')} \in \{0,1\}$ for DOF~$k'$: $X_{\mathrm{HE},t} \le X_t^{(k')}$. Conditioning on any fixed setting tuple $\mathbf{m}_{-k',t} \in \{1,\dots,q\}^{K-1}$ for the remaining $K-1$ DOFs and averaging over the independently drawn $m_{k',t}$ yields $\mu_{\mathrm{HE},t} \le q^{-1}P_{q,c,\beta} + \epsilon_{\mathrm{cal}} \le q^{-1}P_{q,c,\beta} + K\epsilon_{\mathrm{cal}}$ even for arbitrary cross-DOF correlated states. The Azuma--Hoeffding bound~\cite{Hoeffding63,Azuma67,McDiarmid89} therefore rejects all-round $(K-n)$-DOF mimicry at confidence $1-\delta$ and (by the same complement-event and two-group averaging bound as Supplementary Note~3.1 with $X_{\mathrm{HE},t} \in \{0,1\}$) certifies a non-classical round fraction $f_{\mathrm{nc,HE}} := \frac{1}{M}|\{t \in \{1,\dots,M\} : \mu_{\mathrm{HE},t} > q^{-1}P_{q,c,\beta} + K\epsilon_{\mathrm{cal}}\}| \ge (\hat{W}_{q,\mathrm{HE}}' - \varepsilon_{\mathrm{stat,HE}})/(1 - q^{-1}P_{q,c,\beta} - K\epsilon_{\mathrm{cal}})$ whenever $\hat{W}_{q,\mathrm{HE}}' > \varepsilon_{\mathrm{stat,HE}}$.

\item \emph{Stage~2 (time-averaged $K$-DOF hyperentanglement fidelity):} Independently, under the drifting DOF-\hspace{0pt}factorized local quantum-measurement model ($\Lambda_{i,t\mid\mathcal{F}_{t-1}} = \bigotimes_{k=1}^K \Lambda_{i,k,t\mid\mathcal{F}_{t-1}}$ free of cross-DOF crosstalk across all $M$ rounds), writing $\tilde{\mathcal{P}}_{q,\mathrm{HE},t} := \bigotimes_{k=1}^K (q^{-1}\tilde{\mathcal{P}}_{q,t}^{(k)})$ and $\tilde{\mathcal{W}}_{q,\mathrm{HE},t}' := \tilde{\mathcal{P}}_{q,\mathrm{HE},t} - (q^{-1}P_{q,c,\beta} + K\epsilon_{\mathrm{cal}})\openone$, we have $\mu_{\mathrm{HE},t} = \mathrm{Tr}[\tilde{\mathcal{P}}_{q,\mathrm{HE},t}\rho_{\mathrm{expt},t}]$; because $0 \le q^{-1}\mathcal{P}_q^{(k)}, q^{-1}\tilde{\mathcal{P}}_{q,t}^{(k)} \le \openone$ and $q^{-1}(\tilde{\mathcal{P}}_{q,t}^{(k)} - \mathcal{P}_q^{(k)}) \le \epsilon_{\mathrm{cal}}\openone$ (Supplementary Note~1.1.2), one-sided telescoping yields $\tilde{\mathcal{P}}_{q,\mathrm{HE},t} - \mathcal{P}_{q,\mathrm{HE}} \le K\epsilon_{\mathrm{cal}}\openone$ and hence $\tilde{\mathcal{W}}_{q,\mathrm{HE},t}' \le \mathcal{W}_{q,\mathrm{HE}}$ in every round~$t$ for all $\epsilon_{\mathrm{cal}} \ge 0$. Moreover, on every partial- or full-loss subspace of $\bigotimes_{k=1}^K (\mathcal{H}_{d_k}\oplus\mathbb{C}\ket{\perp}_k)^{\otimes N}$ (where at least one DOF $k_0$ has a nonempty lost-vertex set), $\ket{\mathrm{HE}}\!\bra{\mathrm{HE}}$ vanishes while $q^{-1}\mathcal{P}_q^{(k_0)} \le \frac{q-2}{q}\openone$ and $0 \le q^{-1}\mathcal{P}_q^{(k)} \le \openone$ ($k \neq k_0$) yield $\mathcal{P}_{q,\mathrm{HE}} \le \frac{q-2}{q}\openone$; using $q^{-1}P_{q,c,\beta} - \gamma_{\mathrm{HE}}P_{\mathrm{HE}} = 1 - \gamma_{\mathrm{HE}}$ and $\gamma_{\mathrm{HE}} \le 1/q$ [Eq.~(\ref{ghe})], this implies $(\gamma_{\mathrm{HE}}\mathcal{W}_{\mathrm{HE}} - \mathcal{W}_{q,\mathrm{HE}}) \ge (1 - \gamma_{\mathrm{HE}} - \frac{q-2}{q})\openone = (\frac{2}{q} - \gamma_{\mathrm{HE}})\openone \ge \frac{1}{q}\openone > 0$. Combined with $\tilde{\mathcal{W}}_{q,\mathrm{HE},t}' \le \mathcal{W}_{q,\mathrm{HE}}$, the global operator inequality $\gamma_{\mathrm{HE}}\mathcal{W}_{\mathrm{HE}} - \tilde{\mathcal{W}}_{q,\mathrm{HE},t}' \ge 0$ holds unconditionally with the original $\gamma_{\mathrm{HE}}$ for all $\epsilon_{\mathrm{cal}} \ge 0$ (with a nontrivial quantum violation window $\mathbb{E}[\hat{W}_{q,\mathrm{HE}}'] > 0$ for an ideal target state whenever $K\epsilon_{\mathrm{cal}} < (1 - d_{\min}^{-1/2} - \beta)/q$).

Applying the Azuma--Hoeffding inequality therefore certifies (without i.i.d.\ or fair-sampling assumptions) the time-averaged hyperentanglement fidelity bound $F(\bar{\rho}_{\mathrm{expt}}^{(M)}) \ge P_{\mathrm{HE}} + \gamma_{\mathrm{HE}}^{-1}(\hat{W}_{q,\mathrm{HE}}' - \varepsilon_{\mathrm{stat,HE}})$ for $\bar{\rho}_{\mathrm{expt}}^{(M)} := \frac{1}{M}\sum_{t=1}^M \rho_{\mathrm{expt},t}$ at pre-specified confidence $1-\delta$; by convexity and DOF-factorized local monotonicity~\cite{Horodecki09,Gallego15}, observing $\hat{W}_{q,\mathrm{HE}}' > \varepsilon_{\mathrm{stat,HE}}$ certifies that the run cannot be generated solely by physical states $\rho_{\mathrm{phys},t}$ lacking genuine $K$-DOF hyperentanglement (with at least a round fraction $f_{\mathrm{cert,HE}} \ge (\hat{W}_{q,\mathrm{HE}}' - \varepsilon_{\mathrm{stat,HE}})/(1 - q^{-1}P_{q,c,\beta})$ individually surpassing $F(\rho_{\mathrm{expt},t}) > P_{\mathrm{HE}}$, subject to the analogous high-efficiency completeness threshold in no-post-selection runs).
\end{enumerate}}

\section{Experimental four-photon entanglement and fidelity benchmarking}
\subsection{Experimental setup}
\begin{figure}[htbp]\centering
\includegraphics[width=0.96\textwidth,angle=0]{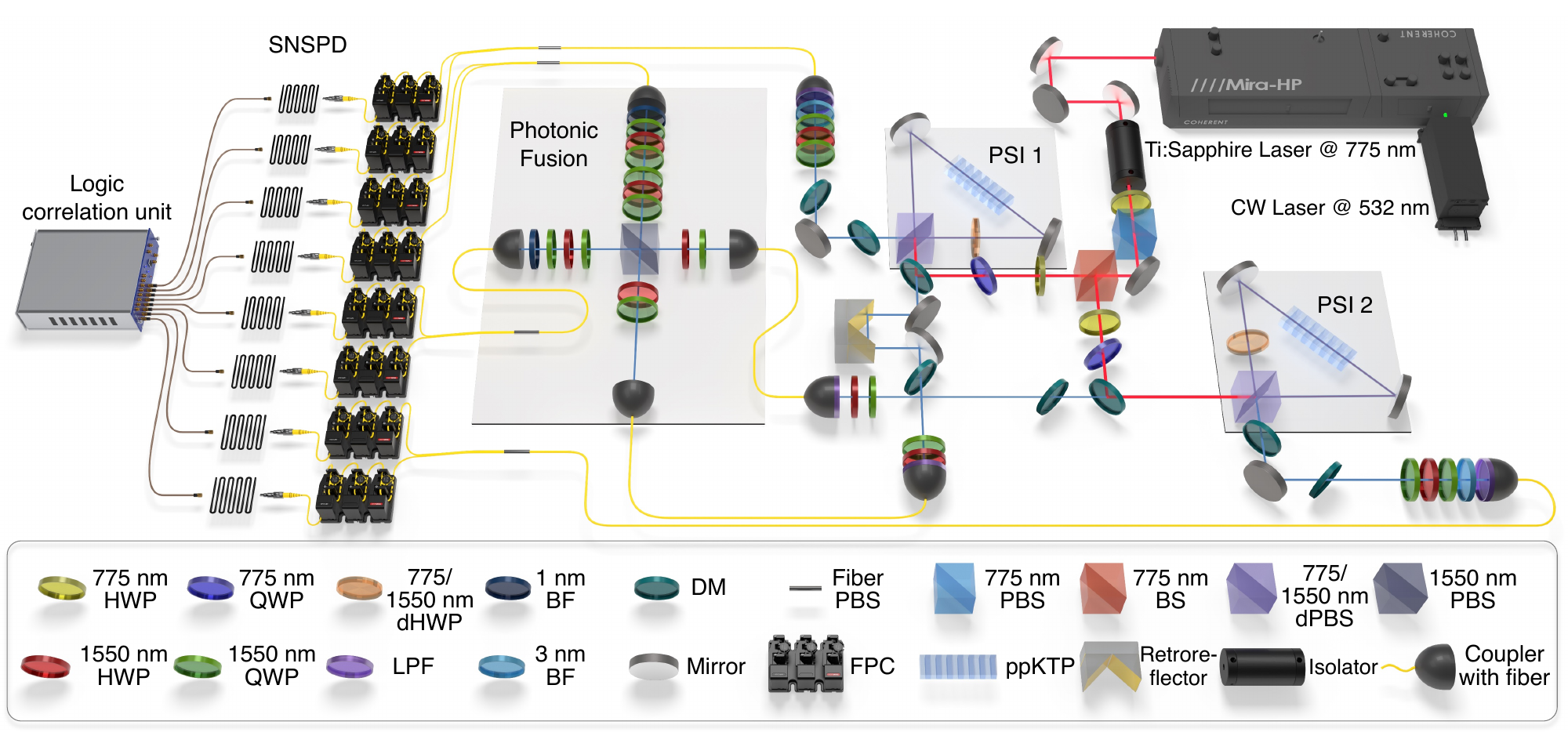}
\caption{\textbf{Experimental interferometer for generating telecom-wavelength four-photon entanglement.} A Ti:Sapphire pulsed laser emits 775-nm pulses with a 130-fs duration and a 76-MHz repetition rate, which pump two polarization-Sagnac interferometers (PSI-1 and PSI-2) to generate polarization-entangled pairs in the target state $\ket{\Psi^-}=(\ket{H}_s\ket{V}_i-\ket{V}_s\ket{H}_i)/\sqrt{2}$. Each PSI produces $\approx 14000$ pairs per second with $\approx 98\%$ fidelity at an average pump power of 1~W. The signal photons from PSI-1 and PSI-2 are then fused at a polarizing beam splitter (PBS) to produce a four-photon entangled state targeting the GHZ state: $\ket{\mathrm{GHZ}}=(\ket{HVVH}+\ket{VHHV})/\sqrt{2}$. To ensure temporal indistinguishability between the signal photons, a mechanical delay line comprising mirrors and a hollow retroreflector is incorporated into the signal-photon path of PSI-1. The optical path length is finely adjusted so that the two signal photons arrive at the PBS simultaneously within the temporal resolution of a timing correlation unit (IDQ ID1000, not shown) used for delay synchronization. Superconducting nanowire single-photon detectors (SNSPDs; ID Quantique ID281) are used for photon detection, and the electrical output signals are sent to a multichannel coincidence logic unit (UQDevices Logic16), where single-photon detection events are recorded, and fourfold coincidence events are identified and counted.}\label{Expt}
\end{figure}

\subsubsection{Photon source}
Supplementary Fig.~\ref{Expt} shows the complete optical setup for generating and benchmarking telecom-wavelength four-photon entanglement. A Ti:Sapphire pulsed laser emits pulses at 775 nm with a 130-fs duration and a 76-MHz repetition rate (with pump bandwidths tuned to 3~nm or 6~nm FWHM). The pump power is adjusted using a half-wave plate (HWP) and a polarizing beam splitter (PBS). A beam splitter (BS) then divides the laser beam into two paths to pump two polarization-Sagnac interferometers (PSI-1 and PSI-2)~\cite{Kim06,Fedrizzi07}. In each path, an HWP prepares the pump polarization in the $\ket{+}$ state before injection into the corresponding PSI. Within each PSI loop, a dual-wavelength polarizing beam splitter (dPBS) spatially separates the pump's horizontal and vertical polarization components, which propagate in opposite directions around the loop. A dual-wavelength half-wave plate (dHWP) rotates one pump component so that both counter-propagating pumps excite the same effective polarization mode in the periodically poled KTP (ppKTP) crystal, where photon pairs are probabilistically generated via type-II spontaneous parametric down-conversion (SPDC). At the output of the Sagnac interferometer, the two counter-propagating paths are recombined so that the generation direction of the photon pairs becomes indistinguishable. The coherent superposition of these two generation processes thereby gives rise to polarization entanglement. A quarter-wave plate (QWP) placed before each PSI is finely adjusted to prepare a singlet-like state:
\begin{equation}
\ket{\Psi^-}=\frac{1}{\sqrt{2}}(\ket{H}_s\ket{V}_i-\ket{V}_s\ket{H}_i).
\end{equation}
Each PSI produces $\approx 14000$ pairs per second with $\approx 98\%$ fidelity at an average pump power of 1~W. The down-converted photons are separated from the residual pump light using dichroic mirrors (DMs) and long-pass filters (LPFs). Narrow bandpass filters (BFs) are used for spectral filtering, with 1-nm BFs (specified FWHM bandwidth of 1.7 nm) for the signal photons and 3-nm BFs (specified FWHM bandwidth of 6.8 nm) for the idler photons. The photons are coupled into single-mode fibers (SM fibers).
\subsubsection{Four-photon interferometer}
To ensure temporal indistinguishability between the signal photons from PSI-1 and PSI-2 at the PBS of the photonic fusion unit, a mechanical delay line comprising mirrors and a hollow retroreflector is incorporated into the PSI-1 signal-photon path (Supplementary Fig.~\ref{Expt}). The optical path length is finely adjusted so that the two signal photons arrive at the PBS simultaneously within the temporal resolution of a timing correlation unit (IDQ ID1000, not shown) used for delay synchronization. An HWP--QWP combination is also placed in each signal path before the PBS to compensate for polarization transformations introduced by propagation through the single-mode fibers. The signal photons from PSI-1 and PSI-2 then undergo a photonic fusion operation at the PBS, with events in which the two photons exit through different output ports of the PBS being post-selected. Subsequently, a QWP--HWP--QWP combination is used to fine-tune the relative phase of the four-photon state, rotating it into the target GHZ state:
\begin{equation}
\ket{\mathrm{GHZ}}=\frac{1}{\sqrt{2}}(\ket{HVVH}+\ket{VHHV}).\label{ghz}
\end{equation}
The polarization of each photon is analyzed using a QWP--HWP--fiber PBS combination. At each output channel, a fiber polarization controller (FPC) adjusts the polarization before the photons are directed to superconducting nanowire single-photon detectors (SNSPDs; ID Quantique ID281) to optimize each SNSPD's detection efficiency. Finally, the electrical output signals from the SNSPDs are sent to a multichannel coincidence logic unit (UQDevices Logic16), where single-photon detection events are recorded, and fourfold coincidence events are identified and counted.
\subsubsection{Fidelity benchmarking}
To benchmark the four-photon entanglement we created against the target state~(\ref{ghz}), we first need a witness that detects GMS using two LMSs. This witness is equivalent to the witness $W_q$~(1) introduced in the main text because the target state $\ket{\mathrm{GHZ}}$ is equivalent to a two-color star-graph state $\ket{\mathrm{Star}}$ up to a unitary operation, as described below:
\begin{equation}
\ket{\mathrm{GHZ}}=(I_1\otimes F_2\otimes F_3\otimes\hat{f}_4)\ket{\mathrm{Star}},\label{ghzs}
\end{equation}
where $I_1$ is the identity operator on the first node, and $F_k=X_k\hat{f}_k$ is the composition of a quantum Fourier transform followed by a Pauli-X transform on the $k$th node. The physical qubits are encoded as $\ket{H}=\ket{0}$ and $\ket{V}=\ket{1}$, and the experimental basis is defined by $\{\ket{v}\}=\{\ket{0},\ket{1}\}$. In the following, we show the GMS witness against $\ket{\mathrm{Star}}$. From this, we introduce the witness used against $\ket{\mathrm{GHZ}}$.
The witness kernel of $W_q$ for $q=2$ with respect to $\ket{\mathrm{Star}}$ is of the form:
\begin{equation}
P_2=\sum_{m=1}^2\sum_{v^{(2)}_{j},v^{(1)}_{i}=0}^{1}P(v^{(2)}_{j},v^{(1)}_{i}|w_{2,m}).\label{p2}
\end{equation}
As depicted in Fig.~1d in the main text with $q=2$, the explicit expressions for $P_2$'s specifications $w_{2,m}$ are as follows:
\begin{eqnarray}
&&w_{2,1}: v^{(2)}_{1}+\sum_{i\in \epsilon(1)}v^{(1)}_{i}\doteq 0,\\
&&w_{2,2}: v^{(2)}_{j}+\sum_{i\in \epsilon(j)}v^{(1)}_{i}\doteq 0, j=2,3,4,
\end{eqnarray}
where $\epsilon(1)=\{2,3,4\}$ and $\epsilon(j)=\{1\}$ for $j=2,3,4$. With these correlation conditions on the nodes' measurement outcome relationship, $P_2$ consists of two sets of probabilities under two LMSs:
\begin{align}
\sum_{v^{(2)}_{j},v^{(1)}_{i}=0}^{1}P(v^{(2)}_{j},v^{(1)}_{i}|w_{2,1})
&= p(v^{(2)}_{1}+v^{(1)}_{2}+v^{(1)}_{3}+v^{(1)}_{4}\doteq 0)\nonumber\\
&= p_{2111}(0,0,0,0)+p_{2111}(0,0,1,1)+p_{2111}(0,1,0,1)+p_{2111}(0,1,1,0)\nonumber\\
&\quad +p_{2111}(1,1,1,1)+p_{2111}(1,1,0,0)+p_{2111}(1,0,1,0)+p_{2111}(1,0,0,1),\label{2111}\\
\sum_{v^{(2)}_{j},v^{(1)}_{i}=0}^{1}P(v^{(2)}_{j},v^{(1)}_{i}|w_{2,2})
&= p(v^{(1)}_{1}+v^{(2)}_{2}\doteq 0,\,v^{(1)}_{1}+v^{(2)}_{3}\doteq 0,\,v^{(1)}_{1}+v^{(2)}_{4}\doteq 0)\nonumber\\
&= p_{1222}(0,0,0,0)+p_{1222}(1,1,1,1).\label{1222}
\end{align}
Experimentally, for the $m$th setting of the $m$th correlation condition $w_{2,m}$, photons of the $m$th color are measured in the (Fourier) basis $\{\ket{v}_{f}\}=\{\ket{+},\ket{-}\}$, with the correspondence between measurement outcome labels and the corresponding states:
\begin{equation}
v^{(2)}_{j}=0\leftrightarrow\ket{+}, \quad v^{(2)}_{j}=1\leftrightarrow\ket{-},
\end{equation}
where $\ket{\pm}=(\ket{H}\pm\ket{V})/\sqrt{2}$. The photons connected to them are measured in the laboratory basis $\{\ket{v}\}=\{\ket{H},\ket{V}\}$, with the correspondence between measurement outcome labels and the outcome states:
\begin{equation}
v^{(1)}_{i}=0\leftrightarrow\ket{H}, \quad v^{(1)}_{i}=1\leftrightarrow\ket{V}.
\end{equation}
Then, to construct the GMS witness against $\ket{\mathrm{GHZ}}$ using $P_2$ introduced above, we apply the relation~(\ref{ghzs}) with $I_1\otimes F_2\otimes F_3\otimes\hat{f}_4$. The $(2111)$ LMS in Eq.~(\ref{2111}) becomes the $(2222)$ LMS (preserving all eight even-parity outcome tuples), while the $(1222)$ LMS in Eq.~(\ref{1222}) becomes the $(1111)$ LMS with $v^{(1)}_2$ and $v^{(1)}_3$ flipped. Thus, two LMSs are used in fidelity benchmarking: $(1111)$ and $(2222)$. We arrive at the following witness kernel, equivalent to $P_2$:
\begin{eqnarray}
\tilde{P}_2&=&p_{2222}(0,1,1,0)+p_{2222}(0,1,0,1)+p_{2222}(0,0,1,1)+p_{2222}(0,0,0,0)\nonumber\\
&&+p_{2222}(1,0,0,1)+p_{2222}(1,0,1,0)+p_{2222}(1,1,0,0)+p_{2222}(1,1,1,1)\nonumber\\
&&+p_{1111}(0,1,1,0)+p_{1111}(1,0,0,1).\label{p2t}
\end{eqnarray}
The measured probabilities for all outcomes $v_{1}^{(m)}v_{2}^{(m)}v_{3}^{(m)}v_{4}^{(m)}$ for two settings of the polarization analyzers ($m=1,2$) of the witness kernel $\tilde{P}_2$ are shown in Fig.~2 of the main text at pump bandwidths (FWHM) of 3~nm (a,b) and 6~nm (d,e).
Next, we apply the same conditions as in (i) and (ii) in Supplementary Note~2.2 to determine the maximum value of $\tilde{P}_2$ achievable with networks that include classical nodes. The complementary operator pair remains unchanged from Eq.~(\ref{pqc}), and we have the following classical threshold:
\begin{eqnarray}
\tilde{P}_{2,c,\beta=0}&=&e_{\max}\left[\ket{v^{(2)}_k}_{ff}\bra{v^{(2)}_k}+\ket{v^{(1)}_k}\bra{v^{(1)}_k}\right]\nonumber\\
&=&1+\frac{1}{\sqrt{2}}.\label{p2c0}
\end{eqnarray}
Therefore, using Eqs.~(\ref{p2t}) and~(\ref{p2c0}), we conclude with the following GMS witness used in our experiments:
\begin{equation}
\tilde{W}_2:=\tilde{P}_2-\tilde{P}_{2,c,\beta}>0.\label{w2t}
\end{equation}
Finally, the four-photon state is evaluated to have the following fidelity with respect to the entanglement benchmark threshold $P_G$:
\begin{equation}
F(\rho_{\text{expt}})\geq P_{G}+\frac{1}{\gamma}\tilde{W}_{2},\label{ft}
\end{equation}
where
\begin{equation}
\gamma=\frac{2-\tilde{P}_{2,c,\beta}}{1-P_G},\label{gat}
\end{equation}
is a positive constant less than or equal to one, and $\tilde{W}_2$ is obtained from experiments using Eqs.~(\ref{p2t})--(\ref{w2t}). Therefore, fidelity benchmarking of a constructed network using Eq.~(\ref{ft}) assesses a network's achievable fidelity, at a minimum,
\begin{equation}
F_\text{asmt}=P_{G}+\frac{1}{\gamma}\tilde{W}_{2}.\label{fasmt2}
\end{equation}
Figure~2 in the main text summarizes the benchmarking results across pump bandwidths (FWHM) of 3~nm [Fig.~2a--c] and 6~nm [Fig.~2d--f]. Using the measured four-photon outcome probabilities in Fig.~2a,b,d,e, we evaluate the witness kernel $\tilde{P}_2$~(\ref{p2t}) and witness $\tilde{W}_2$~(\ref{w2t}) to obtain the assessed fidelity lower bounds $F_{\mathrm{asmt}}$~(\ref{fasmt2}) via Eq.~(\ref{ft}) for the GME~\cite{Li10}, GMS1~\cite{Kao24}, and GMS2~\cite{Lu20} criteria, as shown in Fig.~2c,f (where Fig.~2f plots the central $F_{\mathrm{asmt}}$ values for direct comparison). This benchmark accurately captures the interferometer's improved performance under a narrower pump bandwidth~\cite{Lo26}. Moreover, residual multipair SPDC emissions and interferometric phase fluctuations strictly reduce the measured correlation probabilities in $\tilde{P}_2$, ensuring that $\tilde{W}_2$ and $F_{\mathrm{asmt}}$ remain conservative lower bounds free of false positives.

For the 3~nm pump bandwidth (with a fourfold coincidence rate of $\approx 2.34$~Hz), summing the correlated outcome probabilities in Eq.~(\ref{p2t}) from Fig.~2a,b yields $\tilde{P}_2 = 1.7954 \pm 0.0084$ and a witness value of
\begin{equation}
\tilde{W}_2(3~\text{nm}) = \tilde{P}_2 - \left(1 + \frac{1}{\sqrt{2}}\right) = 0.0883 \pm 0.0084 > 0,
\end{equation}
certifying genuine four-photon EPR steering by more than $10$ standard deviations. Substituting $\tilde{W}_2(3~\text{nm})$ into Eq.~(\ref{fasmt2}) gives the assessed fidelity lower bounds plotted in Fig.~2c:
\begin{align*}
F_{\mathrm{asmt}}(\mathrm{GME},\,3~\text{nm}) &= 0.5 + \frac{0.0883 \pm 0.0084}{0.5858} \\
&= 0.6507 \pm 0.0143, \\
F_{\mathrm{asmt}}(\mathrm{GMS1},\,3~\text{nm}) &= 0.6830 + \frac{0.0883 \pm 0.0084}{0.9240} \\
&= 0.7786 \pm 0.0091, \\
F_{\mathrm{asmt}}(\mathrm{GMS2},\,3~\text{nm}) &= 0.6830 + \frac{0.0883 \pm 0.0084}{0.9240} \\
&= 0.7786 \pm 0.0091.
\end{align*}

In contrast, broadening the pump bandwidth to 6~nm degrades the spectral purity of the independent SPDC photon pairs and reduces the two-photon interference visibility at the fusion PBS~\cite{Lo26}. From Fig.~2d,e, we obtain $\tilde{P}_2 = 1.7140 \pm 0.0123$ and
\begin{equation}
\tilde{W}_2(6~\text{nm}) = 0.0069 \pm 0.0123,
\end{equation}
which lies within one standard deviation of the classical-quantum boundary ($\tilde{W}_2 = 0$) and thus does not provide a statistically significant steering certification. Evaluating Eq.~(\ref{fasmt2}) at the central value $\tilde{W}_2(6~\text{nm}) = 0.0069$ for direct comparison with the 3~nm case yields the benchmark values displayed in Fig.~2f:
\begin{align*}
F_{\mathrm{asmt}}(\mathrm{GME},\,6~\text{nm}) &= 0.5 + \frac{0.0069 \pm 0.0123}{0.5858} \\
&= 0.5118 \pm 0.0210, \\
F_{\mathrm{asmt}}(\mathrm{GMS1},\,6~\text{nm}) &= 0.6830 + \frac{0.0069 \pm 0.0123}{0.9240} \\
&= 0.6905 \pm 0.0133, \\
F_{\mathrm{asmt}}(\mathrm{GMS2},\,6~\text{nm}) &= 0.6830 + \frac{0.0069 \pm 0.0123}{0.9240} \\
&= 0.6905 \pm 0.0133.
\end{align*}

\subsection{Experimental state fidelity}
In the main text, to further benchmark the LMS in the experiment using the benefit (B4) for trustworthiness, we present the measured fidelity across 5 LMSs, $F(\rho_{\text{expt}})=0.8119\pm0.0032$, at a 3~nm pump bandwidth and a 1~W pump pulse. This value exceeds $F_{\mathrm{asmt}}=0.7786\pm0.0091$ as assessed under GMS1 and GMS2, indicating that the implemented LMS is trustworthy and meets the benchmark in (B4). In the following, we describe how we obtain this fidelity across 5 LMSs to conclude that the generated network possesses the characteristics of GMS1.
\begin{figure}[htbp]\centering
\includegraphics[width=0.98\textwidth,angle=0]{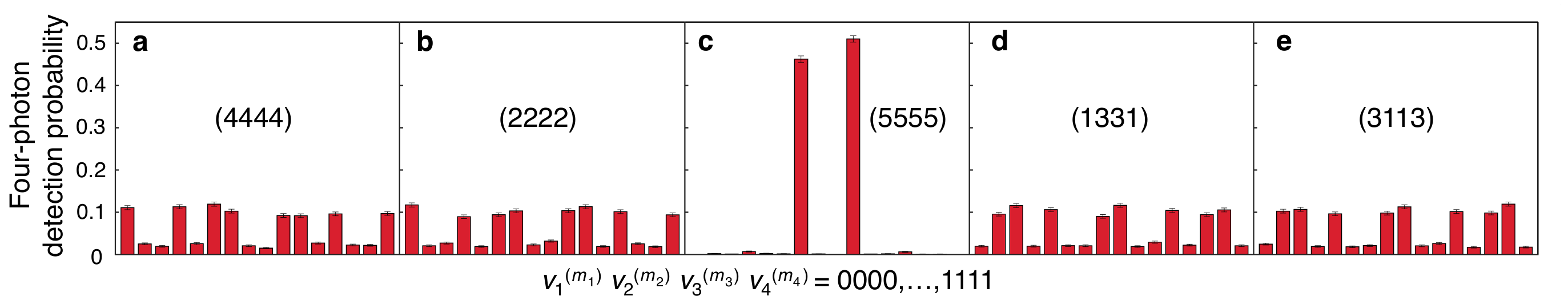}
\caption{\textbf{Measured fourfold probabilities for the five-setting state fidelity cross-check.} The measurement settings for determining $F(\rho_{\text{expt}})$, $(m_1m_2m_3m_4)$, with $m_k\in\{1,2,3,4,5\}$, are grouped into 5 types corresponding to the local observables~(\ref{5LMS}). Here, the measurement outcomes of the observable $\hat{R}_{k,m_k}$, $+1$ and $-1$, are assigned to $v_{k}^{(m_k)}=0$ and $v_{k}^{(m_k)}=1$, respectively.}\label{Fidelity4}
\end{figure}
According to quantum-mechanical prediction, the fidelity between the created state $\rho_{\text{expt}}$ and the target state $\ket{\text{GHZ}}$ is defined as $F(\rho_{\text{expt}})=\text{Tr}(\rho_{\text{expt}}\ket{\text{GHZ}}\bra{\text{GHZ}})$. The target state projector can be decomposed into products of single-qubit observables as follows~\cite{Guhne07}:
\begin{align}
\ket{\text{GHZ}}\!\!\bra{\text{GHZ}}
&= \frac{1}{2}\!\left(\frac{I_1+Z_1}{2}\otimes\frac{I_2-Z_2}{2}\otimes\frac{I_3-Z_3}{2}\otimes\frac{I_4+Z_4}{2}
  + \frac{I_1-Z_1}{2}\otimes\frac{I_2+Z_2}{2}\otimes\frac{I_3+Z_3}{2}\otimes\frac{I_4-Z_4}{2}\right)\nonumber\\
&\quad + \frac{1}{8}\!\left(X_1\otimes X_2\otimes X_3\otimes X_4 + Y_1\otimes Y_2\otimes Y_3\otimes Y_4\right)\nonumber\\
&\quad - \frac{1}{8}\!\left(\frac{X_1+Y_1}{\sqrt{2}}\otimes\frac{X_2-Y_2}{\sqrt{2}}\otimes\frac{X_3-Y_3}{\sqrt{2}}\otimes\frac{X_4+Y_4}{\sqrt{2}}\right.\nonumber\\
&\qquad\quad \left.+\;\frac{X_1-Y_1}{\sqrt{2}}\otimes\frac{X_2+Y_2}{\sqrt{2}}\otimes\frac{X_3+Y_3}{\sqrt{2}}\otimes\frac{X_4-Y_4}{\sqrt{2}}\right),
\end{align}
where the $k$th qubit is measured using the following Pauli matrix observables and their combinations:
\begin{equation}
\hat{R}_{k,1}=\frac{X_k+Y_k}{\sqrt{2}}, \quad \hat{R}_{k,2}=Y_k, \quad \hat{R}_{k,3}=\frac{X_k-Y_k}{\sqrt{2}}, \quad \hat{R}_{k,4}=X_k, \quad \hat{R}_{k,5}=Z_k.
\end{equation}
The eigenvalues of $\hat{R}_{k,m_k}$, where $m_k\in\{1,2,3,4,5\}$, are $\pm1$. We assign the measurement outcomes of the corresponding observable $+1$ and $-1$ to $v_{k}^{(m_k)}=0$ and $v_{k}^{(m_k)}=1$, respectively.
Therefore, the measurement settings for determining $F(\rho_{\text{expt}})$, $(m_1m_2m_3m_4)$, are grouped into 5 types corresponding to the respective local observables:
\begin{eqnarray}
&&(4444):\ \ \hat{R}_{1,4}\otimes\hat{R}_{2,4}\otimes\hat{R}_{3,4}\otimes\hat{R}_{4,4},\nonumber\\
&&(2222):\ \ \hat{R}_{1,2}\otimes\hat{R}_{2,2}\otimes\hat{R}_{3,2}\otimes\hat{R}_{4,2},\nonumber\\
&&(5555):\ \ \hat{R}_{1,5}\otimes\hat{R}_{2,5}\otimes\hat{R}_{3,5}\otimes\hat{R}_{4,5},\nonumber\\
&&(1331):\ \ \hat{R}_{1,1}\otimes\hat{R}_{2,3}\otimes\hat{R}_{3,3}\otimes\hat{R}_{4,1},\nonumber\\
&&(3113):\ \ \hat{R}_{1,3}\otimes\hat{R}_{2,1}\otimes\hat{R}_{3,1}\otimes\hat{R}_{4,3}.\label{5LMS}
\end{eqnarray}
The measured probabilities for all outcomes $v_{1}^{(m_1)}v_{2}^{(m_2)}v_{3}^{(m_3)}v_{4}^{(m_4)}$ for 5 LMSs~(\ref{5LMS}) of the polarization analyzers required to measure the fidelity are shown in Supplementary Fig.~\ref{Fidelity4}. Using these measured probabilities, we find the fidelity~$F(\rho_{\text{expt}})=0.8119\pm0.0032$. This value satisfies the fidelity benchmark for genuine multipartite EPR steering, $F(\rho_{\text{expt}})>P_G\approx 0.683$~\cite{Kao24}, demonstrating that the experimental four-photon state has a fidelity unachievable by any network composed of classical nodes with preexisting classical data. See also Table~2 in the main text.

\section{Fidelity benchmarking of previously reported experimental networks}

In Table~3 of the main text, we demonstrate the cross-platform generality of our two-setting fidelity benchmark ($q=2$) by re-evaluating published experimental data across photonic~\cite{Li15,Hu25}, trapped-ion~\cite{Moses23}, and superconducting~\cite{Cao23} architectures. Here, we provide the complete step-by-step derivations mapping the reported experimental observables (with exact figure, table, and equation sources) in each study to our witness value $W_q$~[Eq.~(1) in the main text] and the assessed fidelity lower bound
\begin{equation}
F_{\text{asmt}} = P_G + \frac{1}{\gamma} W_q, \quad \text{with} \quad \gamma = \frac{q - P_{q,c,\beta}}{1 - P_G},\label{sm_fasmt}
\end{equation}
along with the propagated experimental uncertainty $\Delta F_{\text{asmt}} = \Delta W_q / \gamma$ [Eqs.~(5)--(7) in the main text].

\blue{\emph{Scope and methodology of cross-platform re-benchmarking.}---Re-benchmarking previously published 4-to-39-qubit demonstrations serves a complementary role to our local four-photon stress test: whereas the latter validates controlled fault injection (resolving spectral degradation from $3\;\mathrm{nm}$ to $6\;\mathrm{nm}$) and independent 5-LMS consistency in a single apparatus, the former establishes a common constant-$q$ yardstick across heterogeneous hardware without redundant experimental campaigns. Three safeguards ensure credibility: (i)~\emph{Mapping fidelity:} photonic, trapped-ion, and superconducting benchmarks rely on distinct data-acquisition conventions (e.g., post-selected coincidences, shot-budgeted phase scans, or direct fidelity estimation), which are mapped under aligned reference bases with conservative lower-bound propagation. (ii)~\emph{Explicit separation of projections:} entries denoted with an asterisk (e.g., SCQ$^*$) represent model-compatible feasibility projections derived from reported fidelity parameters rather than newly acquired raw counts. (iii)~\emph{Residual heterogeneity:} cross-platform comparisons report witness violations and $F_{\mathrm{asmt}}$ alongside platform-specific statistical uncertainties rather than treating disparate shot budgets and loss models as strictly identical.}

\subsection{Photonic four-qubit cluster state}
In Ref.~\onlinecite{Li15}, a four-qubit linear cluster state ($d=2, N=4, q=2$) was experimentally generated and characterized via stabilizer correlation measurements. For $d=2$ and $q=2$ ($\beta=0$), the hybrid classical-quantum bound is $P_{2,c,\beta=0} = 1 + 1/\sqrt{2} \approx 1.7071$. Because a four-qubit linear cluster state is two-colorable (partitioned into odd-indexed vertices $Y_1=\{1,3\}$ and even-indexed vertices $Y_2=\{2,4\}$), our two canonical local measurement settings correspond to $(X_1, Z_2, X_3, Z_4)$ and $(Z_1, X_2, Z_3, X_4)$, respectively. The witness kernel $P_2$ is directly given by summing the joint outcome probabilities satisfying the four cluster-state stabilizer conditions across these two settings:
\begin{eqnarray}
P_2 &=& p(v^{(2)}_1 + v^{(1)}_2 \doteq 0,\, v^{(1)}_2 + v^{(2)}_3 + v^{(1)}_4 \doteq 0) \nonumber\\
&& + p(v^{(1)}_1 + v^{(2)}_2 + v^{(1)}_3 \doteq 0,\, v^{(1)}_3 + v^{(2)}_4 \doteq 0),
\end{eqnarray}
where $\doteq$ denotes addition modulo $2$. Extracting this sum directly from the measured stabilizer correlation value reported in Eq.~(3) of Ref.~\onlinecite{Li15} gives $P_2 = 1.8829 \pm 0.0049$, and thus
\begin{equation}
W_2 = P_2 - P_{2,c,\beta=0} = 0.1758 \pm 0.0049 > 0,
\end{equation}
certifying genuine four-qubit EPR steering under untrusted measurement settings. Substituting $W_2$ into Eq.~(\ref{sm_fasmt}) with:
\begin{itemize}
\item \emph{GME benchmark} ($P_G = 0.5$, $\gamma = 2 - \sqrt{2} \approx 0.5858$):
\begin{equation}
F_{\text{asmt}}(\text{GME}) = 0.5 + \frac{0.1758 \pm 0.0049}{0.5858} = 0.8001 \pm 0.0084;
\end{equation}
\item \emph{GMS2 benchmark} ($n_c = 1$~\cite{Lu20}, $P_G = (1+\sqrt{3})/4 \approx 0.6830$, $\gamma \approx 0.9240$):
\begin{equation}
F_{\text{asmt}}(\text{GMS2}) = 0.6830 + \frac{0.1758 \pm 0.0049}{0.9240} = 0.8733 \pm 0.0053.
\end{equation}
\end{itemize}

\subsection{Trapped-ion 20- and 32-qubit GHZ states}
In Ref.~\onlinecite{Moses23}, $N$-qubit GHZ states ($d=2, q=2$, locally unitary equivalent to $N$-qubit two-color star-graph states) with $N=20$ and $N=32$ were prepared on a race-track trapped-ion quantum processor (without SPAM error correction). Analogous to the four-qubit GHZ witness construction in Supplementary Note~5.1.3, the two-setting witness kernel $P_2 = P_Z + P_X$ is evaluated directly from two canonical GHZ measurements reported in Fig.~10 of Ref.~\onlinecite{Moses23}: (i) the computational-basis ($Z^{\otimes N}$) population sum $P_Z = p(0\cdots 0) + p(1\cdots 1)$ of the two extreme GHZ components extracted from Fig.~10(a), and (ii) the single $X^{\otimes N}$ parity-oscillation measurement at angle $\theta_N = \pi$ [$k=N$ in Eq.~(7) of Ref.~\onlinecite{Moses23}], extracted from Fig.~10(b), which yields the $X^{\otimes N}$ correlation probability $P_X = (1 + |\langle X^{\otimes N}\rangle|)/2$. Using these published population and $X^{\otimes N}$-parity values gives
\begin{eqnarray}
W_2(N=20) &=& P_Z + P_X - \left(1 + \frac{1}{\sqrt{2}}\right) = 0.1469 \pm 0.1068, \nonumber\\
W_2(N=32) &=& P_Z + P_X - \left(1 + \frac{1}{\sqrt{2}}\right) = 0.1091 \pm 0.1066.
\end{eqnarray}
Substituting these witness values into Eq.~(\ref{sm_fasmt}) produces the assessed fidelity lower bounds in Table~3:
\begin{itemize}
\item \emph{GME benchmark} ($P_G = 0.5$, $\gamma \approx 0.5858$): $F_{\text{asmt}} = 0.7508 \pm 0.1823$ for $N=20$, and $F_{\text{asmt}} = 0.6862 \pm 0.1820$ for $N=32$.
\item \emph{GMS1 benchmark} (evaluated with the even-$N$ star-graph threshold $P_G = (1+\sqrt{3})/4 \approx 0.6830$~\cite{Kao24}, giving $\gamma \approx 0.9240$ for both $N=20$ and $N=32$): $F_{\text{asmt}} = 0.8420 \pm 0.1155$ for $N=20$, and $F_{\text{asmt}} = 0.8011 \pm 0.1154$ for $N=32$.
\item \emph{GMS2 benchmark} ($n_c = 1$~\cite{Lu20}, $P_G \approx 0.6830$, $\gamma \approx 0.9240$): $F_{\text{asmt}} = 0.8420 \pm 0.1155$ for $N=20$, and $F_{\text{asmt}} = 0.8011 \pm 0.1154$ for $N=32$.
\end{itemize}
Notably, because the original experiment distributed its sampling budget across $N$ parity-oscillation phases (50 shots per basis), the statistical uncertainty on the single $X^{\otimes N}$ setting (and thus $W_2$) is relatively large; concentrating measurements onto our two canonical settings would substantially reduce these error bars for a fixed total shot budget.

\subsection{Photonic three- and four-qutrit GHZ states}
In Ref.~\onlinecite{Hu25}, high-dimensional three- and four-photon GHZ states ($d=3, N\in\{3,4\}, q=2$) were realized using path-encoded qutrits. Similar to the qubit GHZ case, our two-setting witness kernel $P_2 = P_Z + P_F$ is given by summing the joint detection probabilities satisfying the qutrit GHZ stabilizer conditions in the computational basis ($P_Z = \sum_{v=0}^2 p(v,\dots,v)$) and the quantum Fourier basis ($P_F = \sum_{\sum_i v_i \doteq 0 \pmod{3}} p_F(v_1,\dots,v_N)$), which directly equals the two-basis witness kernel reported in Eq.~(2) of Ref.~\onlinecite{Hu25}, yielding $P_2 = 1.849 \pm 0.016$ for $(d,N)=(3,3)$ and $P_2 = 1.841 \pm 0.029$ for $(d,N)=(3,4)$ (see Sec.~``Three qutrit GME witness'' and Sec.~``Four qutrit GME witness'' in Ref.~\onlinecite{Hu25}). To certify genuine multipartite multilevel entanglement (GMLE) with Schmidt number $s = 3$ ($l=3, d=3$), we set $\beta = \beta_l = (2-\sqrt{3})/3$ and $P_G = 2/3$ (Table~2 in the main text). Under this setting, the threshold in Eq.~(3) of the main text becomes $P_{2,c,\beta_l} = 1 + 1/\sqrt{3} + (2-\sqrt{3})/3 = 5/3 \approx 1.6667$ with $\gamma = 1$ in Eq.~(\ref{sm_fasmt}), giving
\begin{eqnarray}
W_2(d=3,N=3) &=& 1.849 - \frac{5}{3} = 0.182 \pm 0.016 > 0, \nonumber\\
W_2(d=3,N=4) &=& 1.841 - \frac{5}{3} = 0.174 \pm 0.029 > 0.
\end{eqnarray}
Substituting these values into Eq.~(\ref{sm_fasmt}) establishes the GMLE fidelity lower bounds $F_{\text{asmt}} = 2/3 + 0.182 = 0.849 \pm 0.016$ for $(d,N)=(3,3)$ and $F_{\text{asmt}} = 2/3 + 0.174 = 0.841 \pm 0.029$ for $(d,N)=(3,4)$ reported in Table~3.

\subsection{Superconducting 1-D (39-qubit) and 2-D (23-qubit) cluster states}
In Ref.~\onlinecite{Cao23}, large-scale 1-D ($N=39$) and 2-D ($N=23$) cluster states ($d=2, q=2$) were generated on a superconducting quantum processor, and their readout-error-calibrated state fidelities were estimated via direct fidelity estimation (DFE) using random Pauli sampling~\cite{Flammia11}. In the system-size scaling data reported in Fig.~3(b) (1-D series from $N=3$ to $51$) and Fig.~3(d) (2-D series from $N=5$ to $30$) of Ref.~\onlinecite{Cao23}, $N=39$ and $N=23$ represent the largest cluster-state sizes in the 1-D and 2-D architectures, respectively, whose reported fidelities surpass the GMS2 threshold $P_G(\text{GMS2}) = (1+\sqrt{3})/4 \approx 0.6830$ ($n_c=1$). Because any 1-D chain or 2-D square lattice is bipartite ($q=2$), our two canonical stabilizer measurement settings form a direct subset of the Pauli observables sampled in DFE. Setting the GMS2 fidelity benchmark ($\gamma_{\text{GMS2}} \approx 0.9240$) equal to the reported benchmark fidelities $F_{\text{asmt}}(\text{GMS2}) = 0.7697 \pm 0.0428$ ($N=39$) and $0.7291 \pm 0.0044$ ($N=23$) from Figs.~3(b) and~3(d) of Ref.~\onlinecite{Cao23} corresponds to a minimum witness value
\begin{equation}
W_2 = \gamma_{\text{GMS2}}\!\left[F_{\text{asmt}}(\text{GMS2}) - P_G(\text{GMS2})\right],
\end{equation}
which yields
\begin{eqnarray}
W_2(N=39) &=& 0.0801 \pm 0.0395, \nonumber\\
W_2(N=23) &=& 0.0426 \pm 0.0041.
\end{eqnarray}
Substituting these inferred $W_2$ values into Eq.~(\ref{sm_fasmt}) with the GME threshold $P_G = 0.5$ ($\gamma = 2 - \sqrt{2} \approx 0.5858$) gives the corresponding GME fidelity lower bounds:
\begin{eqnarray}
F_{\text{asmt}}(\text{GME}, N=39) &=& 0.5 + \frac{0.0801 \pm 0.0395}{0.5858} \nonumber\\
&=& 0.6367 \pm 0.0674, \nonumber\\
F_{\text{asmt}}(\text{GME}, N=23) &=& 0.5 + \frac{0.0426 \pm 0.0041}{0.5858} \nonumber\\
&=& 0.5727 \pm 0.0070.
\end{eqnarray}
This confirms that restricting measurements to our two minimal settings is fully compatible with the reported entanglement benchmarks while avoiding the accumulation of control and readout errors inherent to sampling across $2^N$ Pauli bases.

\blue{We emphasize that because Ref.~\onlinecite{Cao23} did not directly execute uncharacterized two-setting steering measurements across untrusted nodes, these asterisked SCQ values serve as model-compatible feasibility projections inferred from the reported DFE fidelities, demonstrating the benchmark performance achievable when concentrating measurements onto our two minimal stabilizer settings.}

\vspace{1em}
\phantomsection
\addcontentsline{toc}{section}{Supplementary References}
\setlength{\bibsep}{2.5pt plus 0.5pt}